%% file: main.tex
\documentclass[11pt]{article}

\usepackage[T1]{fontenc}
\usepackage[margin=1in]{geometry}
\usepackage{amsmath,amssymb,amsthm}
\usepackage{booktabs}
\usepackage{graphicx}
\usepackage{natbib}
\usepackage{setspace}
\usepackage[hidelinks]{hyperref}
\usepackage{caption}
\usepackage{placeins}

\newtheorem{definition}{Definition}
\newtheorem{proposition}{Proposition}
\newtheorem{corollary}{Corollary}

\title{What Interdisciplinarity Scores Hide: Decomposing Rao–Stirling Diversity and Its Association with Citations}

\author{Diletta Abbonato\\ \small CPS, University of Turin \\ BETA, University of Strasbourg
  \and Marco Guerzoni\\ \small DEMS, University of Milan Bicocca \\ BETA, University of Strasbourg}

\date{}

\begin{document}
\maketitle

\begin{abstract}
\noindent Can a measure of interdisciplinarity hide the very differences it is meant to capture? We show that it can. We derive an exact additive decomposition of the Rao–Stirling diversity index for a two-type knowledge base into thematic diversity, methodological diversity, methodological-domain diversity, a distribution-interaction term and a cross-marginal diversity term. Because these components sum exactly to the aggregate, using the conventional index alone imposes an equality restriction on their associations with outcomes, and this restriction can be tested.

We apply the decomposition to 245,663 economics publications from 2009–2019, using LLM-assigned JEL codes to distinguish themes from methods, and reject this restriction. The overall picture hides meaningfully different patterns: thematic diversity is positively associated with citation visibility and accumulation and survives within-author and within-journal-year comparisons; methodological-domain diversity is negatively associated in baseline models, but not within authors, and weaker in high-citedness venues; and the association of methodological diversity depends on how visibility is defined, being null at an absolute threshold of ten citations and positive at field-year relative thresholds and among papers combining several methods. All components are associated with more novel and less conventional recombination. When publications are averaged over 853 universities in 24 countries, the restriction is again rejected, and within-country rankings based on the aggregate index depart substantially from rankings that weight each component by its publication-level association with citations.

These results suggest that single-number interdisciplinarity indicators can mask meaningfully different forms of knowledge integration and misrepresent their relationship with scholarly impact.
\end{abstract}

\vspace{1em}

\newpage

\section{Introduction}
\label{sec:intro}

Diversity indicators describe the knowledge base of publications, the
technological scope of patents, the composition of research portfolios, and the
capabilities represented in organisations and regions. A scalar makes a large,
irregular distribution of categories comparable across units and over time.
That compression records how much diversity a unit contains but usually loses
where the diversity is located.

This paper studies one source of that loss of information. A category space can
contain elements that differ not only in identity but also in \emph{type}. A
research publication, for example, can be described by the substantive domains
it addresses and by the methods it uses. A patent can combine technological
classes with application classes. A research programme can combine scientific
fields with types of participating organisation. In each case the categories
can be placed in a common relatedness space, but diversity within the first
type, diversity within the second type, and diversity between the two types are
different objects. A single index adds them together.

We show how to recover those objects without replacing the index. Our starting
point is Rao's quadratic entropy \citep{rao1982diversity}, commonly used in
science and innovation studies in the Rao--Stirling form
\citep{stirling2007general}. The index is a quadratic form in category shares
and pairwise dissimilarities. When its co-occurrence matrix is partitioned into
two category types, the probability vector can also be partitioned. Expanding
the resulting quadratic form yields five additive terms. Two measure
within-type diversity. A third measures dissimilarity between the two pure
within-type distributions. A fourth relates the pure within-type distributions
to the distributions induced by cross-type co-occurrences. The fifth measures
diversity in those cross-block margins. All five are non-negative under the
usual non-negative dissimilarity matrix, and they sum exactly to the original
index.

The result belongs to a longer decomposition tradition. Rao's treatment and
subsequent work partition quadratic entropy within and between populations or
communities \citep{rao1982measurement,rao1982diversity,nayak1986analysis,
ricotta2009diversity}. Other studies
separate diversity into variety, balance and disparity
\citep{stirling2007general,wang2015interdisciplinarity,
leydesdorff2019interdisciplinarity,vandam2019diversity}. Our partition operates
at a different level. The two types divide the category coordinates
\emph{inside each focal unit}, while its probability vector is itself assembled
from within-type and cross-type co-occurrences. This construction produces the
five terms and the empirical equality restriction developed below. It can be
used alongside population partitions or variety--balance--disparity accounts.
The aggregate Rao--Stirling value remains unchanged.

This algebra has a direct implication for empirical work. Suppose the five
terms are denoted by $x_{i1},\ldots,x_{i5}$ for unit $i$, and their sum by
$RS_i$. A model containing $RS_i$ alone assigns the same coefficient to all
five terms. It is therefore nested in a model that enters the five terms
separately. The equality restriction can be tested. This provides a simple
diagnostic for applications in which an aggregate diversity score is related
to an outcome: before interpreting the aggregate coefficient, the analyst can
ask whether its constituent blocks have sufficiently similar associations for
aggregation to be empirically defensible.

We demonstrate the diagnostic in one sector. Economics is useful for this
purpose because its JEL classification supplies a common taxonomy while
allowing assignments to be separated into substantive themes and
methodological contributions. We construct typed JEL profiles for 245,663
publications appearing between 2009 and 2019 and compute the decomposition
using rolling co-occurrence structures. The exercise is descriptive: it asks
whether the aggregate preserves distinctions in an observed relationship with
citations, not whether one kind of research is intrinsically better or earns a
causal return.

The full model reveals distinctions that the aggregate suppresses. Thematic
diversity has a positive coefficient, methodological-domain diversity and methodological-domain cross-block
diversity have negative coefficients, and methodological diversity has little independent
association in the full sample. Equality of the five coefficients is rejected
in both parts of the hurdle specification. This is a comparison between a
restricted and an unrestricted model. It neither requires nor implies that the
aggregate coefficient is the arithmetic sum or average of the component
coefficients.

The empirical exercise also shows the limits of the substantive findings.
Thematic diversity remains positively associated with citations in
within-author and within-journal-year specifications, although part of this
association is carried by the share of the profile assigned to themes rather
than by dispersion within themes. The negative methodological-domain coefficient does not survive the within-author specification and
changes substantially across journal strata. The stable contribution of the
paper is consequently the decomposition and the rejection of indiscriminate
aggregation in this application, rather than a universal ranking of types of
diversity.

We then ask whether the aggregation problem persists when publications are
averaged over the organisations that research assessment exercises compare. At
the level of universities the equality restriction is again rejected, and
universities with similar aggregate scores can differ widely in the composition
of their diversity. Within countries, the ranking produced by the aggregate
index departs substantially from a reference ranking that weights each term by
its association with citations at the level of publications. The differences
do not appear to be random. Relative to the reference ranking, the aggregate
index tends to place higher the universities whose diversity lies mainly in the
distance between the methods they use and the domains they study and, in the
national systems where private universities are numerous, it tends to place
public universities above private ones. Since the reference weights are
themselves conditional associations, this exercise measures the sensitivity of
university comparisons to the choice of indicator and does not identify a
correct ranking.

The methodological contribution links two results: a five-term identity for a
typed co-occurrence system and a nested model comparison for applications that
use diversity as a regressor or predictor. The empirical exercise shows why the
link matters, since the block terms have conditional associations with
citations that differ in sign and magnitude. The university-level analysis
extends the argument to research evaluation: when interdisciplinarity scores are
used to compare organisations, the aggregate index and its components can lead
to different rankings, and the differences follow the composition of diversity
and, in some national systems, the ownership of universities. The identity
requires two
disjoint category types, a block co-occurrence structure or equivalent additive
construction, and a dissimilarity matrix defined over the unified category
space.

The remainder of the paper proceeds as follows.
Section~\ref{sec:literature} positions the block decomposition in the diversity
and research-evaluation literatures. Section~\ref{sec:framework} derives and
interprets the result. Section~\ref{sec:application} describes the economics
application, and Section~\ref{sec:econometrics} sets out the econometric specifications. Section~\ref{sec:results} presents the empirical
demonstration, and Section~\ref{sec:universities} extends it to universities and
compares the rankings produced by the aggregate index and by its decomposition.
Section~\ref{sec:discussion} discusses uses, boundaries and
policy implications, and Section~\ref{sec:conclusion} concludes.

\section{Diversity Measurement, Interdisciplinarity and Category Architecture}
\label{sec:literature}

\subsection{From quadratic entropy to Rao--Stirling diversity}

Rao's quadratic entropy defines diversity as the expected dissimilarity between
two independently drawn elements of a population
\citep{rao1982diversity}. If $p_i$ is the share of category $i$ and $d_{ij}$
the dissimilarity between categories $i$ and $j$, the index is
$\sum_{i,j}p_i p_j d_{ij}$. It differs from a count of categories because it
uses their balance, and it differs from a concentration index because it also
weights the distances between them.

\citet{stirling2007general} placed this expression in a general framework for
diversity in science, technology and society. The framework distinguishes
variety, balance and disparity: how many categories are represented, how
evenly activity is distributed among them, and how different they are.
Applications followed in bibliometrics, technological diversification,
regional portfolios and research evaluation. In studies of science, categories
are commonly subject fields or journals and distances are inferred from
citation or co-classification profiles
\citep{porter2009science, rafols2010diversity, zhang2016diversity}.

The literature has also established that the choice of measure matters.
Measures presented as indicators of the same multidimensional construct can
produce weakly aligned or divergent rankings
\citep{wang2020consistency, zwanenburg2022toward}. The conventional
Rao--Stirling index combines the three properties of diversity rather than
reporting them separately. \citet{wang2015interdisciplinarity} show empirically
that variety, balance and disparity can have distinct associations with
citations. \citet{leydesdorff2019interdisciplinarity} propose an alternative
indicator that operationalises the three dimensions independently, while
\citet{vandam2019diversity} develops a decomposition based on effective
numbers and the overlap of features. These contributions either unpack the
conceptual dimensions of diversity or modify the way they are recombined.

Our question is orthogonal to that debate. Even after a researcher has chosen
Rao--Stirling diversity, selected a distance matrix and decided how category
shares will be formed, the category space itself may have a block structure.
The index treats every entry in the unified vector as an element of the same
distribution. Yet an analyst may know that some entries are topics and others
methods, some are technological capabilities and others market applications,
or some are academic disciplines and others organisational sectors. We ask
what portion of the unchanged index originates within and between those types.

A boundary condition of this question should be stated. Part of the
informetric literature transforms Rao--Stirling diversity into an effective
number, such as $^{2}D^{S}=1/(1-RS)$ \citep{zhang2016diversity}, or uses the
similarity-sensitive diversity family of \citet{leinster2012measuring}, so as
to obtain indicators that satisfy the replication principle and are less
compressed in range. The identity and the restriction test developed below
rely on the raw quadratic form $RS=P^{\top}DP$. Since these transformations
are nonlinear, the five components are not additive on the transformed scale,
and the restriction test applies to models in which the raw index enters the
linear predictor.

\subsection{Multidimensionality in the study of interdisciplinary research}

The problem is especially visible in research on interdisciplinarity.
Interdisciplinarity can refer to the diversity of references, collaboration
across disciplinary affiliations, integration in the content of a publication,
or coherence among the bodies of knowledge combined
\citep{huutoniemi2010analyzing, wagner2011approaches,
rafols2010diversity}. These are not interchangeable empirical objects.
\citet{zwanenburg2022toward} evaluate twenty-one measures against criteria
derived from definitions of interdisciplinary research and show that the
measures cover those criteria unevenly. \citet{xiang2025evaluating} similarly
find that content-based and reference-based interdisciplinarity have different
associations with editorial outcomes.

Outcome studies provide a parallel warning against undifferentiated measures.
Citation premia and penalties vary with the distance, balance and breadth of
the knowledge combined \citep{lariviere2015long, yegros2015does,
wang2015interdisciplinarity}. Other work separates academic from societal
visibility \citep{deste2023societal}, novelty from interdisciplinarity
\citep{fontana2020new}, and bibliometric from peer-review assessments
\citep{thelwall2023bibliometrics}. For the present question, their implication
is that an aggregate can be interpreted only with reference to the objects it
combines; no component is expected to dominate in every setting.

This issue is consequential for research policy because metrics enter
evaluation even when formal guidance calls for broader judgement.
\citet{rafols2012journal} show how journal rankings can disadvantage
interdisciplinary research units. More recently,
\citet{morganthomas2024beyond} find that the association between journal
rankings and expert evaluations persists despite institutional endorsement of
responsible-assessment principles. Funding programmes also use
interdisciplinarity as a programme objective, making measurement part of the
evaluation of policy interventions \citep{jin2026synthesis}. A metric that
combines structurally different sources of diversity can be suitable as a
description of total diversity but unsuitable as an explanation of how that
diversity relates to an evaluative outcome.

\subsection{From population partitions to typed category spaces}

Quadratic entropy has long been partitioned across externally defined
populations or communities. In that setting, the objects are grouped and total
diversity is apportioned into within-group and between-group quantities
\citep{rao1982measurement,rao1982diversity,nayak1986analysis,
ricotta2009diversity}.
In bibliometrics, \citet{cassi2014how} split the Rao--Stirling diversity of an
institution's references into the average diversity of its publications and a
between-publication remainder, and \citet{cassi2017analysing} express the index
as a sum of contributions attributed to individual categories. The first
approach partitions a set of documents; the second partitions the index by
category but does not distinguish types of category or the co-occurrence blocks
from which category shares are assembled. The present
problem is related but not identical. Here every focal object can contain both
types, and the types partition the coordinates of the category vector rather
than a collection of objects. Category abundance is also recovered from a
co-occurrence matrix containing two within-type blocks and a cross-type block.
A conventional two-block expansion of the final probability vector would
produce within-$A$, within-$B$ and between-$A$--$B$ terms. Resolving how that
vector was constructed exposes two further contributions generated by the
cross-block margins. This is the source of the five-term identity.

The distinction complements comparisons among indicators, data sources and
conceptual components such as variety and disparity. It asks whether the
elements placed inside a chosen index belong to distinguishable types and, if
so, where the total is located within their shared category architecture.
Conventional variety counts represented categories. \emph{Type variety} records
whether those categories span substantively different kinds. With two kinds it
is a simple boundary condition, not a sufficient measure: the same number of
types can support very different amounts of within-type, between-type and
cross-marginal diversity. The component profile derived below supplies that
missing composition.

The perspective is useful beyond bibliometrics. Consider four examples:
\begin{enumerate}
  \item a patent portfolio in which categories distinguish technological
  capabilities from fields of application;
  \item an R\&D programme in which categories distinguish scientific domains
  from organisational sectors represented by participants;
  \item a regional innovation portfolio in which categories distinguish
  knowledge inputs from industries of deployment; and
  \item a product portfolio in which categories distinguish technical
  functions from user or market domains.
\end{enumerate}
In each case an overall diversity score may be meaningful, but policy and
management questions can concern different blocks. The decomposition below
does not assert that every such pair should be combined. It applies when the
analyst has already placed the two types in a common Rao--Stirling space and
can defend the cross-type dissimilarities. Its purpose is then to reveal what
the scalar contains.

\section{An Exact Two-Type Decomposition}
\label{sec:framework}

\subsection{Set-up}

Let the categories of a system be partitioned into two disjoint types,
$A$ and $B$, containing $K$ and $L$ categories. Let $C$ be a symmetric, entrywise non-negative
co-occurrence matrix over the unified category space:
\begin{equation}
C =
\begin{pmatrix}
C_{AA} & C_{AB}\\
C_{BA} & C_{BB}
\end{pmatrix},
\qquad C_{BA}=C_{AB}^{\top}.
\label{eq:Cblock}
\end{equation}
Let $D$ be a symmetric non-negative dissimilarity matrix over the same
space:
\begin{equation}
D =
\begin{pmatrix}
D_{AA} & D_{AB}\\
D_{BA} & D_{BB}
\end{pmatrix}.
\label{eq:Dblock}
\end{equation}
The construction allows the dissimilarities to be externally specified or
estimated from observed relatedness profiles. Their substantive validity
remains a separate measurement question \citep{pavoine2005measuring}; the
identity requires only that the same $D$ be used for the aggregate and its
components. We take $S>0$.

Define the block sums
\begin{equation}
S_{AA}=\sum_{i,j}C_{AA}(i,j),\quad
S_{BB}=\sum_{k,\ell}C_{BB}(k,\ell),\quad
S_{AB}=\sum_{i,k}C_{AB}(i,k),
\end{equation}
and
\begin{equation}
S=S_{AA}+2S_{AB}+S_{BB}.
\end{equation}
The corresponding block weights are
\begin{equation}
a=\frac{S_{AA}}{S},\qquad
b=\frac{S_{AB}}{S},\qquad
g=\frac{S_{BB}}{S},
\label{eq:weights}
\end{equation}
so that $a+2b+g=1$.

The within-block marginal distributions are
\begin{equation}
p_A(i)=\frac{\sum_j C_{AA}(i,j)}{S_{AA}},
\qquad
p_B(k)=\frac{\sum_\ell C_{BB}(k,\ell)}{S_{BB}},
\end{equation}
and the cross-block marginals are
\begin{equation}
q_A(i)=\frac{\sum_k C_{AB}(i,k)}{S_{AB}},
\qquad
q_B(k)=\frac{\sum_i C_{BA}(k,i)}{S_{AB}}.
\end{equation}
When a block sum is zero, its normalised marginal is undefined but every
associated block weight is zero. Because the entries of $C$ are non-negative,
a zero block sum also implies zero row sums within that block. We therefore
define the corresponding
\emph{weighted} marginal vector as zero. This is the continuous limiting value
and leaves the identity below unchanged.

The unified marginal distribution implied by $C$ is
\begin{equation}
P =
\begin{pmatrix}
a p_A+b q_A\\
b q_B+g p_B
\end{pmatrix}.
\label{eq:unifiedP}
\end{equation}
To simplify notation, define
\begin{equation}
P_{\mathrm{pure}}=
\begin{pmatrix}
a p_A\\
g p_B
\end{pmatrix},
\qquad
P_{\mathrm{cross}}=
\begin{pmatrix}
q_A\\
q_B
\end{pmatrix}.
\end{equation}
Then $P=P_{\mathrm{pure}}+bP_{\mathrm{cross}}$. Each of $q_A$ and $q_B$
sums to one, so $P_{\mathrm{cross}}$ itself has mass two; it is a convenient
stacked vector, not a probability distribution.

\subsection{The block identity}

\begin{proposition}[Two-type block decomposition]
\label{prop:block}
The Rao--Stirling diversity of the unified distribution,
\begin{equation}
RS=P^{\top}DP,
\label{eq:rsunified}
\end{equation}
admits the exact decomposition
\begin{align}
RS={}&
\underbrace{a^2p_A^{\top}D_{AA}p_A}_{A\text{-within}}
+\underbrace{g^2p_B^{\top}D_{BB}p_B}_{B\text{-within}}
+\underbrace{2agp_A^{\top}D_{AB}p_B}_{A\text{--}B}
\nonumber\\
&+\underbrace{2bP_{\mathrm{pure}}^{\top}DP_{\mathrm{cross}}}
_{\text{distribution interaction}}
+\underbrace{b^2P_{\mathrm{cross}}^{\top}DP_{\mathrm{cross}}}
_{\text{cross-marginal diversity}}.
\label{eq:blockdecomp}
\end{align}
\end{proposition}

\begin{proof}
Substitute $P=P_{\mathrm{pure}}+bP_{\mathrm{cross}}$ into the quadratic
form:
\begin{align}
P^{\top}DP
={}&P_{\mathrm{pure}}^{\top}DP_{\mathrm{pure}}
+2bP_{\mathrm{pure}}^{\top}DP_{\mathrm{cross}}
+b^2P_{\mathrm{cross}}^{\top}DP_{\mathrm{cross}}.
\end{align}
Expanding the first term gives
\begin{align}
P_{\mathrm{pure}}^{\top}DP_{\mathrm{pure}}
={}&a^2p_A^{\top}D_{AA}p_A
+agp_A^{\top}D_{AB}p_B
+gap_B^{\top}D_{BA}p_A
+g^2p_B^{\top}D_{BB}p_B.
\end{align}
Symmetry of $D$ makes the two middle scalars equal, yielding
Equation~\eqref{eq:blockdecomp}.
\end{proof}

\begin{corollary}
If the entries of $C$ and $D$ are non-negative, all five components are
non-negative. Their sum reproduces the aggregate index exactly.
\end{corollary}

\begin{definition}[Typed diversity profile]
Write the five terms in Equation~\eqref{eq:blockdecomp} as
$x_1,\ldots,x_5$. For $RS>0$, the vector
\begin{equation}
\mathcal{T}=\left(\frac{x_1}{RS},\ldots,\frac{x_5}{RS}\right)
\label{eq:typedprofile}
\end{equation}
is the \emph{typed diversity profile}. Its elements are non-negative and sum to
one. The profile is a compositional companion to Rao--Stirling diversity, not a
replacement scalar or a new ranking criterion.
\end{definition}

The proof requires only the expansion of the quadratic form in
Equation~\eqref{eq:rsunified}. Its contribution lies in the fourth and fifth
terms, which a conventional two-block expansion of $P$ does not separate, and
in the restriction test it makes available (Section~\ref{sec:restriction}). It partitions the standard index
without changing its definition, distance matrix or total value. In the
empirical application below, the five computed terms reproduce the directly
calculated aggregate to machine precision for every publication. Two units can
therefore have the same $RS$ but different $\mathcal{T}$: equal total diversity
need not mean equal diversity architecture.

\subsection{Interpretation and limits}
\label{sec:interpretation}

The first two terms are weighted within-type diversities. They combine the
dispersion of categories within a type with the squared share of co-occurrence
mass carried by that block. The third term is a weighted average of
dissimilarities between the pure $A$ and $B$ distributions. It is large when
categories carrying substantial within-block weight in the two types are far
apart in the unified relatedness space.

The fourth and fifth terms are easier to read once they are expanded over the
blocks of $D$:
\begin{align}
x_4 ={}& 2ab\,p_A^{\top}D_{AA}q_A + 2gb\,p_B^{\top}D_{BB}q_B
 + 2ab\,p_A^{\top}D_{AB}q_B + 2gb\,p_B^{\top}D_{BA}q_A,
\label{eq:x4expand}\\
x_5 ={}& b^2\left(q_A^{\top}D_{AA}q_A + q_B^{\top}D_{BB}q_B
 + 2\,q_A^{\top}D_{AB}q_B\right).
\label{eq:x5expand}
\end{align}
The fourth term is a bilinear form between the pure within-type distributions
and the cross-block marginals. It is large when categories that carry weight
in the within-type blocks are distant from categories that carry weight in the
cross-type margins. It is not, however, a divergence between the two
representations, and it does not vanish when they coincide: if $q_A=p_A$ and
$q_B=p_B$, it reduces to
$2b\,[a\,p_A^{\top}D_{AA}p_A + g\,p_B^{\top}D_{BB}p_B + (a+g)\,p_A^{\top}D_{AB}p_B]$,
which grows with $b$ and with the underlying diversity of the unit. The fifth
term is the Rao--Stirling quadratic form of the stacked cross-block marginals,
scaled by $b^2$.

Equations~\eqref{eq:x4expand} and \eqref{eq:x5expand} also show that both
terms pool within-$A$, within-$B$ and between-type dissimilarities. The
five-term identity is therefore not a refinement of the conventional
three-block partition of $P$. The first three terms isolate the parts of the
three dissimilarity blocks that originate in the pure within-type
distributions, whereas the fourth and fifth terms collect the parts that
involve the cross-block margins, whichever block of $D$ they fall in. The
labels used below, interaction and cross-marginal (or cross-block) diversity,
thus refer to the origin of the probability mass and not to a single block of
$D$. Together the two terms carry quadratic-form mass $4b(a+g)+4b^2=4b(1-b)$,
so that their share of the index is not negligible whenever $b$ is not small.

Two qualifications prevent over-interpretation. First, the last term uses the
cross-block matrix through its row and column margins. It does not retain the
full matching pattern of particular $A$ categories to particular $B$
categories. Two cross-block matrices with the same margins yield the same last
term. Second, the five components are not statistically independent.
Equation~\eqref{eq:weights} makes the weights shares of a common total. An
increase in the mass of one block necessarily reduces the relative mass
available to others. The decomposition is exact; independence is neither
claimed nor required.

A related interpretive issue concerns the weighted terms. The $A$-within
regressor is $a^2p_A^{\top}D_{AA}p_A$, not the unweighted within-$A$ index
alone. Its empirical coefficient therefore combines variation in within-type
dispersion with variation in the share of the profile assigned to type $A$.
Entering unweighted indices and weights separately would answer another
question, but the five terms would no longer sum to the aggregate in the form
needed for the restriction test. We retain the exact identity and interpret
the components as weighted profiles.

\subsection{The aggregate index as a restricted empirical model}
\label{sec:restriction}

Let $x_{ir}$ denote component $r$ for unit $i$, $r=1,\ldots,5$, and
$RS_i=\sum_r x_{ir}$. Consider a generalised linear model with linear
predictor
\begin{equation}
\eta_i=Z_i^{\top}\theta+\delta RS_i,
\label{eq:aggregate_model}
\end{equation}
where $Z_i$ contains controls. Substitution gives
\begin{equation}
\eta_i=Z_i^{\top}\theta+\delta x_{i1}+\cdots+\delta x_{i5}.
\end{equation}
The aggregate specification is therefore nested in
\begin{equation}
\eta_i=Z_i^{\top}\theta+\delta_1x_{i1}+\cdots+\delta_5x_{i5}
\label{eq:unrestricted_model}
\end{equation}
under
\begin{equation}
H_0:\delta_1=\delta_2=\cdots=\delta_5.
\label{eq:equality}
\end{equation}
This result applies to linear, logit and count models whenever the index enters
the linear predictor in the same way.

The scope of the test depends on the content of $Z_i$. Each weighted
component combines a measure of dispersion with a power or product of the
block shares $a_i$, $b_i$ and $g_i$. When the shares are not included in
$Z_i$, a rejection of Equation~\eqref{eq:equality} can arise because the
forms of diversity have different conditional associations with the outcome,
but also because the type composition of a unit is itself associated with the
outcome, even when dispersion is not. In either case the rejection indicates
that $RS_i$ alone is an inadequate summary given $Z_i$. The two sources can be
separated by adding two of the shares, for instance $a_i$ and $g_i$, to
$Z_i$; since $b_i=(1-a_i-g_i)/2$, this leaves the nesting of
Equation~\eqref{eq:aggregate_model} in Equation~\eqref{eq:unrestricted_model}
unchanged.

The coefficient in Equation~\eqref{eq:aggregate_model} should not be described
as the arithmetic sum of the unrestricted coefficients. If
Equation~\eqref{eq:unrestricted_model} is the population linear conditional
mean, let tildes denote residuals after linear projection on $Z_i$. The
coefficient in the restricted linear projection is then
\begin{equation}
\delta_{\mathrm{agg}}
=
\sum_{r=1}^{5}\delta_r
\frac{\operatorname{Cov}(\widetilde{RS},\widetilde{x}_r)}
{\operatorname{Var}(\widetilde{RS})}.
\label{eq:weightedcoefficient}
\end{equation}
The weights sum to one but need not be equal or positive. In nonlinear models
there is no equally simple coefficient mapping. The appropriate empirical
claim is thus that aggregation imposes equality and can conceal heterogeneity,
not that positive and negative coefficients cancel arithmetically.

\subsection{Where the decomposition can be used}

The identity is not specific to papers, JEL codes or citation outcomes. Its
five-term form can be computed for any unit of analysis satisfying three
conditions:
\begin{enumerate}
  \item the categories form two disjoint, substantively meaningful types;
  \item an observed relation or co-occurrence matrix can be partitioned into
  two within-type blocks and one cross-type block, or the unified abundance
  vector has an equivalent within/cross additive construction; and
  \item dissimilarities, including cross-type dissimilarities, are defined on
  a common scale.
\end{enumerate}
The two types need not contain the same number of categories and need not have
comparable marginal distributions.

If only a unified abundance vector is observed, dividing its coordinates into
two types still yields the familiar three terms---within $A$, within $B$ and
between $A$ and $B$. The fourth and fifth terms require information about the
within-block and cross-block sources of that vector. This boundary separates
the general value of typed reporting from the stronger five-term claim.

Two further cases should be distinguished. When the analyst starts from a
unit's direct category shares but builds $C$ by restricting an external or
corpus-level co-occurrence matrix to the unit's categories, the
degree-weighted marginal $P$ generally differs from the direct shares, so that
the aggregate index itself changes. Conversely, when $C$ is built as the outer
product $PP^{\top}$ of a direct share vector, the aggregate is unchanged but
$q_A=p_A$ and $q_B=p_B$ by construction, and the fourth and fifth terms then
reflect only the algebraic split of the mass of each type rather than distinct
information on cross-type co-occurrence. The five-term refinement is
informative when the within-block and cross-block margins are observed, or
estimated, separately.

The restriction on cross-type dissimilarities is substantive, not merely
technical. It is sensible to combine technology and application classes if
their relatedness can be estimated from repeated co-occurrence in patents or
products. It is not sensible to combine arbitrary labels simply because both
are available. The decomposition makes a defensible unified index more
transparent; it does not make an indefensible index valid.

\section{Empirical Illustration: Topics and Methods in Economics}
\label{sec:application}

\subsection{Data and corpus}

The empirical analysis uses OpenAlex, an open index of scholarly works,
authors, venues, institutions and citation relations
\citep{priem2022openalex}. The source extraction was completed in January 2025.
The publication corpus covers 2008--2019 and contains 282,942 deduplicated
works for which OpenAlex records economics as the primary field. It includes
peer-reviewed journal publications and selected working-paper series.

For each work we collect publication year, venue, citation counts at fixed
horizons, references, open-access status, authors and their affiliations. We
also construct team-level measures of author citedness and institutional
position. A weighted co-authorship network supplies affiliation PageRank.
Venue citedness is measured by the two-year mean citedness recorded in the
OpenAlex source metadata.

OpenAlex's economics field is broader than the population that economists
would ordinarily define as the discipline. Sustainability, PLoS ONE and health
policy outlets are visible in the corpus, alongside economics journals and
working-paper series. Appendix Table~\ref{tab:topentities} reports the most
frequent venues and affiliations. This breadth is useful for generating
variation in the illustration but limits claims about economics narrowly
defined. A peer-reviewed-only specification is reported as a sample
sensitivity check.

The estimation sample contains 245,663 publications from 2009--2019 with
complete controls and at least two typed category assignments. Conditioning on
two or more categories means that the application studies variation among
publications with non-degenerate category profiles. It does not compare
categorically specialised publications with diversified ones, and the
empirical results should not be read as the average return to becoming
interdisciplinary. Of the estimation sample, 50,654 publications receive more
than ten citations within five years. The reference-based novelty measure is
defined for 189,418 publications.

\input{tables/tab1_descriptives.tex}

\subsection{Typed JEL classification}
\label{sec:classification}

The American Economic Association's JEL taxonomy supplies a standard
classification of economics research. Because author-supplied codes are not
available consistently across the corpus, publications are classified from
their titles, abstracts and keywords using Llama-3.3-70B
\citep{grattafiori2024llama}, queried with temperature 0 and top-p 0.1. The
prompt asks the model to identify the methodological approaches used in a
publication, whether stated or implied, and the substantive domains it
addresses, to map both to JEL codes, and to label each assignment as
methodological or thematic. Although the labelling rule refers to methods that
a paper develops or extends or that are central to its contribution, the first
task asks for the approaches used. The methodological block should therefore
be read as recording the methods that a publication uses or describes in its
abstract, and not only its methodological contributions: 65.4 per cent of the
estimation sample carries at least two distinct methodological assignments.
Only 7.8 per cent of the methodological assignments fall outside the C
family. A second model, DeepSeek-V4-Pro, assigns the same type to 97.8 per
cent of the codes it shares with Llama on a random sample of 5,000
publications, consistently with the human validation described below
(Appendix~\ref{app:referee}).
In the
calculation, a code assignment is typed, so the theme and method blocks are
disjoint even when the underlying JEL taxonomy is common to both.

The classification returns approximately five to seven assignments per
publication. All assignments are checked against the official three-character
JEL list; invalid assignments are removed and two-character assignments are
mapped to the canonical form. Methodological assignments are concentrated in
the C family, whereas the thematic assignments cover the substantive JEL
domains. Table~\ref{tab:jelcodes} reports the most frequent assignments.

\input{tables/tab2_jel_codes.tex}

Two validation exercises accompany the classification. First, 800 randomly
selected publications were manually inspected against author-provided codes
when available. Second, twenty economists completed 800 blinded
abstract-level assessments. Each assessment displayed a title, abstract and
candidate JEL code; half displayed a model assignment and half a randomly
drawn code. Evaluators accepted 78.8 per cent of model assignments and 2.8 per
cent of random assignments. The exercise supports the relevance of individual
assignments. It does not establish that every code set is complete, and the
random-code comparison is a low bar relative to distinguishing among plausible
neighbouring codes. Appendix~\ref{app:prompt} reproduces the prompt and records
these limits.

\subsection{Co-occurrence matrices, dissimilarity and components}
\label{sec:construction}

For publication year $t$, we estimate relatedness from a rolling
three-cohort window ending at $t$. At the lower boundary of the extraction,
the window uses the cohorts available in the data. For every publication in
the window, we form the union of its typed assignments and the assignments of
its cited references, then increment each unordered category pair in that
union. This produces a category-by-category co-occurrence matrix in which
each JEL code occupies a single row, whatever the type it receives in a given
publication; the type is applied when the matrix is restricted to the
assignments of a focal publication. Since only 0.3 per cent of C-family
assignments are thematic and 7.8 per cent of methodological assignments fall
outside the C family, a code rarely appears with both types.

Rows of the cohort matrix are normalised, cosine similarities are calculated
between their profiles, and dissimilarity is defined as
\begin{equation}
D=1-\text{cosine similarity},
\end{equation}
with a zero diagonal and negative numerical artefacts set to zero. Thus $D$
captures empirical separation in the cohort knowledge space rather than a
distance imposed from an external classification tree.

For a focal publication we restrict the cohort matrix to its own typed
assignments. We then compute the three block weights and four marginal vectors
of Section~\ref{sec:framework}. Type $A$ is the thematic block and type $B$ the
methodological block. The five terms are labelled thematic diversity,
methodological diversity, methodological-domain diversity, interaction, and
methodological-domain cross-block diversity in the tables. The third label
corresponds to the $A$--$B$ term of Equation~\eqref{eq:blockdecomp}; the last
corresponds to cross-marginal diversity.

Two features of this construction affect the interpretation of the
components. First, the focal matrix $C$ is not built from the publication's
own category proportions: each pair of its categories is weighted by the
frequency with which that pair co-occurs in the cohort. Frequent combinations
of codes therefore receive more weight in the block shares and marginals than
rare ones, and $C$ and $D$ derive from the same cohort matrix. The resulting
index differs from a paper-level Rao--Stirling index computed with uniform
category shares. Second, since the cohort matrix increments only pairs of
distinct categories, its diagonal is zero. A publication with fewer than two
methodological assignments therefore has $S_{BB}=0$ and $g=0$, which sets to
zero both methodological diversity and methodological-domain diversity, the
latter being weighted by $ag$. For a publication with a single
methodological assignment, the distance between that method and the
publication's domains enters only the interaction and cross-block terms. In
the full sample, methodological-domain diversity thus combines the distance
between methods and domains with the fact of carrying at least two
methodological assignments. Appendix Table~\ref{tab:methsub} reports the
estimates for the 160,767 publications that carry at least two.

\begin{figure}[!htbp]
\centering
\includegraphics[width=0.82\textwidth]{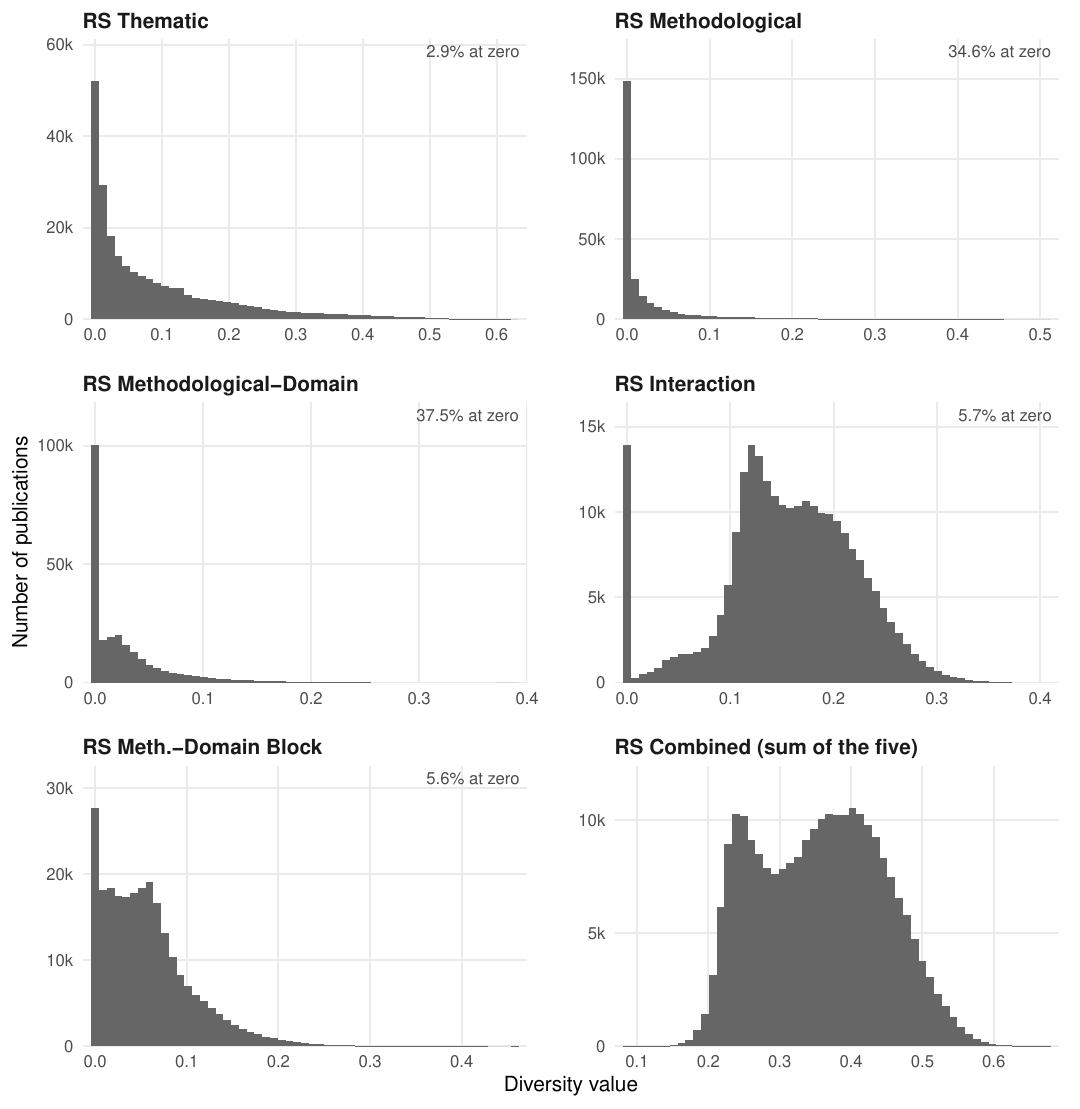}
\caption{Distribution of the five decomposed terms and the aggregate
Rao--Stirling index. The components sum to the aggregate for every
publication.}
\label{fig:rsdist}
\end{figure}

The mean weights are $a=0.436$, $b=0.189$ and $g=0.186$. The identity
$a+2b+g=1$ holds, and the five terms reproduce the aggregate index to machine
precision for all 245,663 publications. Figure~\ref{fig:rsdist} shows their
distributions. The interaction term is the largest contributor on average.
Methodological diversity has the smallest mean and is zero for 34.6 per cent
of the sample, the publications with fewer than two methodological
assignments.

Table~\ref{tab:rscorr} reports the component correlations. Their signs partly
reflect the common-share constraint. In particular, thematic diversity is
negatively correlated with each of the other four components, while the two
terms containing powers of $b$ are positively correlated. The aggregate is
most strongly correlated with the interaction term and only weakly with
methodological diversity. The table is descriptive evidence about how this
implementation composes the total, not evidence that the terms are
independent.

\input{tables/tab4_rs_correlations.tex}

\section{Econometric Specification}
\label{sec:econometrics}

Citation counts are non-negative, strongly right-skewed
and overdispersed. We use a two-part threshold model and treat quantile
regression as a distributional robustness exercise.

\subsection{Citation-threshold model}

The first part is a logit model for receiving more than ten citations within
five years:
\begin{equation}
\Pr(c_{i,5}>10\mid X_i)
=\frac{\exp(X_i\beta)}{1+\exp(X_i\beta)}.
\label{eq:logit}
\end{equation}
Ten citations is close to the third quartile of the sample distribution. It
should therefore be understood as a threshold for moderate citation success,
not as the first moment at which a publication becomes visible.

The second part models five-year citations among publications above the
threshold using a truncated negative binomial:
\begin{equation}
f(c_{i,5}\mid c_{i,5}>10,X_i)
=\frac{g(c_{i,5}\mid X_i)}{1-G(10\mid X_i)},
\qquad \log(\mu_i)=X_i\gamma.
\label{eq:tnb}
\end{equation}
The control set is unchanged across the two parts: open-access status, log
references, average team h-index, log authors, log journal citedness, log
country and institutional breadth, log affiliation PageRank, and publication
year fixed effects. Counts and journal citedness enter as $\log(1+x)$, and the
average h-index enters in levels. Affiliation PageRank is the maximum PageRank
among the affiliations of a publication in the weighted co-authorship network
and enters as $\log(x+10^{-5})$, because its values are small and some are
zero. The h-index and journal citedness are taken from the January 2025
OpenAlex snapshot and the co-authorship network covers 2008--2019, so that
these three controls are not strictly pre-publication measures (Appendix
Table~\ref{tab:lookahead}).

Every outcome table reports six specifications: the aggregate index; each of
the three substantively labelled components entered separately; the three
entered jointly; and the full five-component decomposition. The first and last
are the central comparison because they are the restricted and unrestricted
models in Section~\ref{sec:restriction}.

\subsection{Robustness outcomes}

Quantile regressions use
$\log(1+c_{i,5})$ and are estimated at
$\tau\in\{0.10,0.25,0.50,0.75,0.90,0.95\}$ with
Hendricks--Koenker standard errors \citep{koenker1978regression,
koenker2005quantile}. They establish whether the component pattern is confined
to the conditional mean or threshold specification.

We also relate the components to reference-based novelty and conventionality
following \citet{lee2015creativity}. For each publication we calculate the
historical frequency of JEL-code pairs in its references over the preceding
three years. Novelty is $-\log(1+q_{10})$ and conventionality is
$\log(1+q_{50})$, where $q_{10}$ and $q_{50}$ are percentiles of that frequency
distribution. These outcomes share inputs with the diversity construction and
are therefore not independent validation. They are reported only to show how
the component profiles relate to an established recombination measure.

All estimates are conditional associations. Diversity profiles are not
randomly assigned, and the models do not remove unobserved quality, selection
into venues, or all author heterogeneity. Fixed-effect exercises and sample
restrictions indicate how much of the baseline pattern survives stronger
conditioning.

\section{Results: What the Aggregate Leaves Unresolved}
\label{sec:results}

\subsection{Testing the aggregation restriction}

The central empirical result is the rejection of
Equation~\eqref{eq:equality}. Comparing the aggregate and full-decomposition
specifications produces a likelihood-ratio statistic of 412.4 on four degrees
of freedom in the logit part and 104.4 on four degrees of freedom in the
truncated-count part. Both $p$-values are below $10^{-20}$. The gain in fit is
also larger than the penalty imposed by the Bayesian information criterion.
The largest variance inflation factor among the five terms is 2.39.

These tests show that, in this application, the five blocks do not have a
common conditional association with citations. They do not show that every
coefficient is causal or that the same ordering will occur in another field.
Nor does rejection imply that the aggregate index is arithmetically ``made
zero'' by particular coefficients. It means that the common-slope
representation is empirically inadequate relative to the unrestricted
representation.

The likelihood-ratio statistics use the model likelihood, which ignores the
dependence among publications that share a journal or an author. With
standard errors clustered by journal, reported at the foot of
Tables~\ref{tab:logit5} and~\ref{tab:tnb5}, the Wald statistics fall to 102.1
and 17.2, and the restriction remains rejected at the 1 per cent level or
better in both parts of the model, as it is with two-way clustering by
journal and first author and in all the fixed-effect specifications (Appendix
Table~\ref{tab:ref_wald}). When the block shares are added to the controls,
the restriction is still rejected in the threshold logit but not in the count
model (Appendix~\ref{app:referee}).

\subsection{Threshold crossing}

Table~\ref{tab:logit5} reports the logit results. The aggregate index has a
positive coefficient of 0.443. In the full decomposition, thematic diversity
is positive at 1.028, while methodological-domain diversity is negative at
$-0.852$. The interaction term is positive, methodological-domain cross-block diversity
negative, and
methodological diversity is not statistically distinguishable from zero.
With standard errors clustered by journal, the thematic,
methodological-domain and interaction coefficients are significant at the
1 per cent level or better, the cross-block coefficient only at the 10 per
cent level.

\input{tables/tab7_hurdle_logit_5y.tex}

The comparison clarifies what is lost in the scalar. The aggregate coefficient
cannot indicate whether its association is located within themes, within
methods, between the two types, or in the cross-block margins. The full model
shows that these locations differ in sign and magnitude. Entering only one
component at a time is also insufficient: methodological diversity is negative
when entered alone and becomes small and positive when the remaining blocks
are included, illustrating the dependence induced by the shared identity.

\subsection{Citation counts above the threshold}

Table~\ref{tab:tnb5} reports the truncated negative-binomial estimates. The
aggregate coefficient is 0.067 and is not statistically distinguishable from
zero. The full decomposition again rejects a uniform reading: the Wald
statistic for equal slopes is 17.2 with standard errors clustered by journal.
The thematic coefficient is 0.340, significant at the 10 per cent level. The
methodological-domain ($-0.426$) and cross-block ($-0.363$) coefficients are
negative but, with clustered standard errors, not statistically significant,
and neither are methodological diversity and the interaction term. At the
intensive margin the heterogeneity is therefore established by the joint
test rather than by individual coefficients.

\input{tables/tab8_hurdle_tnb_5y.tex}

It would be incorrect to describe the aggregate null as the arithmetic
cancellation of the positive and negative coefficients. The component
distributions have different variances and covariances, and the model is
nonlinear. The defensible conclusion is narrower and more useful: an
insignificant aggregate coefficient coexists with statistically and
substantively heterogeneous coefficients on terms that sum exactly to the
aggregate.

\subsection{Magnitudes}

Table~\ref{tab:effectsizes} translates the full specification into changes
associated with moves along each component's observed distribution. Moving
thematic diversity from its twenty-fifth to seventy-fifth percentile raises
the predicted probability of exceeding ten citations by 1.58 percentage
points, increases the predicted citation count above the threshold by 0.97,
and raises the ninetieth conditional quantile by 4.9 per cent. The
corresponding move in methodological-domain diversity reduces those outcomes
by 0.39 percentage points, 0.36 citations and 1.6 per cent. Methodological-domain cross-block diversity has a further negative association. Methodological diversity produces
small changes even when moved from its twenty-fifth to ninetieth percentile.

\begingroup
\setlength{\tabcolsep}{4pt}
\input{tables/tabA_effect_sizes.tex}
\endgroup

These magnitudes are modest relative to journal citedness and reference count.
Their relevance to the decomposition is not that diversity dominates the
citation process. It is that empirically distinct contributions are obscured
by a scalar whose components are constrained to share a coefficient.

\subsection{Robustness and boundaries}
\label{sec:robustness}

The appendix collects the robustness exercises. Five findings are
most relevant to the claims of this paper.

First, the main contrast survives when citations are measured over three rather
than five years. Thematic diversity remains positive, whereas the methodological-domain and methodological-domain cross-block
coefficients remain negative or null across the three-year
models. The interaction and methodological terms are less stable. The aggregate
index is not statistically significant in either part of the three-year
threshold model or in the three-year ninetieth-quantile regression.

Second, the quantile regressions reproduce the component ordering. At the
ninetieth conditional quantile, thematic diversity and the interaction term
are positive; methodological-domain diversity and methodological-domain cross-block diversity
are negative; and methodological diversity is not distinguishable from zero.
Across the six quantiles, the negative methodological-domain and methodological-domain cross-block
coefficients become larger in absolute value toward the upper conditional tail.
Because these are conditional quantiles, the exercise describes distributional
heterogeneity after the observed controls; it does not identify a separate
class of elite venues or authors.

Third, alternative definitions of the threshold qualify the pattern.
Thematic diversity remains positive across absolute and field-year thresholds.
Methodological-domain diversity is negative at absolute thresholds of zero,
one, five and ten citations, but is not significant at the field-year top
decile or top ventile. At the relative thresholds, methodological diversity and methodological-domain cross-block diversity are
instead positive and precisely estimated. These
changes are a reason to avoid interpreting the empirical ordering as invariant
to the outcome definition. The sample of publications with at least two
methodological assignments points in the same direction (Appendix
Table~\ref{tab:methsub}). In that sample methodological diversity is positive
in the threshold logit (0.681), the cross-block term is not statistically
significant in any of the three models, and none of the five components is
significant in the truncated count model, which is estimated on 34,542
publications. Part of the null full-sample coefficient of methodological
diversity may therefore reflect the mechanical zeros described in
Section~\ref{sec:construction} rather than the absence of an association.

Fourth, fixed effects narrow the result further. The thematic coefficient
remains positive in the within-author and within-journal-year exercises.
Methodological-domain diversity is not significant within authors and survives
only the journal-year logit specification. The methodological-domain cross-block coefficient is negative in all four fixed-effect columns and statistically significant in
three. Journal heterogeneity is also substantial: interactions with
top-quartile journal citedness are positive and often large; Table~\ref{tab:het_journal_implied} reports the implied coefficients for
top-quartile journals with their standard errors.
The two kinds of adjustment do not move the estimates in the same direction.
Methodological diversity and the cross-block term are positive at the
field-year relative thresholds but negative within journal-years
(significantly so for the cross-block term in both columns and for
methodological diversity in the linear model), which suggests that
normalising by the citation norms of topics and conditioning on the venue
capture different sources of heterogeneity; we do not attempt to separate
them here. The author fixed-effects logit is estimated by unconditional
maximum likelihood and, given the short author panels, may be affected by
incidental-parameter bias; a conditional logit gives a somewhat smaller
thematic coefficient (0.616) and confirms that methodological-domain
diversity is not significant within authors (Appendix~\ref{app:referee}). Finally, dropping the 2017--2019 cohorts, closest
to the metadata snapshot, attenuates the thematic coefficient in the
truncated count model to 0.178, significant only at the 10 per cent level,
and makes the interaction coefficient negative (Appendix
Table~\ref{tab:sensitivity}).
These results make the empirical exercise a demonstration of component
heterogeneity, not evidence for a general penalty attached to a specific
research configuration.

Fifth, Appendix~\ref{app:referee} reports further checks. Thematic diversity
remains positive and methodological-domain diversity negative in the
threshold logit with topic-by-year fixed effects, without the three controls
measured after publication, and with field-weighted citation impact as the
outcome. Two results qualify the baseline. Adding the block shares to the
controls makes the thematic coefficient small and not significant, which
suggests that the positive thematic association is carried largely by the
share of the profile assigned to themes. Recomputing the components with
paper-level rather than cohort weights leaves the rejection of the
restriction and the positive thematic coefficient unchanged, but makes the
methodological-domain coefficient imprecise and unstable in sign.

The novelty results serve a separate, limited purpose. In the full
decomposition, all five components are positively associated with the novelty
measure and negatively associated with conventionality. The citation and
novelty coefficients therefore do not reduce to the same ranking of
components. Since both constructs depend on the JEL classification and related
co-occurrence information, the comparison is descriptive and is not used to
validate the citation estimates.

\input{sec_universities.tex}

\section{Discussion}
\label{sec:discussion}

\subsection{What the decomposition adds}

The central claim concerns measurement. A Rao--Stirling category space with two
types has an observable block composition. Reporting it shows whether diversity
is located mainly within the first type, within the second, between their pure
distributions, or in the distributions induced by cross-type co-occurrences.

This differs from separating variety, balance and disparity. Those dimensions
describe how diversity is produced by the number, distribution and distance of
categories. The block terms describe where in a typed category architecture
the diversity resides. An application could therefore report both. For
example, within-technology diversity in a patent portfolio could itself be
analysed in terms of variety, balance and disparity, while the block
decomposition would distinguish it from within-application and
technology--application contributions.

The exact identity also provides a practical model diagnostic. Researchers
often enter a diversity score as an explanatory variable and interpret its
coefficient as the association of ``diversity'' with an outcome. If component
coefficients are sufficiently similar, the aggregate may be an economical and
adequate representation. If equality is rejected and the differences are
substantively meaningful, the aggregate coefficient is incomplete. The
decomposition therefore does not prescribe disaggregation in every
application. It makes the aggregation decision testable.

A minimal reporting sequence follows from this logic. Analysts should first
state the type boundary and justify cross-type distances. They can then report
the aggregate together with the mean or distribution of
$\mathcal{T}$, verifying that the components sum to the total. If the index is
used in an outcome model, the common-coefficient restriction should be tested.
Only when that restriction is empirically adequate should the aggregate slope
be read as a sufficient summary. Sensitivity to category assignment and the
dissimilarity matrix remains necessary in either case. This sequence preserves
the economy of a scalar while showing when its compression becomes
consequential.

\subsection{What the economics application establishes}

In this sample, the aggregate correlates most with the interaction term and
only weakly with methodological diversity. The common-coefficient restriction
is rejected in both parts of the main citation model, while thematic, methodological-domain and methodological-domain cross-block
diversity have different conditional associations
with citations. The block composition consequently changes the empirical
description; it is not only an algebraic restatement.

The application does not establish that thematic breadth causes citations, or
that distance between methods and domains is generally penalised. The first
association is comparatively stable to author and journal-year fixed effects,
although part of it is carried by the share of the profile assigned to themes;
the second is not. Citation outcomes are also only one part of the value of
research. Interdisciplinary work can reach policy, professional and public
audiences not represented in scholarly citations
\citep{deste2023societal}. The appropriate reading is therefore conditional:
for this sector, classification and outcome, the aggregate score does not
preserve the heterogeneity present in its components.

The university-level analysis extends this conclusion to the organisations
that research assessment compares. Across 853 universities the equal-slope
restriction is again rejected, universities with nearly identical aggregate
scores have markedly different profiles, and within-country rankings by the
aggregate index depart substantially from a reference ranking that weights
each component by its publication-level association with citations. The mean
rank correlation across 24 countries is 0.45, and 65 per cent of the
universities in the national top 10 per cent by the aggregate are not in the
top 10 per cent of the reference ranking. The differences follow the
composition of diversity, and the lower position of private universities
under the aggregate index reflects their lower aggregate scores rather than
ownership as such. Since the reference weights are conditional associations estimated
in one specification, these figures measure the sensitivity of rankings to
the choice of indicator rather than identifying a correct ranking.

\subsection{Implications for research and innovation policy}

The decomposition is most useful where indicators support, rather than
replace, substantive evaluation. Responsible-assessment initiatives caution
against reducing research quality to a single metric, yet empirical work shows
that metric and ranking effects remain embedded in evaluation
\citep{morganthomas2024beyond}. A block report keeps distinct sources of the
index visible. It cannot turn diversity into quality, but it can stop those
sources from being treated as interchangeable quantities. The
university-level results of Section~\ref{sec:universities} suggest that the
choice is not neutral in practice: in the national systems examined, a
ranking based on the aggregate index would tend to favour universities whose
diversity lies in method--domain distance and, where private universities are
numerous, public over private universities.

For programme evaluation, the components can align indicators more closely
with programme design. A funding intervention intended to broaden substantive
problem coverage should not be evaluated with a score dominated by
methodological or organisational diversity. A programme intended to connect
scientific fields with application sectors should report the between-type and
cross-marginal components explicitly. Recent evaluation of synthesis programmes
already distinguishes knowledge absorption from integration
\citep{jin2026synthesis}; typed block decompositions offer a complementary way
to align a composite indicator with the mechanism an intervention targets.

For portfolio management, the identity also separates scale from composition.
Two portfolios can have the same aggregate diversity while allocating that
diversity to different blocks. Whether this difference is desirable depends on
the objective of the portfolio. The method supplies the description needed for
that judgement but does not supply the objective or the weights that policy
makers should attach to the components.

\subsection{Limitations and research agenda}

The general decomposition and the empirical illustration have distinct
limitations. The identity assumes that the two types occupy a defensible common
dissimilarity space. Cross-type distances can be difficult to interpret, and
the final term retains only the margins of the cross-block matrix. Future work
could supplement the five additive terms with measures of the internal
matching or network structure of the cross block.

The component values also inherit every choice made in constructing the
underlying Rao--Stirling index: category resolution, abundance weights,
normalisation, similarity measure and time window. In the application,
abundance is derived from cohort co-occurrence frequencies rather than from a
publication's own category proportions (Section~\ref{sec:construction}), so
that frequent combinations of codes weigh more than rare ones. Decomposition
increases
transparency but does not eliminate measurement uncertainty. Sensitivity to
these choices is well documented in research on interdisciplinarity
\citep{wang2020consistency, zwanenburg2022toward,
leydesdorff2019interdisciplinarity}.

In the application, the JEL profiles are generated from titles and abstracts by
a language model. The validation supports the relevance of proposed codes but
does not establish complete recall, fine-grained agreement among plausible
codes, or equivalence to author assignments. Because the prompt requests a
relatively rich set of assignments, it may compress variation in category
counts. The method/theme distinction also captures how the publication is
described in its abstract, not direct observation of research practice.

The sample is conditioned on non-degenerate profiles and contains a broad
OpenAlex definition of economics. The baseline controls include author and
venue measures taken from a 2025 snapshot and an affiliation network built
over the full observation window, so they should not be interpreted as
strictly pre-publication variables. The analysis is associational, standard errors clustered by journal do not
capture every dependence induced by shared authors and cohort matrices, and
the strongest negative substantive
coefficient does not survive author fixed effects. These limitations rule out
causal and universal claims while leaving the nested restriction test as an
informative description of this data.

Applications can next compare decompositions across alternative distance
matrices and category resolutions, while simulation work establishes the
finite-sample behaviour of the equality test when components are estimated
with error. The most direct policy extension would test whether rankings or
funding decisions change when evaluators see the component profile rather than
the aggregate alone. Such a design would study decisions themselves instead of
using citations as an indirect evaluative outcome.

\section{Conclusion}
\label{sec:conclusion}

A Rao--Stirling score over two category types is not an indivisible quantity.
It is the exact sum of five block contributions. Two describe diversity within
each type, one describes diversity between their pure distributions, and two
describe the contribution of cross-block marginals and their relation to the
within-block distributions. The decomposition leaves the original index
unchanged while making its composition visible.

This matters empirically because a model using the aggregate constrains the
five component coefficients to equality. In 245,663 economics publications,
that restriction is rejected in both parts of the main citation model.
Thematic, methodological-domain and methodological-domain cross-block diversity
do not have a common
conditional association with citations. Robustness exercises narrow the
substantive interpretation, especially for the negative methodological-domain coefficient, but reinforce the measurement conclusion: the aggregate is not an
adequate account of the component pattern in this application.
The same restriction is rejected when publications are averaged over 853
universities, and within-country rankings based on the aggregate index differ
substantially from rankings that weight its components by their association
with citations, in a direction that follows the composition of diversity.

The three-block type partition is available wherever two disjoint category
types share a meaningful Rao--Stirling space. When the category vector also has
observable within-block and cross-block origins, the five-term refinement
separates their additional contribution. Its use is diagnostic rather than
prescriptive: it allows researchers, evaluators and portfolio managers to see
which forms of diversity a scalar has combined and to test whether treating
them as equivalent is supported by the data.

\section*{Data availability}

OpenAlex source records are publicly accessible; the extraction used in this
paper was completed in January 2025. Subject to final repository checks, the
authors will deposit in a public repository before publication the analysis
code, the OpenAlex identifiers of the publications, the derived typed JEL
assignments, the classification prompt and inference settings
(Llama-3.3-70B-Instruct, temperature 0, top-p 0.1), the table linking
publications to universities together with the type and ownership
classification of institutions used in Section~\ref{sec:universities}, and
the table-generating outputs.

\appendix
\newpage

\section{Classification Protocol}
\label{app:prompt}

The classification prompt supplied to Llama-3.3-70B was:

\begin{quote}\small\ttfamily\raggedright
As a JEL (Journal of Economic Literature) classification expert, analyze the
following academic paper details to provide a comprehensive JEL code
classification that captures both methodological and theoretical aspects of
the research.

TITLE: \{title\}

ABSTRACT: \{abstract\}

KEYWORDS: \{keywords\}

JEL CODE CATEGORIES: A: General Economics and Teaching; B: History of Economic
Thought, Methodology, and Heterodox Approaches; C: Mathematical and
Quantitative Methods; D: Microeconomics; E: Macroeconomics and Monetary
Economics; F: International Economics; G: Financial Economics; H: Public
Economics; I: Health, Education, and Welfare; J: Labor and Demographic
Economics; K: Law and Economics; L: Industrial Organization; M: Business
Administration and Business Economics; N: Economic History; O: Economic
Development, Innovation, Technological Change, and Growth; P: Political Economy
and Comparative Economic Systems; Q: Agricultural and Natural Resource
Economics; R: Urban, Rural, Regional, Real Estate, and Transportation
Economics; Y: Miscellaneous Categories; Z: Other Special Topics.

Your task is to: (1) first identify the key METHODOLOGICAL approaches used in
the research (both stated and implied); (2) then identify the main THEORETICAL
or SUBJECT MATTER areas addressed in the research; (3) map both aspects to
appropriate JEL codes.

When classifying codes: classify a code as METHODOLOGICAL when the paper is
developing new methods, extending existing methods, or when the methodological
approach is a significant focus of the paper's contribution; classify a code
as THEORETICAL when the paper is applying methods to study a particular
economic phenomenon, theory, or subject matter; consider the paper's primary
contribution when determining classification; base classifications on the
specific content of this paper rather than general assumptions about certain
code categories.

For each identified JEL code: (A) provide the code; (B) explain why this
classification fits this specific research based on evidence from the paper;
(C) indicate if it is primarily METHODOLOGICAL or THEORETICAL in nature.

Format your response as a pipe-separated list where each JEL classification is
presented as: JEL CODE | JUSTIFICATION | TYPE (METHODOLOGICAL or THEORETICAL).
Each JEL code should be on a new line. Provide a comprehensive set of codes
(approximately 5-7) that fully captures the research, ordered by relevance to
the paper's main focus. Each JEL CODE should be AT LEAST one letter and one
digit. Return ONLY the formatted list with no additional text.
\end{quote}

The model was queried with temperature 0 and top-p 0.1. Assignments labelled
METHODOLOGICAL form the methodological block and assignments labelled
THEORETICAL form the thematic block.

The validation exercises described in Section~\ref{sec:classification} have
three limits. First, they assess the relevance of individual codes to the
abstract, not the completeness of a code set or the agreement among plausible
neighbouring codes. Second, the evaluators did not assess the typing of
assignments as thematic or methodological, the distinction that defines the
two blocks of the decomposition; the typing is checked instead against a
second model, which assigns the same type to 97.8 per cent of the codes the two
models share (Appendix~\ref{app:referee}). Third, the first task of the prompt asks
for the methodological approaches used in the research, so that the
methodological block records methods used or described in the abstract rather
than methodological contributions alone.

\section{Corpus Composition}
\label{app:corpus}

\begin{figure}[!htbp]
\centering
\includegraphics[width=0.85\textwidth]{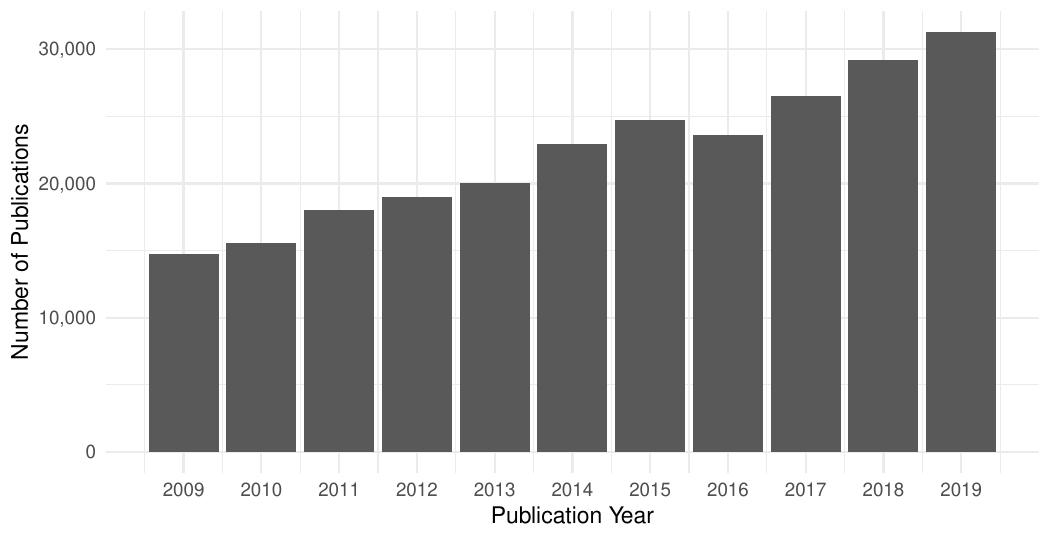}
\caption{Number of publications over time, estimation sample.}
\label{fig:pubyear}
\end{figure}

\input{tables/tab3_top_entities.tex}

\section{Three-Year Citation Window}
\label{app:three_year}

\input{tables/tab11_hurdle_logit_3y.tex}
\input{tables/tab12_hurdle_tnb_3y.tex}
\input{tables/tab13_qr90_cit3.tex}
\FloatBarrier
\section{Quantile Regression}
\label{app:quantile}

\input{tables/tab9_qr90_cit5.tex}

\begin{figure}[!htbp]
\centering
\includegraphics[width=0.86\textwidth]{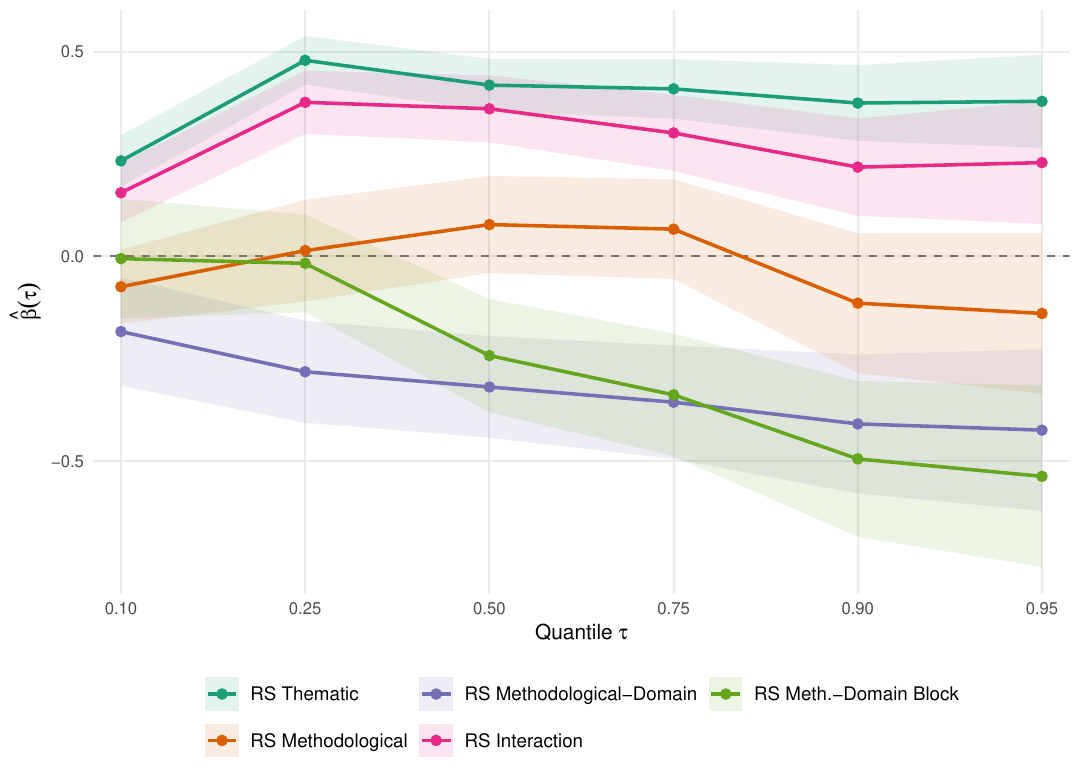}
\caption{Quantile process for the five Rao--Stirling components,
$\log(1+\mathrm{citations}_{5y})$, full decomposition. Shaded bands are
95 per cent Hendricks--Koenker confidence intervals.}
\label{fig:qrprocess}
\end{figure}

\input{tables/tabA_qr_process.tex}

\begin{figure}[!htbp]
\centering
\includegraphics[width=\textwidth]{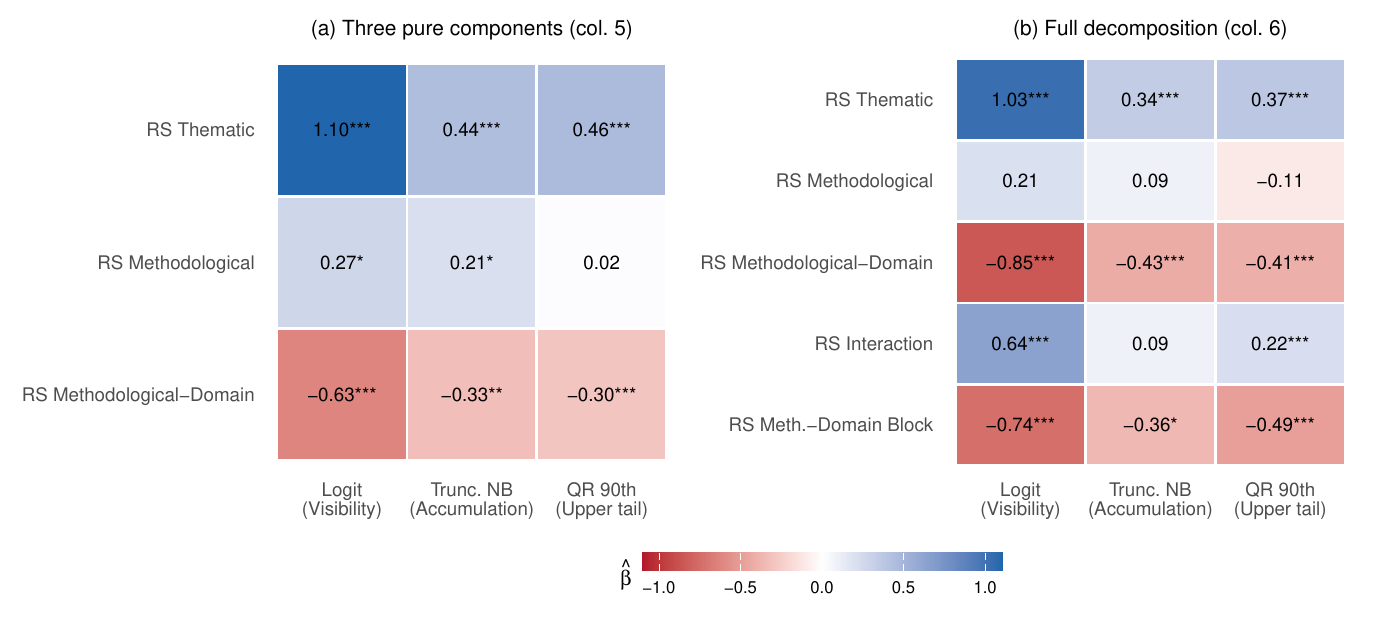}
\caption{Rao--Stirling coefficients across the three-component and
five-component specifications. Cell values are point estimates and colour
intensity reflects magnitude.}
\label{fig:heatmap}
\end{figure}
\FloatBarrier
\section{Novelty and Conventionality}
\label{app:novelty}

\input{tables/tab5_novelty_lee.tex}
\input{tables/tab6_conventionality_lee.tex}
\input{tables/tab10_qr90_novelty.tex}
\FloatBarrier
\section{Methodological Variation and Threshold Sensitivity}
\label{app:method_threshold}

\input{tables/tabA_methodological_subsample.tex}
\input{tables/tabA_threshold.tex}
\FloatBarrier
\section{Heterogeneity}
\label{app:heterogeneity}

\input{tables/tabA_het_high_journal_if.tex}
\input{tables/tabA_het_journal_implied.tex}
\input{tables/tabA_het_high_h.tex}
\input{tables/tabA_het_early_career.tex}
\FloatBarrier
\section{Fixed Effects, Timing and Sample Sensitivity}
\label{app:fixed_effects}

\input{tables/tabA_within_fe.tex}
\input{tables/tabA_lookahead.tex}
\input{tables/tabA_sensitivity.tex}

\input{app_referee.tex}

\input{app_universities.tex}

\newpage
\bibliography{references}

\end{document}

%% file: tables/tab1_descriptives.tex
\begin{table}[!htbp]
\centering
\caption{Descriptive Statistics of Bibliometric Variables (2009--2019)}
\label{tab:descriptives}
\footnotesize
\setlength{\tabcolsep}{4pt}
\resizebox{\ifdim\width>\textwidth\textwidth\else\width\fi}{!}{%
\begin{tabular}{lrrrrrrrr}
\toprule
Variable & Count & Mean & Std. Dev. & Min & 25\% & Median & 75\% & Max \\
\midrule
\multicolumn{9}{l}{\textit{Publication Characteristics}} \\
Number of Authors & 245,663 & 2.37 & 1.89 & 1.00 & 1.00 & 2.00 & 3.00 & 100.00 \\
Countries (Distinct) & 245,663 & 1.12 & 0.76 & 0.00 & 1.00 & 1.00 & 1.00 & 66.00 \\
Institutions (Distinct) & 245,663 & 1.63 & 1.81 & 0.00 & 1.00 & 1.00 & 2.00 & 405.00 \\
Nb. of References & 245,663 & 28.08 & 24.95 & 2.00 & 11.00 & 23.00 & 39.00 & 3,085.00 \\
\multicolumn{9}{l}{\textit{Citation Impact Measures}} \\
FWCI & 245,569 & 3.21 & 9.54 & 0.00 & 0.00 & 1.04 & 3.10 & 849.74 \\
Nb. of Citations & 245,663 & 22.92 & 85.56 & 0.00 & 2.00 & 6.00 & 20.00 & 13,246.00 \\
Citations (1-year) & 245,663 & 0.49 & 2.13 & 0.00 & 0.00 & 0.00 & 0.00 & 249.00 \\
Citations (3-year) & 245,663 & 3.88 & 11.22 & 0.00 & 0.00 & 1.00 & 4.00 & 949.00 \\
Citations (5-year) & 245,663 & 8.81 & 25.27 & 0.00 & 1.00 & 3.00 & 8.00 & 2,801.00 \\
\multicolumn{9}{l}{\textit{Quality Indicators}} \\
Journal Citedness (2-yr) & 245,663 & 2.46 & 16.12 & 0.00 & 0.31 & 1.05 & 2.08 & 1,575.00 \\
Author Avg h-index & 245,663 & 16.11 & 15.13 & 0.00 & 5.50 & 12.00 & 22.00 & 259.00 \\
Author Max h-index & 245,663 & 23.80 & 24.69 & 0.00 & 7.00 & 16.00 & 32.00 & 270.00 \\
\multicolumn{9}{l}{\textit{Institutional Network Indicators}} \\
Max Aff. Strength & 245,663 & 541.65 & 844.38 & 0.00 & 24.00 & 193.00 & 696.00 & 5,580.00 \\
Mean Aff. Strength & 245,663 & 375.13 & 562.99 & 0.00 & 21.00 & 152.00 & 487.50 & 5,580.00 \\
Max Aff. Betweenness & 245,663 & 0.002 & 0.003 & 0.000 & 0.000 & 0.001 & 0.003 & 0.018 \\
Mean Aff. Betweenness & 245,663 & 0.001 & 0.002 & 0.000 & 0.000 & 0.000 & 0.002 & 0.018 \\
Max Aff. Closeness & 245,663 & 0.272 & 0.123 & 0.000 & 0.271 & 0.316 & 0.350 & 0.395 \\
Mean Aff. Closeness & 245,663 & 0.263 & 0.118 & 0.000 & 0.265 & 0.306 & 0.335 & 0.395 \\
Max Aff. PageRank & 245,663 & 0.00052 & 0.00072 & 0.00000 & 0.00005 & 0.00023 & 0.00067 & 0.00467 \\
Mean Aff. PageRank & 245,663 & 0.00037 & 0.00049 & 0.00000 & 0.00004 & 0.00019 & 0.00049 & 0.00467 \\
\multicolumn{9}{l}{\textit{Novelty}} \\
Lee novelty, raw $q_{10}$ & 189,418 & 138.02 & 488.86 & 0.00 & 7.00 & 25.50 & 94.50 & 14,800.00 \\
\multicolumn{9}{l}{\textit{Rao--Stirling Components}} \\
RS Thematic & 245,663 & 0.093 & 0.110 & 0.000 & 0.009 & 0.050 & 0.137 & 0.627 \\
RS Methodological & 245,663 & 0.023 & 0.050 & 0.000 & 0.000 & 0.001 & 0.021 & 0.508 \\
RS Methodological-Domain & 245,663 & 0.028 & 0.041 & 0.000 & 0.000 & 0.012 & 0.038 & 0.389 \\
RS Interaction & 245,663 & 0.155 & 0.067 & 0.000 & 0.118 & 0.156 & 0.201 & 0.406 \\
RS Meth.-Domain Block & 245,663 & 0.057 & 0.049 & 0.000 & 0.020 & 0.049 & 0.080 & 0.458 \\
RS Combined & 245,663 & 0.356 & 0.088 & 0.086 & 0.280 & 0.359 & 0.424 & 0.674 \\
\bottomrule
\end{tabular}}
\begin{minipage}{\textwidth}\vspace{3pt}\scriptsize
\textit{Note:} Estimation sample of 245,663 publications (2009--2019) with complete controls and at least two assigned categories. FWCI and the Lee novelty index are reported for the subset of papers for which they are defined. Lee novelty is reported as the raw 10th percentile $q_{10}$ of the historical co-occurrence frequency, so that higher values indicate less novel recombination; the regressions use $-\log(1+q_{10})$.
\end{minipage}
\end{table}

%% file: tables/tab2_jel_codes.tex
\begin{table}[!htbp]
\centering
\caption{Distribution of Top 10 JEL Codes: Methodological and Thematic Classifications}
\label{tab:jelcodes}
\small
\begin{tabular}{l p{0.62\textwidth} r}
\toprule
JEL Code & Description & Frequency \\
\midrule
\multicolumn{3}{l}{\textit{Panel A: Methodological Classifications}} \\
C51 & Model Construction and Estimation & 34,566 \\
C10 & General Econometric and Statistical Methods & 26,544 \\
C53 & Forecasting and Prediction Methods; Simulation Methods & 25,312 \\
C32 & Multiple or Simultaneous Equation Models: Time-Series Models & 24,661 \\
C61 & Optimization Techniques; Programming Models & 23,578 \\
C93 & Field Experiments & 22,593 \\
C01 & Econometrics & 19,344 \\
C18 & Methodological Issues: General & 19,236 \\
C02 & Mathematical Methods & 16,664 \\
C15 & Statistical Simulation Methods: General & 16,020 \\
\addlinespace
\multicolumn{3}{l}{\textit{Panel B: Thematic Classifications}} \\
H51 & Government Expenditures and Health & 21,084 \\
I18 & Health: Government Policy; Regulation; Public Health & 20,892 \\
E44 & Financial Markets and the Macroeconomy & 16,357 \\
G12 & Asset Pricing; Trading Volume; Bond Interest Rates & 16,284 \\
P16 & Political Economy: Capitalist Systems & 14,935 \\
R11 & Regional Economic Activity: Growth, Development, Environmental Issues & 13,969 \\
G21 & Banks; Depository Institutions; Micro Finance Institutions & 13,405 \\
D12 & Consumer Economics: Empirical Analysis & 12,737 \\
I12 & Health Behavior & 12,735 \\
G01 & Financial Crises & 12,150 \\
\bottomrule
\end{tabular}
\begin{minipage}{\textwidth}\vspace{3pt}\scriptsize
\textit{Note:} Counts are numbers of publications in the estimation sample carrying the code; publications may be assigned several JEL codes. Panel A reports methodological contributions, Panel B substantive research domains, as separated by the LLM classification protocol.
\end{minipage}
\end{table}

%% file: tables/tab4_rs_correlations.tex
\begin{table}[!htbp]
\centering
\caption{Correlation Matrix of Rao--Stirling Diversity Measures}
\label{tab:rscorr}
\small
\resizebox{\ifdim\width>\textwidth\textwidth\else\width\fi}{!}{%
\begin{tabular}{lrrrrrr}
\toprule
 & Combined & Thematic & Methodological & Meth.-Domain & Interaction & Meth.-Dom. Block \\
\midrule
Combined & 1.000 &  &  &  &  &  \\
Thematic & 0.322 & 1.000 &  &  &  &  \\
Methodological & -0.089 & -0.370 & 1.000 &  &  &  \\
Meth.-Domain & 0.238 & -0.325 & 0.078 & 1.000 &  &  \\
Interaction & 0.566 & -0.379 & -0.155 & 0.173 & 1.000 &  \\
Meth.-Dom. Block & 0.204 & -0.499 & -0.216 & -0.000 & 0.531 & 1.000 \\
\bottomrule
\end{tabular}}
\begin{minipage}{\textwidth}\vspace{3pt}\scriptsize
\textit{Note:} Pearson correlations on the estimation sample (N = 245,663).
\end{minipage}
\end{table}

%% file: tables/tab7_hurdle_logit_5y.tex
\begin{table}[!htbp]
\centering
\caption{Hurdle Model --- Logit Component: $P(\text{Citations }5y > 10)$}
\label{tab:logit5}
\footnotesize
\setlength{\tabcolsep}{4pt}
\resizebox{\ifdim\width>\textwidth\textwidth\else\width\fi}{!}{%
\begin{tabular}{lcccccc}
\toprule
 & (1) & (2) & (3) & (4) & (5) & (6) \\
 & Combined & Thematic & Methodol. & Meth.-Dom. & Three comp. & Full decomp. \\
\midrule
RS Combined & $0.4427^{*}$ &  &  &  &  &  \\
 & (0.2118) &  &  &  &  &  \\
RS Thematic &  & $1.1232^{***}$ &  &  & $1.0996^{***}$ & $1.0278^{***}$ \\
 &  & (0.1254) &  &  & (0.1206) & (0.2354) \\
RS Methodological &  &  & $-0.5613^{\dagger}$ &  & $0.2738$ & $0.2107$ \\
 &  &  & (0.3323) &  & (0.3154) & (0.4451) \\
RS Methodological-Domain &  &  &  & $-1.4118^{***}$ & $-0.6284^{**}$ & $-0.8517^{**}$ \\
 &  &  &  & (0.2290) & (0.2231) & (0.2695) \\
RS Interaction &  &  &  &  &  & $0.6414^{**}$ \\
 &  &  &  &  &  & (0.2122) \\
RS Meth.-Domain Block &  &  &  &  &  & $-0.7405^{\dagger}$ \\
 &  &  &  &  &  & (0.3947) \\
Avg. h-index & $0.0367^{***}$ & $0.0367^{***}$ & $0.0366^{***}$ & $0.0365^{***}$ & $0.0366^{***}$ & $0.0367^{***}$ \\
 & (0.0012) & (0.0012) & (0.0012) & (0.0012) & (0.0012) & (0.0012) \\
Num. authors (log) & $0.6805^{***}$ & $0.6938^{***}$ & $0.6621^{***}$ & $0.6689^{***}$ & $0.6964^{***}$ & $0.6984^{***}$ \\
 & (0.0410) & (0.0447) & (0.0435) & (0.0442) & (0.0437) & (0.0403) \\
Open access & $0.1776^{***}$ & $0.1801^{***}$ & $0.1788^{***}$ & $0.1758^{***}$ & $0.1786^{***}$ & $0.1781^{***}$ \\
 & (0.0369) & (0.0364) & (0.0360) & (0.0364) & (0.0359) & (0.0362) \\
Countries (log) & $0.1044^{\dagger}$ & $0.1175^{\dagger}$ & $0.1128^{\dagger}$ & $0.1113^{\dagger}$ & $0.1164^{\dagger}$ & $0.1158^{*}$ \\
 & (0.0603) & (0.0603) & (0.0602) & (0.0605) & (0.0597) & (0.0590) \\
Institutions (log) & $-0.1471^{***}$ & $-0.1445^{***}$ & $-0.1493^{***}$ & $-0.1483^{***}$ & $-0.1442^{***}$ & $-0.1439^{***}$ \\
 & (0.0297) & (0.0298) & (0.0296) & (0.0295) & (0.0297) & (0.0298) \\
References (log) & $0.8187^{***}$ & $0.8322^{***}$ & $0.8232^{***}$ & $0.8279^{***}$ & $0.8342^{***}$ & $0.8324^{***}$ \\
 & (0.0397) & (0.0396) & (0.0402) & (0.0399) & (0.0395) & (0.0384) \\
Journal citedness (log) & $0.8396^{***}$ & $0.8401^{***}$ & $0.8389^{***}$ & $0.8434^{***}$ & $0.8422^{***}$ & $0.8413^{***}$ \\
 & (0.1496) & (0.1491) & (0.1499) & (0.1499) & (0.1497) & (0.1495) \\
Affiliation PageRank (log) & $0.1351^{***}$ & $0.1343^{***}$ & $0.1346^{***}$ & $0.1333^{***}$ & $0.1338^{***}$ & $0.1339^{***}$ \\
 & (0.0174) & (0.0173) & (0.0174) & (0.0173) & (0.0173) & (0.0173) \\
\midrule
Year FE & Yes & Yes & Yes & Yes & Yes & Yes \\
Observations & 245,663 & 245,663 & 245,663 & 245,663 & 245,663 & 245,663 \\
Equal slopes, LR $\chi^2(4)$ &  &  &  &  &  & 412.4 \\
Equal slopes, Wald $\chi^2(4)$, clustered &  &  &  &  &  & 102.1 ($<$0.001) \\
\bottomrule
\end{tabular}}
\begin{minipage}{\textwidth}\vspace{3pt}\scriptsize
\textit{Note:} $^{***}p<0.001$; $^{**}p<0.01$; $^{*}p<0.05$; $^{\dagger}p<0.1$. Standard errors clustered by journal in parentheses. Logistic regression. The equal-slope rows test $H_0:\delta_1=\dots=\delta_5$ in column 6 against column 1: the likelihood-ratio statistic uses the model likelihood, the Wald statistic the clustered covariance matrix.
\end{minipage}
\end{table}

%% file: tables/tab8_hurdle_tnb_5y.tex
\begin{table}[!htbp]
\centering
\caption{Hurdle Model --- Truncated NB: $E(\text{Citations }5y - 10 \mid \text{Citations }5y > 10)$}
\label{tab:tnb5}
\footnotesize
\setlength{\tabcolsep}{4pt}
\resizebox{\ifdim\width>\textwidth\textwidth\else\width\fi}{!}{%
\begin{tabular}{lcccccc}
\toprule
 & (1) & (2) & (3) & (4) & (5) & (6) \\
 & Combined & Thematic & Methodol. & Meth.-Dom. & Three comp. & Full decomp. \\
\midrule
RS Combined & $0.0667$ &  &  &  &  &  \\
 & (0.1649) &  &  &  &  &  \\
RS Thematic &  & $0.4392^{***}$ &  &  & $0.4400^{***}$ & $0.3400^{\dagger}$ \\
 &  & (0.1257) &  &  & (0.1243) & (0.1909) \\
RS Methodological &  &  & $-0.1187$ &  & $0.2112$ & $0.0924$ \\
 &  &  & (0.3392) &  & (0.3312) & (0.4578) \\
RS Methodological-Domain &  &  &  & $-0.6428^{*}$ & $-0.3324$ & $-0.4258$ \\
 &  &  &  & (0.2531) & (0.2537) & (0.2889) \\
RS Interaction &  &  &  &  &  & $0.0922$ \\
 &  &  &  &  &  & (0.1896) \\
RS Meth.-Domain Block &  &  &  &  &  & $-0.3627$ \\
 &  &  &  &  &  & (0.3978) \\
Avg. h-index & $0.0173^{***}$ & $0.0173^{***}$ & $0.0173^{***}$ & $0.0172^{***}$ & $0.0173^{***}$ & $0.0172^{***}$ \\
 & (0.0006) & (0.0006) & (0.0006) & (0.0006) & (0.0006) & (0.0006) \\
Num. authors (log) & $0.0934^{\dagger}$ & $0.1004^{\dagger}$ & $0.0902^{\dagger}$ & $0.0940^{\dagger}$ & $0.1035^{\dagger}$ & $0.1012^{*}$ \\
 & (0.0518) & (0.0548) & (0.0529) & (0.0538) & (0.0536) & (0.0504) \\
Open access & $0.1172^{**}$ & $0.1202^{**}$ & $0.1182^{**}$ & $0.1172^{**}$ & $0.1183^{**}$ & $0.1184^{**}$ \\
 & (0.0420) & (0.0407) & (0.0407) & (0.0415) & (0.0402) & (0.0402) \\
Countries (log) & $-0.0305$ & $-0.0310$ & $-0.0292$ & $-0.0293$ & $-0.0320$ & $-0.0314$ \\
 & (0.0443) & (0.0440) & (0.0444) & (0.0438) & (0.0439) & (0.0442) \\
Institutions (log) & $-0.0097$ & $-0.0080$ & $-0.0102$ & $-0.0093$ & $-0.0074$ & $-0.0085$ \\
 & (0.0395) & (0.0389) & (0.0395) & (0.0393) & (0.0390) & (0.0391) \\
References (log) & $0.1280^{**}$ & $0.1336^{**}$ & $0.1292^{**}$ & $0.1317^{**}$ & $0.1345^{**}$ & $0.1355^{***}$ \\
 & (0.0429) & (0.0419) & (0.0431) & (0.0428) & (0.0420) & (0.0406) \\
Journal citedness (log) & $0.4699^{***}$ & $0.4706^{***}$ & $0.4699^{***}$ & $0.4716^{***}$ & $0.4723^{***}$ & $0.4730^{***}$ \\
 & (0.0679) & (0.0677) & (0.0682) & (0.0673) & (0.0680) & (0.0674) \\
Affiliation PageRank (log) & $0.0331^{*}$ & $0.0329^{*}$ & $0.0331^{*}$ & $0.0326^{*}$ & $0.0327^{*}$ & $0.0328^{*}$ \\
 & (0.0138) & (0.0137) & (0.0138) & (0.0137) & (0.0137) & (0.0137) \\
\midrule
Year FE & Yes & Yes & Yes & Yes & Yes & Yes \\
Observations & 50,654 & 50,654 & 50,654 & 50,654 & 50,654 & 50,654 \\
$\theta$ & 0.913 & 0.914 & 0.913 & 0.914 & 0.915 & 0.915 \\
Equal slopes, LR $\chi^2(4)$ &  &  &  &  &  & 104.4 \\
Equal slopes, Wald $\chi^2(4)$, clustered &  &  &  &  &  & 17.2 (0.002) \\
\bottomrule
\end{tabular}}
\begin{minipage}{\textwidth}\vspace{3pt}\scriptsize
\textit{Note:} $^{***}p<0.001$; $^{**}p<0.01$; $^{*}p<0.05$; $^{\dagger}p<0.1$. Standard errors clustered by journal in parentheses. Truncated negative binomial. The equal-slope rows test $H_0:\delta_1=\dots=\delta_5$ in column 6 against column 1: the likelihood-ratio statistic uses the model likelihood, the Wald statistic the clustered covariance matrix.
\end{minipage}
\end{table}

%% file: tables/tabA_effect_sizes.tex
\begin{table}[!htbp]
\centering
\caption{Predicted Changes in Citation Outcomes for Typical Moves Along the Diversity Distribution}
\label{tab:effectsizes}
\small
\begin{tabular}{llrrrrr}
\toprule
Component & Move & $x_0$ & $x_1$ & $\Delta P(>10)$ & $\Delta E[c \mid c>10]$ & \% change at $Q_{0.90}$ \\
\midrule
RS Thematic & p25 $\to$ p75 & 0.009 & 0.137 & +0.0158 & +0.97 & +4.9\% \\
RS Methodological & p25 $\to$ p90 & 0.000 & 0.075 & +0.0019 & +0.16 & -0.9\% \\
RS Methodological-Domain & p25 $\to$ p75 & 0.000 & 0.038 & -0.0039 & -0.36 & -1.6\% \\
RS Interaction & p25 $\to$ p75 & 0.118 & 0.201 & +0.0065 & +0.17 & +1.8\% \\
RS Meth.-Domain Block & p25 $\to$ p75 & 0.020 & 0.080 & -0.0054 & -0.49 & -3.0\% \\
\bottomrule
\end{tabular}
\begin{minipage}{\textwidth}\vspace{3pt}\scriptsize
\textit{Note:} All quantities come from the five-component specification. $\Delta P(>10)$ is the sample-averaged change in the predicted probability of exceeding ten citations within five years; $\Delta E[c \mid c>10]$ is the sample-averaged change in the truncated negative binomial conditional mean among papers that cross the threshold; the last column exponentiates the quantile-regression coefficient at $\tau = 0.90$. Every other covariate is held at its observed value.
\end{minipage}
\end{table}

%% file: sec_universities.tex

\section{Interdisciplinarity Scores and the Ranking of Universities}
\label{sec:universities}

The results reported so far concern individual publications. Interdisciplinarity
indicators, however, are also computed for organisations, and research assessment
exercises compare universities rather than papers. This section asks whether the
aggregate index and its decomposition order universities in the same way. If the
five terms were interchangeable, two universities with the same mean score would be
equivalent for any evaluative purpose, and a ranking based on the aggregate would
coincide with one that weights each term by its association with citations. The
previous section indicates that the terms are not interchangeable at the level of
publications. Aggregation could in principle average these differences out, and it
is therefore not clear a priori whether they survive at the level of universities,
nor whether they favour particular groups of universities.

\subsection{Universities and Indicators}

We link the publications of the estimation sample to universities through the
OpenAlex identifiers of the institutions listed in their authorships. Of the 245,663 publications, 210,383
report at least one institution and 188,036 at least one university. We use
fractional counting: each publication has a total weight of one, which is divided
equally among all the distinct institutions that appear in it, universities and
other organisations alike, and only then are the shares of universities retained. A
publication written by a university and by the International Monetary Fund thus counts
for one half in the record of the university. In total, 168,292 of the 210,383
fractional publications with an institution, or 80.0 per cent, are assigned to
universities. Each OpenAlex record is treated as a separate unit, so that the colleges
of the University of London, such as the London School of Economics and University
College London, are not merged with their federal parent.

For each university we compute, over its fractional publications, the mean aggregate
score, the mean of each of the five terms, the share of publications with more than
ten citations within five years, the means of the controls of
Table~\ref{tab:logit5}, the mean publication year and the number of fractional
publications. The profile of a university is the share of each term in its mean
aggregate score. Since the five terms sum to the aggregate, the five shares sum to
one. For each university we record its country and whether it is public or
private. We retain public and
private universities with at least 50 fractional publications. A threshold of 100
would leave 406 universities and only six European countries with at least ten
universities each, with France reduced to four. With a threshold of 50 the sample
comprises 853 universities, 740 public and 113 private, and 24 countries, nine of
them European, have at least ten universities (Table~\ref{tab:univ_country} in the
Appendix). Only one university with hybrid public-private ownership reaches the threshold,
and it is excluded from the baseline.

Comparing the aggregate index with its decomposition requires a way of combining the
five terms that does not impose equal weights. We use what we call the decomposition
score, the linear combination of the five mean terms with the coefficients of
column 6 of Table~\ref{tab:logit5}: 1.03 for the thematic term, 0.21 for the
methodological term, $-0.85$ for the methodological-domain term, 0.64 for the
interaction term and $-0.74$ for the methodological-domain block. The score orders
universities by the forms of diversity that, at the level of publications, are
associated with crossing the visibility threshold. It is not a measure of quality,
and we use it only as a reference ordering: a ranking by the aggregate index
coincides with it only if the five terms are interchangeable. The correlation
between the two scores across the 853 universities is 0.50.

\subsection{Same Score, Different Profiles}

Table~\ref{tab:univ_deciles} groups universities by decile of the mean aggregate
score and reports the mean profile and its dispersion within each decile. The profile
changes across deciles in the expected direction, the thematic share rising from 20.6
per cent in the lowest decile to 27.4 per cent in the highest and the methodological
share falling from 8.9 to 5.1 per cent. However, the dispersion within deciles is as
large as the differences between them. Deciles of the aggregate score account for 11
per cent of the cross-university variance of the thematic share, 10 per cent of that
of the methodological share and between 3 and 5 per cent of the variance of the other
three shares, and for 25 per cent of the variance of the decomposition score. Part of
this dispersion reflects the limited number of publications of many universities:
among the 138 universities with at least 200 fractional publications the standard
deviation of the thematic share falls from 7.0 to 4.5 percentage points. Even in that
group, however, deciles account for less than a fifth of the variance of each share
and for 40 per cent of the variance of the decomposition score.

\input{tables/tabU2_profiles_by_decile.tex}

Table~\ref{tab:univ_pairs} illustrates what these figures mean for individual
universities. For each of the three countries with most universities, it reports the
pair with aggregate scores within 0.002 of each other and the most dissimilar
profiles. Virginia Commonwealth University and the University of
Wisconsin--Milwaukee have the same mean score, 0.332, and occupy positions 147 and
148 among the 168 universities of the United States. The thematic term accounts for
33.7 per cent of the score of the first and for 10.7 per cent of that of the second,
where the methodological-domain term weighs 13.3 per cent against 5.8. The
decomposition places the first 11th and the second last. Queen's University Belfast
and Lancaster University, 34th and 36th of 74 in the United Kingdom by the aggregate
score, are 12th and 60th by the decomposition, and Beijing Jiaotong University and
Fudan University, 41st and 42nd of 58 in China, are 46th and 4th. In two of the three
pairs the university ranked higher by the decomposition also has a larger share of
publications cited more than ten times, 31.6 against 18.5 per cent in the United
States and 26.8 against 11.4 per cent in China; in the British pair the two shares
are almost identical.

\input{tables/tabU3_pairs.tex}

\subsection{Rankings Within Countries}

Research evaluation is mostly organised at the national level, and we therefore
compare the two rankings within each country with at least ten universities, public
and private together. Table~\ref{tab:univ_ranks} reports, for 24 countries and 676
universities, the Spearman correlation between the ranking by the aggregate score and
the ranking by the decomposition score, the share of universities that fall in a
different quartile of the two rankings, and the share of the universities in the top
10 per cent of the aggregate ranking that are not in the top 10 per cent of the
decomposition ranking. On average across countries the rank correlation is 0.45,
59.9 per cent of universities change quartile and 59.1 per cent of those in the top
10 per cent leave it. Weighting countries by their number of universities, the
correlation falls to 0.37, because it is close to zero in the United States (0.07),
the largest system in the sample, and in Spain (0.07). It is higher in the United
Kingdom (0.63) and Australia (0.71), and it is 0.42 in Germany and 0.39 in Italy.
Pooling the countries, 51 of the 78 universities in the top 10 per cent of their
national ranking by the aggregate score, or 65 per cent, are not in the top 10 per
cent of the decomposition ranking, and 26 per cent of universities move by two
quartiles or more. In the smaller systems the top 10 per cent comprises one or two
universities, so that the country figures in the last column of the table are
coarse, and the pooled figure is more informative.

\input{tables/tabU4_rank_comparison.tex}

\subsection{The Direction of the Differences}

The differences between the two rankings do not appear to be random. We define the
rank shift of a university as its rank in its country by the decomposition score
minus its rank by the aggregate score, expressed in percentile points, so that a
positive value means that the aggregate index ranks the university higher than the
decomposition. Table~\ref{tab:univ_direction} regresses the shift on the profile and
on ownership, with country fixed effects. The profile accounts for about half of the
within-country variance of the shift (column 2). Relative to the interaction term,
each additional percentage point of the methodological-domain share raises the shift
by 7.9 percentile points, and each point of the block share by 6.8 points, while the
thematic and methodological shares are not distinguishable from the interaction term.
Since the standard deviation of the methodological-domain share across universities
is 2.1 percentage points, a university one standard deviation above the mean on this
share gains about 17 percentile points under the aggregate index. The aggregate index
thus favours universities whose diversity lies in the distance between the methods
they use and the domains they study, the terms that the publication-level estimates
associate with fewer citations.

Ownership adds a second regularity. Within the same country, the aggregate index
ranks private universities 17.0 percentile points lower than the decomposition does,
relative to public universities (column 1). The profile accounts for about a third of
this gap, which remains at 11.8 points, significant at the 0.1 per cent level, once
the shares are held constant (column 3). This residual gap, however, does not
appear to reflect ownership as such. Private universities have, on average,
lower aggregate scores than public universities of the same country, and once
the level of the aggregate score and the number of articles are held constant
the gap falls to 2.3 points and is no longer significant (Appendix
Table~\ref{tab:ref_univ_shift}). Pooling all countries, the mean shift is
$-12.0$ points for private universities and $+2.0$ for public universities, and the
aggregate index ranks 32 per cent of private universities above their position in the
decomposition ranking, against 48 per cent of public universities. The gap is
concentrated in the systems with many private universities, the United States, where
48 of the 168 universities are private and the gap is 26 points, and South Korea, with
10 private universities out of 13. It has the opposite sign in Taiwan and Malaysia,
which have four and two private universities respectively. In the countries where
private universities are numerous, an evaluator relying on the aggregate index would
therefore tend to rank public universities above the position implied by the
decomposition and private universities below it. We note that the private
universities of the sample are concentrated in a few systems, and that the gap does
not reflect a difference in citation performance: conditional on the controls,
ownership is not associated with the share of highly cited publications
(Table~\ref{tab:univ_equal}).

\input{tables/tabU5_direction.tex}

\subsection{The Equal-Slope Restriction at the University Level}

The comparison of rankings rests on the publication-level coefficients. A more direct
test asks whether the restriction implied by the aggregate index holds for
universities as well. Table~\ref{tab:univ_equal} reports a fractional logit of the
share of a university's publications with more than ten citations within five years
on the mean terms, the mean controls, the mean publication year, which takes the place
of the year fixed effects, and ownership, weighting each university by its number of
fractional publications. The combined index enters with a coefficient of 1.98
(column 1). When the five terms enter separately (column 2), the thematic,
methodological and interaction terms are positive and the methodological-domain term
is negative, while the block term is not distinguishable from zero. The hypothesis that
the five slopes are equal is rejected, with a Wald statistic of 29.7 on four degrees of
freedom, and it is also rejected with country fixed effects (24.5, column 3). The signs
of the thematic, methodological-domain and interaction terms match those of the
publication-level estimates. The methodological term, which is indistinguishable from
zero at the level of publications, is positive at the level of universities; with
country fixed effects its coefficient halves and is significant only at the 10 per
cent level, which suggests that it partly reflects differences between national
systems rather than within them. These estimates are associations between university
averages and are subject to the same caveats as the publication-level results, with
the further limitation that universities sharing co-authored publications are not
independent observations. A bootstrap that resamples publications, and
therefore preserves this overlap, yields smaller standard errors and larger
Wald statistics, 82.0 and 51.0 (Appendix Table~\ref{tab:ref_univ_boot}).

Most coefficients are between three and six times larger than at the level of
publications, including that of the combined index (1.98 against 0.44 in
Table~\ref{tab:logit5}). In a linear model without confounding at the level of
universities, averaging would leave the slopes unchanged. The amplification
therefore points either to attenuation from measurement error in the
components of single publications, which averaging reduces, or to unobserved
characteristics of universities, such as research quality or specialisation,
that are correlated with their diversity profile. The data do not allow us to
distinguish the two, and the university-level magnitudes should not be read as
publication-level associations.

\input{tables/tabU6_equal_slopes.tex}

\subsection{Robustness}

Table~\ref{tab:univ_robust} in the Appendix repeats the analysis under alternative
constructions. Raising the threshold to 100 or 200 fractional publications reduces the
number of countries with a ranking to 10 and 3, but leaves the mean rank correlation
at 0.45 and 0.47, with about 51 per cent of universities changing quartile. Full
counting, under which every university of a publication receives a weight of one, and
author-based fractional counting, under which each author's share is divided equally
among the author's institutions, change the results little, and a single global
ranking yields a correlation of 0.48. Restricting the analysis to public universities,
whose funding depends most directly on national evaluation exercises, yields a
correlation of 0.45 and 61.9 per cent of quartile changes. Including the only hybrid
university above the threshold leaves the results unchanged. In the two subperiods,
2009--2014 and 2015--2019, with the threshold applied within each period, the
correlation is 0.46 and 0.39. The gap between private and public universities keeps its
sign in every variant, ranging from $-9.0$ percentile points in the global ranking to
$-31.8$ points among the universities with at least 200 publications, and the
equal-slope restriction is rejected in every variant, at the 5 per cent level among the
138 universities with at least 200 publications and at the 1 per cent level in all the
others. Recomputing the reference ranking with the coefficients of seven other
publication-level specifications changes the degree of disagreement between
the rankings, with mean rank correlations between 0.14 and 0.76, but not its
direction: under every set of weights the aggregate index ranks private
universities lower and universities with larger methodological-domain shares
higher than the reference ranking (Appendix Table~\ref{tab:ref_univ_weights}).

Taken together, these results suggest that the aggregation problem documented for
publications does not disappear when publications are averaged by university.
Universities with the same aggregate score differ widely in the composition of their
diversity, and the ranking by the aggregate index differs substantially from the
ranking that weights each term by its association with citations, in a direction that
favours profiles dominated by methodological-domain distance and, within the countries
where private universities are numerous, public over private universities. Three
limitations should be kept in mind. First, the reference ranking is built from the
publication-level estimates, which are conditional associations; a different set of
weights would produce a different reference, and the exercise shows the sensitivity of
rankings to the choice of indicator rather than identifying a correct ranking. Second,
the type and ownership of institutions are observed at a single point in time and
applied to publications of 2009--2019, so that changes in ownership or in organisational
boundaries over the period are not recorded. Third, the units are OpenAlex records:
research institutes linked to universities, such as the Paris School of Economics and
the Toulouse School of Economics, are recorded as separate research institutes and do
not enter the university rankings, which reduces the coverage of France in particular.

%% file: tables/tabU2_profiles_by_decile.tex
\begin{table}[!htbp]
\centering
\caption{Profiles of universities within deciles of the aggregate Rao--Stirling score}
\label{tab:univ_deciles}
\footnotesize
\resizebox{\ifdim\width>\textwidth\textwidth\else\width\fi}{!}{%
\begin{tabular}{lrcrrrrrr}
\toprule
Decile & N & RS range & Thematic & Methodol. & Meth.-Dom. & Interaction & Block & SD dec. score \\
\midrule
1 & 85 & 0.267--0.329 & 20.6 (7.8) & 8.9 (5.9) & 8.6 (2.2) & 44.9 (1.9) & 17.1 (2.3) & 0.027 \\
2 & 85 & 0.329--0.339 & 20.9 (5.4) & 9.2 (4.1) & 8.6 (2.1) & 44.4 (1.6) & 16.8 (1.8) & 0.021 \\
3 & 85 & 0.339--0.347 & 22.1 (5.0) & 8.5 (3.8) & 8.6 (2.0) & 44.2 (1.6) & 16.7 (1.9) & 0.021 \\
4 & 86 & 0.347--0.353 & 22.1 (5.4) & 8.0 (3.6) & 8.7 (1.8) & 44.4 (1.7) & 16.8 (1.7) & 0.021 \\
5 & 85 & 0.354--0.360 & 23.7 (6.1) & 8.0 (3.7) & 8.3 (2.1) & 43.7 (1.9) & 16.3 (2.0) & 0.025 \\
6 & 85 & 0.360--0.365 & 23.7 (6.5) & 7.8 (3.6) & 8.2 (1.8) & 43.9 (1.8) & 16.5 (1.7) & 0.027 \\
7 & 86 & 0.365--0.370 & 25.7 (6.4) & 6.8 (2.9) & 8.0 (2.1) & 43.3 (2.5) & 16.2 (2.1) & 0.027 \\
8 & 85 & 0.371--0.377 & 25.4 (7.0) & 6.6 (2.9) & 8.1 (1.9) & 43.8 (2.3) & 16.2 (2.2) & 0.031 \\
9 & 85 & 0.377--0.384 & 26.8 (6.7) & 6.2 (2.9) & 7.4 (1.8) & 43.4 (2.4) & 16.3 (2.0) & 0.029 \\
10 & 86 & 0.384--0.419 & 27.4 (8.7) & 5.1 (2.4) & 8.2 (3.0) & 43.4 (3.3) & 16.0 (2.4) & 0.042 \\
$R^2$ on deciles &  &  & 0.11 & 0.10 & 0.03 & 0.05 & 0.03 & 0.25 \\
\bottomrule
\end{tabular}}
\begin{minipage}{\textwidth}\vspace{3pt}\scriptsize
\textit{Note:} deciles of the mean aggregate score across the 853 public and private universities with at least 50 fractional articles. Columns 4 to 8 report the mean share of the thematic, methodological, methodological-domain, interaction and methodological-domain block terms in the university's mean score, in per cent, with the standard deviation within the decile in parentheses. The last column reports the standard deviation of the decomposition score, which weights each component by its coefficient in column 6 of Table~\ref{tab:logit5}. The last row reports the $R^2$ of a regression of each column on decile indicators.
\end{minipage}
\end{table}

%% file: tables/tabU3_pairs.tex
\begin{table}[!htbp]
\centering
\caption{Universities with the same aggregate score and different profiles}
\label{tab:univ_pairs}
\scriptsize
\resizebox{\ifdim\width>\textwidth\textwidth\else\width\fi}{!}{%
\begin{tabular}{llrrrrrrrrrr}
\toprule
University & Country & Articles & RS & Thematic & Methodol. & Meth.-Dom. & Interaction & Block & Rank RS & Rank dec. & Cited $>$10 \\
\midrule
Virginia Commonwealth University & United States & 105 & 0.332 & 33.7 & 2.2 & 5.8 & 43.6 & 14.7 & 147/168 & 11/168 & 31.6 \\
University of Wisconsin–Milwaukee & United States & 166 & 0.332 & 10.7 & 8.7 & 13.3 & 48.4 & 18.9 & 148/168 & 168/168 & 18.5 \\
Queen's University Belfast & United Kingdom & 116 & 0.369 & 33.7 & 4.7 & 4.2 & 41.4 & 16.1 & 34/74 & 12/74 & 25.7 \\
Lancaster University & United Kingdom & 172 & 0.369 & 22.8 & 10.8 & 7.7 & 43.2 & 15.6 & 36/74 & 60/74 & 26.2 \\
Beijing Jiaotong University & China & 185 & 0.336 & 12.1 & 16.5 & 9.9 & 45.5 & 16.0 & 41/58 & 46/58 & 11.4 \\
Fudan University & China & 171 & 0.336 & 24.1 & 10.3 & 7.1 & 43.5 & 15.0 & 42/58 & 4/58 & 26.8 \\
\bottomrule
\end{tabular}}
\begin{minipage}{\textwidth}\vspace{3pt}\scriptsize
\textit{Note:} in each of the three countries with most universities, the pair of universities with at least 100 fractional articles, aggregate scores within 0.002 of each other and the largest distance between profiles (sum of the absolute differences between the five shares). Columns 5 to 9 report the share of each component in the mean score, in per cent. Rank RS and Rank dec. are the ranks in the country by the aggregate score and by the decomposition score. Cited $>$10 is the percentage of fractional articles with more than ten citations within five years.
\end{minipage}
\end{table}

%% file: tables/tabU4_rank_comparison.tex
\begin{table}[!htbp]
\centering
\caption{Within-country rankings by the aggregate score and by the decomposition score}
\label{tab:univ_ranks}
\small
\resizebox{\ifdim\width>\textwidth\textwidth\else\width\fi}{!}{%
\begin{tabular}{lrrrr}
\toprule
Country & Universities & Spearman & Change quartile (\%) & Leave top 10\% (\%) \\
\midrule
United States & 168 & $0.07$ & 73.8 & 76.5 \\
United Kingdom & 74 & $0.63$ & 55.4 & 75.0 \\
China & 58 & $0.45$ & 63.8 & 100.0 \\
Germany & 37 & $0.42$ & 73.0 & 50.0 \\
Italy & 35 & $0.39$ & 57.1 & 75.0 \\
Spain & 31 & $0.07$ & 71.0 & 75.0 \\
Australia & 28 & $0.71$ & 39.3 & 33.3 \\
Canada & 27 & $0.49$ & 55.6 & 66.7 \\
Poland & 23 & $0.50$ & 56.5 & 66.7 \\
Japan & 20 & $0.56$ & 45.0 & 50.0 \\
Indonesia & 19 & $-0.03$ & 57.9 & 50.0 \\
Taiwan & 15 & $0.62$ & 53.3 & 100.0 \\
India & 14 & $0.64$ & 42.9 & 50.0 \\
South Korea & 13 & $0.58$ & 61.5 & 50.0 \\
Nigeria & 13 & $0.77$ & 53.8 & 0.0 \\
Netherlands & 13 & $0.64$ & 38.5 & 50.0 \\
Greece & 12 & $0.34$ & 58.3 & 50.0 \\
Malaysia & 12 & $0.57$ & 58.3 & 50.0 \\
Turkey & 12 & $0.25$ & 75.0 & 50.0 \\
South Africa & 12 & $0.16$ & 66.7 & 0.0 \\
Brazil & 10 & $0.50$ & 80.0 & 100.0 \\
France & 10 & $0.90$ & 60.0 & 0.0 \\
Russia & 10 & $0.25$ & 70.0 & 100.0 \\
Sweden & 10 & $0.39$ & 70.0 & 100.0 \\
Mean across countries & 676 & $0.45$ & 59.9 & 59.1 \\
Mean weighted by universities & 676 & $0.37$ & 62.6 & 67.3 \\
\bottomrule
\end{tabular}}
\begin{minipage}{\textwidth}\vspace{3pt}\scriptsize
\textit{Note:} countries with at least 10 public or private universities with at least 50 fractional articles. Spearman is the rank correlation between the ranking by the mean aggregate score and the ranking by the decomposition score, which weights each component by its coefficient in column 6 of Table~\ref{tab:logit5}. Change quartile is the percentage of universities in a different quartile of the two rankings. Leave top 10\% is the percentage of the universities in the top 10\% of the aggregate ranking that are not in the top 10\% of the decomposition ranking.
\end{minipage}
\end{table}

%% file: tables/tabU5_direction.tex
\begin{table}[!htbp]
\centering
\caption{Rank shift between the aggregate and the decomposition ranking: profile and ownership}
\label{tab:univ_direction}
\footnotesize
\setlength{\tabcolsep}{4pt}
\resizebox{\ifdim\width>\textwidth\textwidth\else\width\fi}{!}{%
\begin{tabular}{lccc}
\toprule
 & (1) & (2) & (3) \\
 & Ownership & Profile & Both \\
\midrule
Share Thematic &  & $-0.734$ & $-0.953$ \\
 &  & (0.750) & (0.755) \\
Share Methodological &  & $0.753$ & $0.413$ \\
 &  & (0.824) & (0.832) \\
Share Methodological-Domain &  & $7.888^{***}$ & $7.655^{***}$ \\
 &  & (1.142) & (1.132) \\
Share Meth.-Domain Block &  & $6.783^{***}$ & $6.247^{***}$ \\
 &  & (1.319) & (1.341) \\
Private & $-17.029^{***}$ &  & $-11.754^{***}$ \\
 & (4.658) &  & (3.147) \\
\midrule
Country FE & Yes & Yes & Yes \\
Universities & 676 & 676 & 676 \\
$R^2$ (within) & 0.026 & 0.490 & 0.502 \\
\bottomrule
\end{tabular}}
\begin{minipage}{\textwidth}\vspace{3pt}\scriptsize
\textit{Note:} $^{***}p<0.001$; $^{**}p<0.01$; $^{*}p<0.05$; $^{\dagger}p<0.1$. Heteroskedasticity-robust standard errors in parentheses. The dependent variable is the rank of the university in its country by the decomposition score minus its rank by the aggregate score, in percentile points; positive values mean that the aggregate index ranks the university higher than the decomposition. Profile shares in percentage points; the share of the interaction term is the omitted category. Public universities are the reference category.
\end{minipage}
\end{table}

%% file: tables/tabU6_equal_slopes.tex
\begin{table}[!htbp]
\centering
\caption{University-level test of the equal-slope restriction: share of articles cited more than ten times}
\label{tab:univ_equal}
\footnotesize
\setlength{\tabcolsep}{4pt}
\resizebox{\ifdim\width>\textwidth\textwidth\else\width\fi}{!}{%
\begin{tabular}{lccc}
\toprule
 & (1) & (2) & (3) \\
 & Combined & Full decomp. & Country FE \\
\midrule
RS Combined & $1.975^{***}$ &  &  \\
 & (0.562) &  &  \\
RS Thematic &  & $2.933^{***}$ & $2.877^{**}$ \\
 &  & (0.866) & (0.908) \\
RS Methodological &  & $5.037^{***}$ & $2.546^{\dagger}$ \\
 &  & (1.451) & (1.401) \\
RS Methodological-Domain &  & $-5.128^{*}$ & $-3.738^{\dagger}$ \\
 &  & (2.360) & (2.229) \\
RS Interaction &  & $3.811^{*}$ & $2.153$ \\
 &  & (1.779) & (1.769) \\
RS Meth.-Domain Block &  & $-2.088$ & $-1.117$ \\
 &  & (2.592) & (2.534) \\
Private & $-0.017$ & $0.001$ & $0.039$ \\
 & (0.033) & (0.032) & (0.033) \\
\midrule
Controls (university means) & Yes & Yes & Yes \\
Country FE & No & No & Yes \\
Equal slopes, Wald $\chi^2(4)$ &  & 29.7 & 24.5 \\
$p$-value &  & $<$0.001 & $<$0.001 \\
Universities & 853 & 853 & 853 \\
\bottomrule
\end{tabular}}
\begin{minipage}{\textwidth}\vspace{3pt}\scriptsize
\textit{Note:} $^{***}p<0.001$; $^{**}p<0.01$; $^{*}p<0.05$; $^{\dagger}p<0.1$. Fractional logit of the share of a university's fractional articles with more than ten citations within five years, weighted by the number of fractional articles. Heteroskedasticity-robust standard errors in parentheses. All regressors are university means over fractional articles: the Rao--Stirling terms, the eight controls of Table~\ref{tab:logit5} and the mean publication year, which takes the place of the year fixed effects. The Wald test refers to the hypothesis that the five component slopes are equal, which is the restriction imposed by the combined index of column 1.
\end{minipage}
\end{table}

%% file: tables/tab3_top_entities.tex
\begin{table}[!htbp]
\centering
\caption{Top 10 Journals and Institutions by Publication Frequency (2009--2019)}
\label{tab:topentities}
\small
\begin{tabular}{clr}
\toprule
Rank & Name & Frequency \\
\midrule
\multicolumn{3}{l}{\textit{Panel A: Publication Venues}} \\
1 & IMF Working Paper & 2,348 \\
2 & Applied Economics & 2,336 \\
3 & Applied Economics Letters & 1,860 \\
4 & Sustainability & 1,305 \\
5 & PLoS ONE & 1,217 \\
6 & Quantitative Finance & 1,134 \\
7 & International Journal of Economics and Finance & 1,106 \\
8 & American Economic Review & 1,094 \\
9 & Health Affairs & 996 \\
10 & Emerging Markets Finance and Trade & 987 \\
\addlinespace
\multicolumn{3}{l}{\textit{Panel B: Institutional Affiliations}} \\
1 & International Monetary Fund & 2,448 \\
2 & Harvard University & 1,822 \\
3 & London School of Economics and Political Science & 1,595 \\
4 & University of Oxford & 1,396 \\
5 & Federal Reserve & 1,351 \\
6 & Federal Reserve Board of Governors & 1,277 \\
7 & National Bureau of Economic Research & 1,190 \\
8 & Columbia University & 1,112 \\
9 & University of Toronto & 1,105 \\
10 & Stanford University & 1,069 \\
\bottomrule
\end{tabular}
\begin{minipage}{\textwidth}\vspace{3pt}\scriptsize
\textit{Note:} Journal counts are unique publications in the estimation sample. Institutional counts are publications with at least one author affiliated to the institution, as recorded in OpenAlex.
\end{minipage}
\end{table}

%% file: tables/tab11_hurdle_logit_3y.tex
\begin{table}[!htbp]
\centering
\caption{Hurdle Model --- Logit Component: $P(\text{Citations }3y > 10)$}
\label{tab:logit3}
\footnotesize
\setlength{\tabcolsep}{4pt}
\resizebox{\ifdim\width>\textwidth\textwidth\else\width\fi}{!}{%
\begin{tabular}{lcccccc}
\toprule
 & (1) & (2) & (3) & (4) & (5) & (6) \\
 & Combined & Thematic & Methodol. & Meth.-Dom. & Three comp. & Full decomp. \\
\midrule
RS Combined & $0.1317$ &  &  &  &  &  \\
 & (0.0951) &  &  &  &  &  \\
RS Thematic &  & $0.9741^{***}$ &  &  & $0.9935^{***}$ & $0.7362^{***}$ \\
 &  & (0.0808) &  &  & (0.0910) & (0.1241) \\
RS Methodological &  &  & $-0.0863$ &  & $0.6638^{***}$ & $0.3519^{\dagger}$ \\
 &  &  & (0.1591) &  & (0.1684) & (0.2013) \\
RS Methodological-Domain &  &  &  & $-1.5603^{***}$ & $-0.8907^{***}$ & $-1.1754^{***}$ \\
 &  &  &  & (0.2040) & (0.2103) & (0.2204) \\
RS Interaction &  &  &  &  &  & $0.4055^{**}$ \\
 &  &  &  &  &  & (0.1559) \\
RS Meth.-Domain Block &  &  &  &  &  & $-1.0776^{***}$ \\
 &  &  &  &  &  & (0.2579) \\
Avg. h-index & $0.0374^{***}$ & $0.0374^{***}$ & $0.0374^{***}$ & $0.0372^{***}$ & $0.0373^{***}$ & $0.0373^{***}$ \\
 & (0.0005) & (0.0005) & (0.0005) & (0.0005) & (0.0005) & (0.0005) \\
Num. authors (log) & $0.5328^{***}$ & $0.5495^{***}$ & $0.5272^{***}$ & $0.5317^{***}$ & $0.5570^{***}$ & $0.5508^{***}$ \\
 & (0.0245) & (0.0243) & (0.0242) & (0.0242) & (0.0243) & (0.0246) \\
Open access & $0.2910^{***}$ & $0.2943^{***}$ & $0.2910^{***}$ & $0.2896^{***}$ & $0.2909^{***}$ & $0.2902^{***}$ \\
 & (0.0176) & (0.0177) & (0.0177) & (0.0176) & (0.0177) & (0.0177) \\
Countries (log) & $0.0431$ & $0.0511$ & $0.0454$ & $0.0491$ & $0.0473$ & $0.0493$ \\
 & (0.0360) & (0.0360) & (0.0360) & (0.0360) & (0.0360) & (0.0361) \\
Institutions (log) & $-0.1282^{***}$ & $-0.1244^{***}$ & $-0.1290^{***}$ & $-0.1278^{***}$ & $-0.1239^{***}$ & $-0.1253^{***}$ \\
 & (0.0309) & (0.0309) & (0.0309) & (0.0309) & (0.0309) & (0.0309) \\
References (log) & $0.7654^{***}$ & $0.7719^{***}$ & $0.7672^{***}$ & $0.7728^{***}$ & $0.7750^{***}$ & $0.7762^{***}$ \\
 & (0.0122) & (0.0121) & (0.0122) & (0.0122) & (0.0122) & (0.0123) \\
Journal citedness (log) & $0.9227^{***}$ & $0.9213^{***}$ & $0.9229^{***}$ & $0.9252^{***}$ & $0.9253^{***}$ & $0.9250^{***}$ \\
 & (0.0111) & (0.0111) & (0.0111) & (0.0111) & (0.0111) & (0.0111) \\
Affiliation PageRank (log) & $0.1958^{***}$ & $0.1947^{***}$ & $0.1956^{***}$ & $0.1937^{***}$ & $0.1940^{***}$ & $0.1940^{***}$ \\
 & (0.0074) & (0.0074) & (0.0074) & (0.0074) & (0.0074) & (0.0074) \\
\midrule
Year FE & Yes & Yes & Yes & Yes & Yes & Yes \\
Observations & 245,663 & 245,663 & 245,663 & 245,663 & 245,663 & 245,663 \\
\bottomrule
\end{tabular}}
\begin{minipage}{\textwidth}\vspace{3pt}\scriptsize
\textit{Note:} $^{***}p<0.001$; $^{**}p<0.01$; $^{*}p<0.05$; $^{\dagger}p<0.1$. Standard errors in parentheses. Logistic regression.
\end{minipage}
\end{table}

%% file: tables/tab12_hurdle_tnb_3y.tex
\begin{table}[!htbp]
\centering
\caption{Hurdle Model --- Truncated NB: $E(\text{Citations }3y - 10 \mid \text{Citations }3y > 10)$}
\label{tab:tnb3}
\footnotesize
\setlength{\tabcolsep}{4pt}
\resizebox{\ifdim\width>\textwidth\textwidth\else\width\fi}{!}{%
\begin{tabular}{lcccccc}
\toprule
 & (1) & (2) & (3) & (4) & (5) & (6) \\
 & Combined & Thematic & Methodol. & Meth.-Dom. & Three comp. & Full decomp. \\
\midrule
RS Combined & $0.1073$ &  &  &  &  &  \\
 & (0.0869) &  &  &  &  &  \\
RS Thematic &  & $0.4980^{***}$ &  &  & $0.4552^{***}$ & $0.3964^{***}$ \\
 &  & (0.0743) &  &  & (0.0842) & (0.1138) \\
RS Methodological &  &  & $-0.3642^{*}$ &  & $-0.0324$ & $-0.0989$ \\
 &  &  & (0.1441) &  & (0.1557) & (0.1839) \\
RS Methodological-Domain &  &  &  & $-0.6283^{***}$ & $-0.2973$ & $-0.3593^{\dagger}$ \\
 &  &  &  & (0.1812) & (0.1900) & (0.1986) \\
RS Interaction &  &  &  &  &  & $0.0886$ \\
 &  &  &  &  &  & (0.1412) \\
RS Meth.-Domain Block &  &  &  &  &  & $-0.2408$ \\
 &  &  &  &  &  & (0.2325) \\
Avg. h-index & $0.0129^{***}$ & $0.0129^{***}$ & $0.0129^{***}$ & $0.0128^{***}$ & $0.0129^{***}$ & $0.0128^{***}$ \\
 & (0.0004) & (0.0004) & (0.0004) & (0.0004) & (0.0004) & (0.0004) \\
Num. authors (log) & $0.0748^{***}$ & $0.0804^{***}$ & $0.0691^{**}$ & $0.0755^{***}$ & $0.0812^{***}$ & $0.0803^{***}$ \\
 & (0.0213) & (0.0211) & (0.0211) & (0.0211) & (0.0212) & (0.0214) \\
Open access & $0.0559^{***}$ & $0.0604^{***}$ & $0.0594^{***}$ & $0.0572^{***}$ & $0.0607^{***}$ & $0.0609^{***}$ \\
 & (0.0165) & (0.0165) & (0.0165) & (0.0165) & (0.0165) & (0.0165) \\
Countries (log) & $-0.0238$ & $-0.0245$ & $-0.0211$ & $-0.0230$ & $-0.0241$ & $-0.0237$ \\
 & (0.0302) & (0.0301) & (0.0302) & (0.0301) & (0.0302) & (0.0302) \\
Institutions (log) & $0.0096$ & $0.0108$ & $0.0086$ & $0.0088$ & $0.0106$ & $0.0100$ \\
 & (0.0271) & (0.0271) & (0.0271) & (0.0271) & (0.0271) & (0.0271) \\
References (log) & $0.0849^{***}$ & $0.0923^{***}$ & $0.0876^{***}$ & $0.0888^{***}$ & $0.0930^{***}$ & $0.0936^{***}$ \\
 & (0.0105) & (0.0104) & (0.0104) & (0.0105) & (0.0105) & (0.0106) \\
Journal citedness (log) & $0.3970^{***}$ & $0.3987^{***}$ & $0.3955^{***}$ & $0.3989^{***}$ & $0.3990^{***}$ & $0.3993^{***}$ \\
 & (0.0107) & (0.0107) & (0.0107) & (0.0107) & (0.0107) & (0.0107) \\
Affiliation PageRank (log) & $0.0253^{***}$ & $0.0256^{***}$ & $0.0253^{***}$ & $0.0252^{***}$ & $0.0255^{***}$ & $0.0255^{***}$ \\
 & (0.0065) & (0.0065) & (0.0065) & (0.0065) & (0.0065) & (0.0065) \\
\midrule
Year FE & Yes & Yes & Yes & Yes & Yes & Yes \\
Observations & 20,742 & 20,742 & 20,742 & 20,742 & 20,742 & 20,742 \\
$\theta$ & 0.935 & 0.937 & 0.935 & 0.936 & 0.937 & 0.937 \\
\bottomrule
\end{tabular}}
\begin{minipage}{\textwidth}\vspace{3pt}\scriptsize
\textit{Note:} $^{***}p<0.001$; $^{**}p<0.01$; $^{*}p<0.05$; $^{\dagger}p<0.1$. Standard errors in parentheses. Truncated negative binomial.
\end{minipage}
\end{table}

%% file: tables/tab13_qr90_cit3.tex
\begin{table}[!htbp]
\centering
\caption{Quantile Regression ($\tau = 0.90$): $\log(\text{Citations }3y + 1)$}
\label{tab:qr90cit3}
\footnotesize
\setlength{\tabcolsep}{4pt}
\resizebox{\ifdim\width>\textwidth\textwidth\else\width\fi}{!}{%
\begin{tabular}{lcccccc}
\toprule
 & (1) & (2) & (3) & (4) & (5) & (6) \\
 & Combined & Thematic & Methodol. & Meth.-Dom. & Three comp. & Full decomp. \\
\midrule
RS Combined & $-0.0164$ &  &  &  &  &  \\
 & (0.0333) &  &  &  &  &  \\
RS Thematic &  & $0.3751^{***}$ &  &  & $0.3584^{***}$ & $0.2296^{***}$ \\
 &  & (0.0267) &  &  & (0.0307) & (0.0401) \\
RS Methodological &  &  & $-0.1092^{\dagger}$ &  & $0.2028^{**}$ & $0.0395$ \\
 &  &  & (0.0601) &  & (0.0632) & (0.0720) \\
RS Methodological-Domain &  &  &  & $-0.6844^{***}$ & $-0.4089^{***}$ & $-0.5135^{***}$ \\
 &  &  &  & (0.0709) & (0.0751) & (0.0783) \\
RS Interaction &  &  &  &  &  & $0.0229$ \\
 &  &  &  &  &  & (0.0508) \\
RS Meth.-Domain Block &  &  &  &  &  & $-0.4089^{***}$ \\
 &  &  &  &  &  & (0.0866) \\
Avg. h-index & $0.0241^{***}$ & $0.0241^{***}$ & $0.0241^{***}$ & $0.0239^{***}$ & $0.0240^{***}$ & $0.0240^{***}$ \\
 & (0.0003) & (0.0003) & (0.0003) & (0.0003) & (0.0002) & (0.0003) \\
Num. authors (log) & $0.2457^{***}$ & $0.2612^{***}$ & $0.2464^{***}$ & $0.2528^{***}$ & $0.2629^{***}$ & $0.2571^{***}$ \\
 & (0.0092) & (0.0089) & (0.0093) & (0.0089) & (0.0090) & (0.0089) \\
Open access & $0.0635^{***}$ & $0.0655^{***}$ & $0.0639^{***}$ & $0.0635^{***}$ & $0.0649^{***}$ & $0.0654^{***}$ \\
 & (0.0061) & (0.0060) & (0.0062) & (0.0061) & (0.0060) & (0.0059) \\
Countries (log) & $-0.0493^{***}$ & $-0.0441^{**}$ & $-0.0481^{***}$ & $-0.0447^{**}$ & $-0.0441^{**}$ & $-0.0435^{**}$ \\
 & (0.0142) & (0.0137) & (0.0144) & (0.0139) & (0.0139) & (0.0136) \\
Institutions (log) & $-0.0383^{**}$ & $-0.0421^{***}$ & $-0.0384^{**}$ & $-0.0386^{***}$ & $-0.0407^{***}$ & $-0.0424^{***}$ \\
 & (0.0118) & (0.0118) & (0.0120) & (0.0117) & (0.0119) & (0.0116) \\
References (log) & $0.2461^{***}$ & $0.2510^{***}$ & $0.2462^{***}$ & $0.2485^{***}$ & $0.2519^{***}$ & $0.2523^{***}$ \\
 & (0.0037) & (0.0037) & (0.0038) & (0.0037) & (0.0037) & (0.0036) \\
Journal citedness (log) & $0.5102^{***}$ & $0.5097^{***}$ & $0.5101^{***}$ & $0.5094^{***}$ & $0.5100^{***}$ & $0.5102^{***}$ \\
 & (0.0051) & (0.0053) & (0.0051) & (0.0050) & (0.0051) & (0.0050) \\
Affiliation PageRank (log) & $0.0464^{***}$ & $0.0474^{***}$ & $0.0464^{***}$ & $0.0458^{***}$ & $0.0464^{***}$ & $0.0470^{***}$ \\
 & (0.0026) & (0.0026) & (0.0027) & (0.0026) & (0.0026) & (0.0025) \\
\midrule
Year FE & Yes & Yes & Yes & Yes & Yes & Yes \\
Observations & 245,663 & 245,663 & 245,663 & 245,663 & 245,663 & 245,663 \\
\bottomrule
\end{tabular}}
\begin{minipage}{\textwidth}\vspace{3pt}\scriptsize
\textit{Note:} $^{***}p<0.001$; $^{**}p<0.01$; $^{*}p<0.05$; $^{\dagger}p<0.1$. Hendricks--Koenker (nid) standard errors in parentheses.
\end{minipage}
\end{table}

%% file: tables/tab9_qr90_cit5.tex
\begin{table}[!htbp]
\centering
\caption{Quantile Regression ($\tau = 0.90$): $\log(\text{Citations }5y + 1)$}
\label{tab:qr90cit5}
\footnotesize
\setlength{\tabcolsep}{4pt}
\resizebox{\ifdim\width>\textwidth\textwidth\else\width\fi}{!}{%
\begin{tabular}{lcccccc}
\toprule
 & (1) & (2) & (3) & (4) & (5) & (6) \\
 & Combined & Thematic & Methodol. & Meth.-Dom. & Three comp. & Full decomp. \\
\midrule
RS Combined & $0.1356^{***}$ &  &  &  &  &  \\
 & (0.0386) &  &  &  &  &  \\
RS Thematic &  & $0.4993^{***}$ &  &  & $0.4634^{***}$ & $0.3748^{***}$ \\
 &  & (0.0311) &  &  & (0.0354) & (0.0473) \\
RS Methodological &  &  & $-0.3664^{***}$ &  & $0.0189$ & $-0.1142$ \\
 &  &  & (0.0643) &  & (0.0709) & (0.0871) \\
RS Methodological-Domain &  &  &  & $-0.6760^{***}$ & $-0.2978^{***}$ & $-0.4092^{***}$ \\
 &  &  &  & (0.0850) & (0.0843) & (0.0867) \\
RS Interaction &  &  &  &  &  & $0.2182^{***}$ \\
 &  &  &  &  &  & (0.0607) \\
RS Meth.-Domain Block &  &  &  &  &  & $-0.4947^{***}$ \\
 &  &  &  &  &  & (0.0971) \\
Avg. h-index & $0.0271^{***}$ & $0.0270^{***}$ & $0.0272^{***}$ & $0.0270^{***}$ & $0.0270^{***}$ & $0.0270^{***}$ \\
 & (0.0003) & (0.0003) & (0.0003) & (0.0003) & (0.0003) & (0.0003) \\
Num. authors (log) & $0.3294^{***}$ & $0.3398^{***}$ & $0.3243^{***}$ & $0.3281^{***}$ & $0.3386^{***}$ & $0.3358^{***}$ \\
 & (0.0106) & (0.0102) & (0.0105) & (0.0102) & (0.0102) & (0.0104) \\
Open access & $0.0723^{***}$ & $0.0738^{***}$ & $0.0744^{***}$ & $0.0751^{***}$ & $0.0743^{***}$ & $0.0722^{***}$ \\
 & (0.0070) & (0.0069) & (0.0070) & (0.0070) & (0.0069) & (0.0069) \\
Countries (log) & $0.0033$ & $0.0014$ & $0.0068$ & $0.0014$ & $-0.0022$ & $-0.0018$ \\
 & (0.0161) & (0.0154) & (0.0158) & (0.0154) & (0.0153) & (0.0153) \\
Institutions (log) & $-0.0767^{***}$ & $-0.0757^{***}$ & $-0.0774^{***}$ & $-0.0755^{***}$ & $-0.0728^{***}$ & $-0.0725^{***}$ \\
 & (0.0137) & (0.0130) & (0.0134) & (0.0133) & (0.0129) & (0.0131) \\
References (log) & $0.3552^{***}$ & $0.3624^{***}$ & $0.3564^{***}$ & $0.3580^{***}$ & $0.3628^{***}$ & $0.3623^{***}$ \\
 & (0.0044) & (0.0043) & (0.0044) & (0.0043) & (0.0043) & (0.0043) \\
Journal citedness (log) & $0.5863^{***}$ & $0.5821^{***}$ & $0.5851^{***}$ & $0.5868^{***}$ & $0.5840^{***}$ & $0.5832^{***}$ \\
 & (0.0050) & (0.0051) & (0.0054) & (0.0050) & (0.0053) & (0.0051) \\
Affiliation PageRank (log) & $0.0484^{***}$ & $0.0502^{***}$ & $0.0487^{***}$ & $0.0486^{***}$ & $0.0498^{***}$ & $0.0500^{***}$ \\
 & (0.0030) & (0.0029) & (0.0030) & (0.0030) & (0.0030) & (0.0030) \\
\midrule
Year FE & Yes & Yes & Yes & Yes & Yes & Yes \\
Observations & 245,663 & 245,663 & 245,663 & 245,663 & 245,663 & 245,663 \\
\bottomrule
\end{tabular}}
\begin{minipage}{\textwidth}\vspace{3pt}\scriptsize
\textit{Note:} $^{***}p<0.001$; $^{**}p<0.01$; $^{*}p<0.05$; $^{\dagger}p<0.1$. Hendricks--Koenker (nid) standard errors in parentheses.
\end{minipage}
\end{table}

%% file: tables/tabA_qr_process.tex
\begin{table}[!htbp]
\centering
\caption{Quantile Process: Five-Component Specification, $\log(\text{Citations }5y+1)$}
\label{tab:qrprocess}
\footnotesize
\resizebox{\ifdim\width>\textwidth\textwidth\else\width\fi}{!}{%
\begin{tabular}{lcccccc}
\toprule
 & $\tau=0.10$ & $\tau=0.25$ & $\tau=0.50$ & $\tau=0.75$ & $\tau=0.90$ & $\tau=0.95$ \\
\midrule
RS Thematic & $0.2334^{***}$ & $0.4791^{***}$ & $0.4186^{***}$ & $0.4094^{***}$ & $0.3748^{***}$ & $0.3790^{***}$ \\
 & (0.0322) & (0.0302) & (0.0326) & (0.0371) & (0.0473) & (0.0580) \\
RS Methodological & $-0.0740$ & $0.0142$ & $0.0778$ & $0.0666$ & $-0.1142$ & $-0.1393$ \\
 & (0.0461) & (0.0632) & (0.0606) & (0.0621) & (0.0871) & (0.1002) \\
RS Methodological-Domain & $-0.1836^{**}$ & $-0.2819^{***}$ & $-0.3190^{***}$ & $-0.3562^{***}$ & $-0.4092^{***}$ & $-0.4244^{***}$ \\
 & (0.0676) & (0.0635) & (0.0633) & (0.0707) & (0.0867) & (0.1008) \\
RS Interaction & $0.1556^{***}$ & $0.3765^{***}$ & $0.3607^{***}$ & $0.3017^{***}$ & $0.2182^{***}$ & $0.2292^{**}$ \\
 & (0.0369) & (0.0394) & (0.0419) & (0.0474) & (0.0607) & (0.0765) \\
RS Meth.-Domain Block & $-0.0054$ & $-0.0169$ & $-0.2423^{***}$ & $-0.3383^{***}$ & $-0.4947^{***}$ & $-0.5374^{***}$ \\
 & (0.0746) & (0.0610) & (0.0706) & (0.0763) & (0.0971) & (0.1131) \\
\midrule
Observations & 245,663 & 245,663 & 245,663 & 245,663 & 245,663 & 245,663 \\
\bottomrule
\end{tabular}}
\begin{minipage}{\textwidth}\vspace{3pt}\scriptsize
\textit{Note:} $^{***}p<0.001$; $^{**}p<0.01$; $^{*}p<0.05$; $^{\dagger}p<0.1$. Hendricks--Koenker (nid) standard errors in parentheses. All specifications include the full control set and year fixed effects.
\end{minipage}
\end{table}

%% file: tables/tab5_novelty_lee.tex
\begin{table}[!htbp]
\centering
\caption{OLS: Lee Novelty on Rao--Stirling Interdisciplinarity}
\label{tab:novelty_lee}
\footnotesize
\setlength{\tabcolsep}{4pt}
\resizebox{\ifdim\width>\textwidth\textwidth\else\width\fi}{!}{%
\begin{tabular}{lcccccc}
\toprule
 & (1) & (2) & (3) & (4) & (5) & (6) \\
 & Combined & Thematic & Methodol. & Meth.-Dom. & Three comp. & Full decomp. \\
\midrule
RS Combined & $4.3096^{***}$ &  &  &  &  &  \\
 & (0.0411) &  &  &  &  &  \\
RS Thematic &  & $1.3631^{***}$ &  &  & $1.7430^{***}$ & $4.8484^{***}$ \\
 &  & (0.0324) &  &  & (0.0370) & (0.0513) \\
RS Methodological &  &  & $-1.0766^{***}$ &  & $0.0660$ & $4.5305^{***}$ \\
 &  &  & (0.0659) &  & (0.0705) & (0.0863) \\
RS Methodological-Domain &  &  &  & $1.7465^{***}$ & $3.0071^{***}$ & $4.4092^{***}$ \\
 &  &  &  & (0.0816) & (0.0877) & (0.0907) \\
RS Interaction &  &  &  &  &  & $3.2509^{***}$ \\
 &  &  &  &  &  & (0.0626) \\
RS Meth.-Domain Block &  &  &  &  &  & $6.6071^{***}$ \\
 &  &  &  &  &  & (0.1024) \\
Avg. h-index & $-0.0041^{***}$ & $-0.0052^{***}$ & $-0.0051^{***}$ & $-0.0051^{***}$ & $-0.0049^{***}$ & $-0.0041^{***}$ \\
 & (0.0003) & (0.0003) & (0.0003) & (0.0003) & (0.0003) & (0.0003) \\
Num. authors (log) & $-0.4245^{***}$ & $-0.5301^{***}$ & $-0.5672^{***}$ & $-0.5696^{***}$ & $-0.5305^{***}$ & $-0.4146^{***}$ \\
 & (0.0113) & (0.0117) & (0.0116) & (0.0116) & (0.0116) & (0.0114) \\
Open access & $-0.0985^{***}$ & $-0.1012^{***}$ & $-0.1012^{***}$ & $-0.1049^{***}$ & $-0.1015^{***}$ & $-0.0943^{***}$ \\
 & (0.0074) & (0.0076) & (0.0076) & (0.0076) & (0.0075) & (0.0074) \\
Countries (log) & $0.0498^{**}$ & $0.0750^{***}$ & $0.0699^{***}$ & $0.0560^{**}$ & $0.0689^{***}$ & $0.0548^{**}$ \\
 & (0.0172) & (0.0177) & (0.0177) & (0.0177) & (0.0176) & (0.0171) \\
Institutions (log) & $-0.0223$ & $-0.0359^{*}$ & $-0.0410^{**}$ & $-0.0434^{**}$ & $-0.0373^{*}$ & $-0.0192$ \\
 & (0.0146) & (0.0150) & (0.0151) & (0.0150) & (0.0150) & (0.0146) \\
References (log) & $1.1779^{***}$ & $1.2264^{***}$ & $1.2249^{***}$ & $1.2229^{***}$ & $1.2202^{***}$ & $1.1774^{***}$ \\
 & (0.0060) & (0.0062) & (0.0063) & (0.0062) & (0.0062) & (0.0060) \\
Journal citedness (log) & $0.0195^{***}$ & $0.0391^{***}$ & $0.0378^{***}$ & $0.0387^{***}$ & $0.0350^{***}$ & $0.0201^{***}$ \\
 & (0.0058) & (0.0060) & (0.0061) & (0.0060) & (0.0060) & (0.0058) \\
Affiliation PageRank (log) & $-0.0120^{***}$ & $-0.0150^{***}$ & $-0.0141^{***}$ & $-0.0127^{***}$ & $-0.0123^{***}$ & $-0.0129^{***}$ \\
 & (0.0032) & (0.0033) & (0.0033) & (0.0033) & (0.0032) & (0.0032) \\
\midrule
Year FE & Yes & Yes & Yes & Yes & Yes & Yes \\
Observations & 189,418 & 189,418 & 189,418 & 189,418 & 189,418 & 189,418 \\
\bottomrule
\end{tabular}}
\begin{minipage}{\textwidth}\vspace{3pt}\scriptsize
\textit{Note:} $^{***}p<0.001$; $^{**}p<0.01$; $^{*}p<0.05$; $^{\dagger}p<0.1$. Robust (HC1) standard errors in parentheses. Dependent variable: $-\log(1 + q_{10})$, where $q_{10}$ is the 10th percentile of the historical co-occurrence frequency of the JEL pairs a paper's reference set combines. Higher values indicate more novel recombination.
\end{minipage}
\end{table}

%% file: tables/tab6_conventionality_lee.tex
\begin{table}[!htbp]
\centering
\caption{OLS: Lee Conventionality on Rao--Stirling Interdisciplinarity}
\label{tab:conv_lee}
\footnotesize
\setlength{\tabcolsep}{4pt}
\resizebox{\ifdim\width>\textwidth\textwidth\else\width\fi}{!}{%
\begin{tabular}{lcccccc}
\toprule
 & (1) & (2) & (3) & (4) & (5) & (6) \\
 & Combined & Thematic & Methodol. & Meth.-Dom. & Three comp. & Full decomp. \\
\midrule
RS Combined & $-3.7251^{***}$ &  &  &  &  &  \\
 & (0.0252) &  &  &  &  &  \\
RS Thematic &  & $-1.6766^{***}$ &  &  & $-1.8704^{***}$ & $-4.4479^{***}$ \\
 &  & (0.0204) &  &  & (0.0234) & (0.0318) \\
RS Methodological &  &  & $1.6228^{***}$ &  & $0.3468^{***}$ & $-3.3625^{***}$ \\
 &  &  & (0.0409) &  & (0.0430) & (0.0523) \\
RS Methodological-Domain &  &  &  & $-0.7375^{***}$ & $-2.1189^{***}$ & $-3.2685^{***}$ \\
 &  &  &  & (0.0500) & (0.0537) & (0.0547) \\
RS Interaction &  &  &  &  &  & $-2.7507^{***}$ \\
 &  &  &  &  &  & (0.0387) \\
RS Meth.-Domain Block &  &  &  &  &  & $-5.4437^{***}$ \\
 &  &  &  &  &  & (0.0627) \\
Avg. h-index & $0.0020^{***}$ & $0.0030^{***}$ & $0.0028^{***}$ & $0.0029^{***}$ & $0.0027^{***}$ & $0.0020^{***}$ \\
 & (0.0002) & (0.0002) & (0.0002) & (0.0002) & (0.0002) & (0.0002) \\
Num. authors (log) & $0.3029^{***}$ & $0.3818^{***}$ & $0.4283^{***}$ & $0.4257^{***}$ & $0.3852^{***}$ & $0.2886^{***}$ \\
 & (0.0069) & (0.0071) & (0.0072) & (0.0072) & (0.0071) & (0.0068) \\
Open access & $0.0588^{***}$ & $0.0600^{***}$ & $0.0592^{***}$ & $0.0641^{***}$ & $0.0593^{***}$ & $0.0534^{***}$ \\
 & (0.0045) & (0.0047) & (0.0047) & (0.0047) & (0.0047) & (0.0045) \\
Countries (log) & $0.0272^{**}$ & $0.0005$ & $0.0043$ & $0.0194^{\dagger}$ & $0.0024$ & $0.0141$ \\
 & (0.0104) & (0.0109) & (0.0110) & (0.0110) & (0.0109) & (0.0104) \\
Institutions (log) & $0.0219^{*}$ & $0.0316^{***}$ & $0.0377^{***}$ & $0.0394^{***}$ & $0.0327^{***}$ & $0.0176^{*}$ \\
 & (0.0088) & (0.0092) & (0.0093) & (0.0093) & (0.0092) & (0.0088) \\
References (log) & $-0.6049^{***}$ & $-0.6467^{***}$ & $-0.6444^{***}$ & $-0.6454^{***}$ & $-0.6418^{***}$ & $-0.6061^{***}$ \\
 & (0.0038) & (0.0040) & (0.0040) & (0.0040) & (0.0040) & (0.0038) \\
Journal citedness (log) & $0.0138^{***}$ & $-0.0025$ & $0.0001$ & $-0.0038$ & $0.0015$ & $0.0140^{***}$ \\
 & (0.0035) & (0.0037) & (0.0038) & (0.0038) & (0.0037) & (0.0035) \\
Affiliation PageRank (log) & $-0.0038^{\dagger}$ & $-0.0010$ & $-0.0021$ & $-0.0024$ & $-0.0030$ & $-0.0025$ \\
 & (0.0019) & (0.0020) & (0.0021) & (0.0021) & (0.0020) & (0.0019) \\
\midrule
Year FE & Yes & Yes & Yes & Yes & Yes & Yes \\
Observations & 189,418 & 189,418 & 189,418 & 189,418 & 189,418 & 189,418 \\
\bottomrule
\end{tabular}}
\begin{minipage}{\textwidth}\vspace{3pt}\scriptsize
\textit{Note:} $^{***}p<0.001$; $^{**}p<0.01$; $^{*}p<0.05$; $^{\dagger}p<0.1$. Robust (HC1) standard errors in parentheses. Dependent variable: $\log(1 + q_{50})$, where $q_{50}$ is the median historical co-occurrence frequency of the JEL pairs a paper's reference set combines. Higher values indicate more conventional recombination.
\end{minipage}
\end{table}

%% file: tables/tab10_qr90_novelty.tex
\begin{table}[!htbp]
\centering
\caption{Quantile Regression ($\tau = 0.90$): Lee Novelty}
\label{tab:qr90nov}
\footnotesize
\setlength{\tabcolsep}{4pt}
\resizebox{\ifdim\width>\textwidth\textwidth\else\width\fi}{!}{%
\begin{tabular}{lcccccc}
\toprule
 & (1) & (2) & (3) & (4) & (5) & (6) \\
 & Combined & Thematic & Methodol. & Meth.-Dom. & Three comp. & Full decomp. \\
\midrule
RS Combined & $2.0498^{***}$ &  &  &  &  &  \\
 & (0.0411) &  &  &  &  &  \\
RS Thematic &  & $0.5411^{***}$ &  &  & $0.4406^{***}$ & $2.0399^{***}$ \\
 &  & (0.0248) &  &  & (0.0316) & (0.0565) \\
RS Methodological &  &  & $-2.1685^{***}$ &  & $-1.9817^{***}$ & $0.2682^{*}$ \\
 &  &  & (0.0680) &  & (0.0893) & (0.1078) \\
RS Methodological-Domain &  &  &  & $1.0104^{***}$ & $1.6590^{***}$ & $2.5896^{***}$ \\
 &  &  &  & (0.0514) & (0.0590) & (0.0954) \\
RS Interaction &  &  &  &  &  & $1.4048^{***}$ \\
 &  &  &  &  &  & (0.0581) \\
RS Meth.-Domain Block &  &  &  &  &  & $3.3495^{***}$ \\
 &  &  &  &  &  & (0.0621) \\
Avg. h-index & $-0.0019^{***}$ & $-0.0025^{***}$ & $-0.0019^{***}$ & $-0.0023^{***}$ & $-0.0019^{***}$ & $-0.0014^{***}$ \\
 & (0.0002) & (0.0002) & (0.0002) & (0.0002) & (0.0003) & (0.0003) \\
Num. authors (log) & $-0.1916^{***}$ & $-0.2420^{***}$ & $-0.2564^{***}$ & $-0.2638^{***}$ & $-0.2538^{***}$ & $-0.2077^{***}$ \\
 & (0.0125) & (0.0111) & (0.0127) & (0.0128) & (0.0131) & (0.0127) \\
Open access & $-0.0676^{***}$ & $-0.0680^{***}$ & $-0.0664^{***}$ & $-0.0694^{***}$ & $-0.0649^{***}$ & $-0.0639^{***}$ \\
 & (0.0069) & (0.0054) & (0.0062) & (0.0068) & (0.0069) & (0.0074) \\
Countries (log) & $0.0191$ & $0.0311^{**}$ & $0.0424^{**}$ & $0.0177$ & $0.0367^{*}$ & $0.0325^{*}$ \\
 & (0.0158) & (0.0096) & (0.0157) & (0.0141) & (0.0157) & (0.0163) \\
Institutions (log) & $0.0404^{**}$ & $0.0350^{**}$ & $0.0268^{\dagger}$ & $0.0259^{*}$ & $0.0260^{\dagger}$ & $0.0401^{**}$ \\
 & (0.0142) & (0.0115) & (0.0140) & (0.0124) & (0.0147) & (0.0153) \\
References (log) & $0.6263^{***}$ & $0.6367^{***}$ & $0.6222^{***}$ & $0.6411^{***}$ & $0.6249^{***}$ & $0.6151^{***}$ \\
 & (0.0068) & (0.0066) & (0.0069) & (0.0069) & (0.0071) & (0.0067) \\
Journal citedness (log) & $0.0043$ & $0.0164^{***}$ & $0.0131^{**}$ & $0.0148^{**}$ & $0.0125^{*}$ & $-0.0000$ \\
 & (0.0047) & (0.0044) & (0.0047) & (0.0053) & (0.0055) & (0.0062) \\
Affiliation PageRank (log) & $-0.0148^{***}$ & $-0.0133^{***}$ & $-0.0117^{***}$ & $-0.0096^{***}$ & $-0.0113^{***}$ & $-0.0157^{***}$ \\
 & (0.0028) & (0.0020) & (0.0025) & (0.0027) & (0.0030) & (0.0032) \\
\midrule
Year FE & Yes & Yes & Yes & Yes & Yes & Yes \\
Observations & 189,418 & 189,418 & 189,418 & 189,418 & 189,418 & 189,418 \\
\bottomrule
\end{tabular}}
\begin{minipage}{\textwidth}\vspace{3pt}\scriptsize
\textit{Note:} $^{***}p<0.001$; $^{**}p<0.01$; $^{*}p<0.05$; $^{\dagger}p<0.1$. Hendricks--Koenker (nid) standard errors in parentheses. The dependent variable is $-\log(1 + q_{10})$, so that higher values indicate more novel recombination.
\end{minipage}
\end{table}

%% file: tables/tabA_methodological_subsample.tex
\begin{table}[!htbp]
\centering
\caption{Five-Component Specification on Publications with at Least Two Methodological Codes}
\label{tab:methsub}
\footnotesize
\setlength{\tabcolsep}{4pt}
\resizebox{\ifdim\width>\textwidth\textwidth\else\width\fi}{!}{%
\begin{tabular}{lccc}
\toprule
 & (1) & (2) & (3) \\
 & Logit & Trunc. NB & QR(0.90) \\
\midrule
RS Thematic & $1.6974^{***}$ & $0.1528$ & $0.7384^{***}$ \\
 & (0.1863) & (0.1567) & (0.1124) \\
RS Methodological & $0.6808^{***}$ & $0.1739$ & $0.1063$ \\
 & (0.1644) & (0.1377) & (0.0992) \\
RS Methodological-Domain & $-0.6168^{***}$ & $-0.1944$ & $-0.3013^{**}$ \\
 & (0.1806) & (0.1488) & (0.1039) \\
RS Interaction & $0.6902^{***}$ & $-0.0151$ & $0.1371$ \\
 & (0.1788) & (0.1477) & (0.1071) \\
RS Meth.-Domain Block & $-0.1994$ & $-0.1385$ & $-0.1868$ \\
 & (0.2385) & (0.1990) & (0.1434) \\
Avg. h-index & $0.0366^{***}$ & $0.0173^{***}$ & $0.0270^{***}$ \\
 & (0.0005) & (0.0004) & (0.0004) \\
Num. authors (log) & $0.6620^{***}$ & $0.0960^{***}$ & $0.3033^{***}$ \\
 & (0.0215) & (0.0171) & (0.0129) \\
Open access & $0.1891^{***}$ & $0.1233^{***}$ & $0.0974^{***}$ \\
 & (0.0147) & (0.0125) & (0.0085) \\
Countries (log) & $0.1414^{***}$ & $-0.0564^{*}$ & $-0.0107$ \\
 & (0.0323) & (0.0245) & (0.0190) \\
Institutions (log) & $-0.1549^{***}$ & $0.0281$ & $-0.0737^{***}$ \\
 & (0.0269) & (0.0214) & (0.0161) \\
References (log) & $0.8902^{***}$ & $0.1395^{***}$ & $0.3770^{***}$ \\
 & (0.0114) & (0.0094) & (0.0058) \\
Journal citedness (log) & $0.8129^{***}$ & $0.4998^{***}$ & $0.5739^{***}$ \\
 & (0.0113) & (0.0096) & (0.0068) \\
Affiliation PageRank (log) & $0.1240^{***}$ & $0.0248^{***}$ & $0.0423^{***}$ \\
 & (0.0064) & (0.0052) & (0.0037) \\
\midrule
Year FE & Yes & Yes & Yes \\
Observations & 160,767 & 34,542 & 160,767 \\
\bottomrule
\end{tabular}}
\begin{minipage}{\textwidth}\vspace{3pt}\scriptsize
\textit{Note:} $^{***}p<0.001$; $^{**}p<0.01$; $^{*}p<0.05$; $^{\dagger}p<0.1$. Sample restricted to publications carrying at least two distinct methodological JEL codes, for which the methodological term is not mechanically bounded away from variation. Hendricks--Koenker standard errors for the quantile regression.
\end{minipage}
\end{table}

%% file: tables/tabA_threshold.tex
\begin{table}[!htbp]
\centering
\caption{Threshold Robustness on the Extensive Margin (logit, five-component specification)}
\label{tab:threshold}
\footnotesize
\setlength{\tabcolsep}{4pt}
\resizebox{\ifdim\width>\textwidth\textwidth\else\width\fi}{!}{%
\begin{tabular}{lcccccc}
\toprule
 & (1) & (2) & (3) & (4) & (5) & (6) \\
 & $c_{5} > 0$ & $c_{5} > 1$ & $c_{5} > 5$ & $c_{5} > 10$ & Top 10\% field-year & Top 5\% field-year \\
\midrule
RS Thematic & $0.6128^{***}$ & $0.5299^{***}$ & $0.8181^{***}$ & $1.0278^{***}$ & $2.0342^{***}$ & $2.1381^{***}$ \\
 & (0.0744) & (0.0684) & (0.0727) & (0.0859) & (0.1028) & (0.1402) \\
RS Methodological & $0.1290$ & $-0.0608$ & $0.1640$ & $0.2107$ & $2.2416^{***}$ & $2.4577^{***}$ \\
 & (0.1377) & (0.1222) & (0.1236) & (0.1436) & (0.1678) & (0.2254) \\
RS Methodological-Domain & $-0.5131^{***}$ & $-0.6165^{***}$ & $-0.7295^{***}$ & $-0.8517^{***}$ & $-0.1208$ & $-0.3707$ \\
 & (0.1437) & (0.1295) & (0.1327) & (0.1544) & (0.1869) & (0.2572) \\
RS Interaction & $0.5229^{***}$ & $0.5351^{***}$ & $0.5176^{***}$ & $0.6414^{***}$ & $1.3978^{***}$ & $1.5050^{***}$ \\
 & (0.0964) & (0.0886) & (0.0933) & (0.1092) & (0.1293) & (0.1741) \\
RS Meth.-Domain Block & $-0.4268^{**}$ & $-0.5745^{***}$ & $-0.6444^{***}$ & $-0.7405^{***}$ & $1.1914^{***}$ & $1.5717^{***}$ \\
 & (0.1592) & (0.1458) & (0.1526) & (0.1792) & (0.2107) & (0.2821) \\
Avg. h-index & $0.0326^{***}$ & $0.0349^{***}$ & $0.0363^{***}$ & $0.0367^{***}$ & $0.0283^{***}$ & $0.0293^{***}$ \\
 & (0.0005) & (0.0005) & (0.0004) & (0.0004) & (0.0004) & (0.0005) \\
Num. authors (log) & $0.6503^{***}$ & $0.7022^{***}$ & $0.7462^{***}$ & $0.6984^{***}$ & $0.2706^{***}$ & $0.2489^{***}$ \\
 & (0.0171) & (0.0154) & (0.0156) & (0.0178) & (0.0214) & (0.0289) \\
Open access & $-0.0907^{***}$ & $-0.0505^{***}$ & $0.0866^{***}$ & $0.1781^{***}$ & $0.2816^{***}$ & $0.3485^{***}$ \\
 & (0.0115) & (0.0102) & (0.0104) & (0.0121) & (0.0149) & (0.0206) \\
Countries (log) & $0.1479^{***}$ & $0.1307^{***}$ & $0.1001^{***}$ & $0.1158^{***}$ & $0.1589^{***}$ & $0.1662^{***}$ \\
 & (0.0268) & (0.0242) & (0.0242) & (0.0270) & (0.0318) & (0.0419) \\
Institutions (log) & $-0.0881^{***}$ & $-0.1037^{***}$ & $-0.1243^{***}$ & $-0.1439^{***}$ & $-0.1107^{***}$ & $-0.1027^{**}$ \\
 & (0.0224) & (0.0200) & (0.0199) & (0.0226) & (0.0272) & (0.0365) \\
References (log) & $0.7025^{***}$ & $0.7356^{***}$ & $0.7984^{***}$ & $0.8324^{***}$ & $0.6473^{***}$ & $0.6933^{***}$ \\
 & (0.0067) & (0.0063) & (0.0070) & (0.0085) & (0.0100) & (0.0139) \\
Journal citedness (log) & $0.7621^{***}$ & $0.7659^{***}$ & $0.7955^{***}$ & $0.8413^{***}$ & $0.7294^{***}$ & $0.8127^{***}$ \\
 & (0.0112) & (0.0095) & (0.0086) & (0.0091) & (0.0098) & (0.0118) \\
Affiliation PageRank (log) & $0.0709^{***}$ & $0.0836^{***}$ & $0.1116^{***}$ & $0.1339^{***}$ & $0.1025^{***}$ & $0.1352^{***}$ \\
 & (0.0049) & (0.0043) & (0.0044) & (0.0052) & (0.0062) & (0.0085) \\
\midrule
Year FE & Yes & Yes & Yes & Yes & Yes & Yes \\
Observations & 245,663 & 245,663 & 245,663 & 245,663 & 241,831 & 241,831 \\
\bottomrule
\end{tabular}}
\begin{minipage}{\textwidth}\vspace{3pt}\scriptsize
\textit{Note:} $^{***}p<0.001$; $^{**}p<0.01$; $^{*}p<0.05$; $^{\dagger}p<0.1$. Standard errors in parentheses. Field-year thresholds are computed within cells defined by the OpenAlex primary topic (107 topics) and the publication year, keeping cells with at least 30 papers.
\end{minipage}
\end{table}

%% file: tables/tabA_het_high_journal_if.tex
\begin{table}[!htbp]
\centering
\caption{Heterogeneity: RS Components Interacted with High journal citedness (top quartile)}
\label{tab:het_high_journal_if}
\footnotesize
\setlength{\tabcolsep}{4pt}
\resizebox{\ifdim\width>\textwidth\textwidth\else\width\fi}{!}{%
\begin{tabular}{lccc}
\toprule
 & (1) & (2) & (3) \\
 & Logit & Trunc. NB & QR(0.90) \\
\midrule
RS Thematic & $0.6729^{***}$ & $0.0217$ & $0.2585^{***}$ \\
 & (0.1083) & (0.1014) & (0.0543) \\
RS Methodological & $0.0812$ & $-0.9890^{***}$ & $-0.2793^{**}$ \\
 & (0.1789) & (0.1642) & (0.0945) \\
RS Methodological-Domain & $-1.1087^{***}$ & $-1.2033^{***}$ & $-0.5327^{***}$ \\
 & (0.2059) & (0.1893) & (0.1077) \\
RS Interaction & $0.2497^{\dagger}$ & $-0.1097$ & $0.0603$ \\
 & (0.1415) & (0.1320) & (0.0710) \\
RS Meth.-Domain Block & $-1.2375^{***}$ & $-1.7515^{***}$ & $-0.6166^{***}$ \\
 & (0.2353) & (0.2171) & (0.1152) \\
High journal citedness (top quartile) & $0.1090^{*}$ & $-0.4080^{***}$ & $-0.1218^{***}$ \\
 & (0.0514) & (0.0416) & (0.0332) \\
RS Thematic $\times$ M & $0.7936^{***}$ & $0.5520^{***}$ & $0.4462^{***}$ \\
 & (0.1742) & (0.1406) & (0.1084) \\
RS Methodological $\times$ M & $0.1955$ & $2.0346^{***}$ & $0.6756^{**}$ \\
 & (0.2967) & (0.2339) & (0.2153) \\
RS Methodological-Domain $\times$ M & $0.5420^{\dagger}$ & $1.3652^{***}$ & $0.3789^{\dagger}$ \\
 & (0.3125) & (0.2538) & (0.2067) \\
RS Interaction $\times$ M & $0.9386^{***}$ & $0.4234^{*}$ & $0.5706^{***}$ \\
 & (0.2228) & (0.1795) & (0.1404) \\
RS Meth.-Domain Block $\times$ M & $1.1342^{**}$ & $2.4758^{***}$ & $0.5797^{**}$ \\
 & (0.3643) & (0.2937) & (0.2176) \\
\midrule
Controls & Yes & Yes & Yes \\
Year FE & Yes & Yes & Yes \\
Observations & 245,663 & 50,654 & 245,663 \\
\bottomrule
\end{tabular}}
\begin{minipage}{\textwidth}\vspace{3pt}\scriptsize
\textit{Note:} $^{***}p<0.001$; $^{**}p<0.01$; $^{*}p<0.05$; $^{\dagger}p<0.1$. M denotes the moderator: High journal citedness (top quartile). Hendricks--Koenker (nid) standard errors for the quantile regression.
\end{minipage}
\end{table}

%% file: tables/tabA_het_journal_implied.tex
\begin{table}[!htbp]
\centering
\caption{Heterogeneity: Implied Effects of the RS Components in High-Citedness Journals}
\label{tab:het_journal_implied}
\footnotesize
\setlength{\tabcolsep}{4pt}
\resizebox{\ifdim\width>\textwidth\textwidth\else\width\fi}{!}{%
\begin{tabular}{lccc}
\toprule
 & (1) & (2) & (3) \\
 & Logit & Trunc. NB & QR(0.90) \\
\midrule
RS Thematic & $1.4665^{***}$ & $0.5738^{***}$ & $0.7047^{***}$ \\
 & (0.1390) & (0.1006) & (0.0946) \\
RS Methodological & $0.2767$ & $1.0456^{***}$ & $0.3963^{*}$ \\
 & (0.2387) & (0.1701) & (0.1940) \\
RS Methodological-Domain & $-0.5668^{*}$ & $0.1619$ & $-0.1537$ \\
 & (0.2357) & (0.1700) & (0.1766) \\
RS Interaction & $1.1883^{***}$ & $0.3137^{*}$ & $0.6308^{***}$ \\
 & (0.1730) & (0.1229) & (0.1213) \\
RS Meth.-Domain Block & $-0.1033$ & $0.7244^{***}$ & $-0.0370$ \\
 & (0.2798) & (0.2006) & (0.1851) \\
\midrule
Controls & Yes & Yes & Yes \\
Year FE & Yes & Yes & Yes \\
Observations & 245,663 & 50,654 & 245,663 \\
\bottomrule
\end{tabular}}
\begin{minipage}{\textwidth}\vspace{3pt}\scriptsize
\textit{Note:} $^{***}p<0.001$; $^{**}p<0.01$; $^{*}p<0.05$; $^{\dagger}p<0.1$. Each cell reports the sum of the coefficient of the component and of its interaction with the indicator for the top quartile of journal citedness in Table~\ref{tab:het_high_journal_if}, that is, the association of the component with the outcome for publications in the top quartile. Standard errors in parentheses, computed as $\sqrt{\mathrm{Var}(b_1) + \mathrm{Var}(b_2) + 2\,\mathrm{Cov}(b_1, b_2)}$ from the covariance matrix of each model; Hendricks--Koenker (nid) covariance for the quantile regression.
\end{minipage}
\end{table}

%% file: tables/tabA_het_high_h.tex
\begin{table}[!htbp]
\centering
\caption{Heterogeneity: RS Components Interacted with High author h-index (top quartile)}
\label{tab:het_high_h}
\footnotesize
\setlength{\tabcolsep}{4pt}
\resizebox{\ifdim\width>\textwidth\textwidth\else\width\fi}{!}{%
\begin{tabular}{lccc}
\toprule
 & (1) & (2) & (3) \\
 & Logit & Trunc. NB & QR(0.90) \\
\midrule
RS Thematic & $1.0859^{***}$ & $0.2635^{**}$ & $0.4076^{***}$ \\
 & (0.1081) & (0.1013) & (0.0528) \\
RS Methodological & $0.1322$ & $-0.2311$ & $-0.0916$ \\
 & (0.1985) & (0.1839) & (0.1035) \\
RS Methodological-Domain & $-0.6972^{***}$ & $-0.3466^{\dagger}$ & $-0.2700^{**}$ \\
 & (0.1994) & (0.1806) & (0.1014) \\
RS Interaction & $0.5938^{***}$ & $-0.2365^{\dagger}$ & $0.1585^{*}$ \\
 & (0.1382) & (0.1275) & (0.0659) \\
RS Meth.-Domain Block & $-0.3507$ & $-0.4698^{*}$ & $-0.3350^{**}$ \\
 & (0.2302) & (0.2088) & (0.1101) \\
High author h-index (top quartile) & $0.4116^{***}$ & $-0.0250$ & $0.0655^{\dagger}$ \\
 & (0.0523) & (0.0419) & (0.0341) \\
RS Thematic $\times$ M & $-0.1465$ & $0.1393$ & $-0.1296$ \\
 & (0.1747) & (0.1416) & (0.1190) \\
RS Methodological $\times$ M & $0.0644$ & $0.5150^{*}$ & $-0.0660$ \\
 & (0.2865) & (0.2382) & (0.1885) \\
RS Methodological-Domain $\times$ M & $-0.3730$ & $-0.1448$ & $-0.6574^{**}$ \\
 & (0.3151) & (0.2523) & (0.2149) \\
RS Interaction $\times$ M & $0.1427$ & $0.6391^{***}$ & $0.2568^{\dagger}$ \\
 & (0.2246) & (0.1793) & (0.1505) \\
RS Meth.-Domain Block $\times$ M & $-0.9690^{**}$ & $0.2135$ & $-0.6798^{**}$ \\
 & (0.3632) & (0.2934) & (0.2264) \\
\midrule
Controls & Yes & Yes & Yes \\
Year FE & Yes & Yes & Yes \\
Observations & 245,663 & 50,654 & 245,663 \\
\bottomrule
\end{tabular}}
\begin{minipage}{\textwidth}\vspace{3pt}\scriptsize
\textit{Note:} $^{***}p<0.001$; $^{**}p<0.01$; $^{*}p<0.05$; $^{\dagger}p<0.1$. M denotes the moderator: High author h-index (top quartile). Hendricks--Koenker (nid) standard errors for the quantile regression.
\end{minipage}
\end{table}

%% file: tables/tabA_het_early_career.tex
\begin{table}[!htbp]
\centering
\caption{Heterogeneity: RS Components Interacted with Early career (bottom quartile h-index)}
\label{tab:het_early_career}
\footnotesize
\setlength{\tabcolsep}{4pt}
\resizebox{\ifdim\width>\textwidth\textwidth\else\width\fi}{!}{%
\begin{tabular}{lccc}
\toprule
 & (1) & (2) & (3) \\
 & Logit & Trunc. NB & QR(0.90) \\
\midrule
RS Thematic & $1.0667^{***}$ & $0.3291^{***}$ & $0.4634^{***}$ \\
 & (0.0899) & (0.0744) & (0.0563) \\
RS Methodological & $0.0936$ & $0.0929$ & $-0.0724$ \\
 & (0.1462) & (0.1206) & (0.0872) \\
RS Methodological-Domain & $-0.8730^{***}$ & $-0.4229^{**}$ & $-0.5549^{***}$ \\
 & (0.1593) & (0.1293) & (0.1051) \\
RS Interaction & $0.5698^{***}$ & $0.1753^{\dagger}$ & $0.1820^{*}$ \\
 & (0.1140) & (0.0928) & (0.0729) \\
RS Meth.-Domain Block & $-0.7594^{***}$ & $-0.4659^{**}$ & $-0.4365^{***}$ \\
 & (0.1854) & (0.1515) & (0.1119) \\
Early career (bottom quartile h-index) & $-1.0387^{***}$ & $0.2207^{*}$ & $-0.3011^{***}$ \\
 & (0.1061) & (0.1100) & (0.0348) \\
RS Thematic $\times$ M & $0.1699$ & $-0.1232$ & $-0.1497$ \\
 & (0.3239) & (0.3366) & (0.1055) \\
RS Methodological $\times$ M & $-1.7971^{*}$ & $-0.3765$ & $-0.5208^{**}$ \\
 & (0.8324) & (0.8397) & (0.1664) \\
RS Methodological-Domain $\times$ M & $1.0473^{\dagger}$ & $-0.4570$ & $0.8568^{***}$ \\
 & (0.6278) & (0.6536) & (0.2062) \\
RS Interaction $\times$ M & $1.0002^{*}$ & $-1.6239^{***}$ & $0.2022$ \\
 & (0.4052) & (0.4158) & (0.1359) \\
RS Meth.-Domain Block $\times$ M & $0.1486$ & $1.6668^{*}$ & $-0.0055$ \\
 & (0.7181) & (0.7222) & (0.2256) \\
\midrule
Controls & Yes & Yes & Yes \\
Year FE & Yes & Yes & Yes \\
Observations & 245,663 & 50,654 & 245,663 \\
\bottomrule
\end{tabular}}
\begin{minipage}{\textwidth}\vspace{3pt}\scriptsize
\textit{Note:} $^{***}p<0.001$; $^{**}p<0.01$; $^{*}p<0.05$; $^{\dagger}p<0.1$. M denotes the moderator: Early career (bottom quartile h-index). Hendricks--Koenker (nid) standard errors for the quantile regression.
\end{minipage}
\end{table}

%% file: tables/tabA_within_fe.tex
\begin{table}[!htbp]
\centering
\caption{Within-Author and Within-Journal-Year Specifications}
\label{tab:withinfe}
\footnotesize
\setlength{\tabcolsep}{4pt}
\resizebox{\ifdim\width>\textwidth\textwidth\else\width\fi}{!}{%
\begin{tabular}{lcccc}
\toprule
 & (1) & (2) & (3) & (4) \\
 & Author FE: OLS & Author FE: Logit & Journal-Year FE: OLS & Journal-Year FE: Logit \\
\midrule
RS Thematic & $0.1380^{*}$ & $0.7937^{**}$ & $0.2378^{*}$ & $0.7896^{*}$ \\
 & (0.0563) & (0.2715) & (0.1131) & (0.3573) \\
RS Methodological & $-0.0325$ & $-0.0848$ & $-0.5645^{***}$ & $-0.5304$ \\
 & (0.1054) & (0.4809) & (0.1513) & (0.4712) \\
RS Methodological-Domain & $-0.0110$ & $0.1595$ & $-0.1068$ & $-0.9478^{*}$ \\
 & (0.0868) & (0.4049) & (0.1472) & (0.4198) \\
RS Interaction & $0.1540^{*}$ & $0.2247$ & $0.1704$ & $0.4157$ \\
 & (0.0620) & (0.3018) & (0.1137) & (0.3395) \\
RS Meth.-Domain Block & $-0.2804^{**}$ & $-0.6752$ & $-0.5081^{***}$ & $-0.9935^{*}$ \\
 & (0.0981) & (0.4760) & (0.1395) & (0.4493) \\
Avg. h-index & $0.0106^{***}$ & $0.0323^{***}$ & $0.0135^{***}$ & $0.0297^{***}$ \\
 & (0.0005) & (0.0019) & (0.0007) & (0.0018) \\
Num. authors (log) & $0.4187^{***}$ & $1.3071^{***}$ & $0.2954^{***}$ & $0.6096^{***}$ \\
 & (0.0141) & (0.0652) & (0.0238) & (0.0650) \\
Open access & $0.0386^{***}$ & $0.1535^{***}$ & $0.1710^{***}$ & $0.3093^{***}$ \\
 & (0.0072) & (0.0328) & (0.0142) & (0.0342) \\
Countries (log) & $0.1049^{***}$ & $0.3092^{***}$ & $0.0734^{**}$ & $0.2429^{**}$ \\
 & (0.0173) & (0.0755) & (0.0283) & (0.0811) \\
Institutions (log) & $-0.0068$ & $-0.1098^{\dagger}$ & $-0.0187$ & $-0.0769$ \\
 & (0.0141) & (0.0644) & (0.0210) & (0.0613) \\
References (log) & $0.3877^{***}$ & $1.1674^{***}$ & $0.3087^{***}$ & $0.7295^{***}$ \\
 & (0.0054) & (0.0278) & (0.0223) & (0.0544) \\
Journal citedness (log) & $0.4001^{***}$ & $1.2057^{***}$ &  &  \\
 & (0.0080) & (0.0359) &  &  \\
Affiliation PageRank (log) & $0.0025$ & $0.0011$ & $-0.0112^{**}$ & $-0.0071$ \\
 & (0.0038) & (0.0163) & (0.0042) & (0.0154) \\
\midrule
Fixed effects & Author + Year & Author + Year & Journal $\times$ Year & Journal $\times$ Year \\
Cluster & Author & Author & Journal & Journal \\
Observations & 132,138 & 60,973 & 58,411 & 53,949 \\
\bottomrule
\end{tabular}}
\begin{minipage}{\textwidth}\vspace{3pt}\scriptsize
\textit{Note:} $^{***}p<0.001$; $^{**}p<0.01$; $^{*}p<0.05$; $^{\dagger}p<0.1$. Columns 1--2 use the first author as panel identifier and keep authors with at least two papers in the sample. Columns 3--4 keep journal-year cells with at least 30 papers. Standard errors clustered as indicated. The dependent variable is $\log(1+c_5)$ in the linear columns (1 and 3) and the indicator $c_5>10$ in the logit columns (2 and 4). Columns 1--2 include author and publication-year fixed effects, columns 3--4 journal-year fixed effects. The logit columns are estimated by unconditional maximum likelihood with the fixed effects as parameters (\texttt{fixest::feglm}); with short author panels, column 2 may be affected by incidental-parameter bias.
\end{minipage}
\end{table}

%% file: tables/tabA_lookahead.tex
\begin{table}[!htbp]
\centering
\caption{Timing Audit of the Control Variables}
\label{tab:lookahead}
\small
\resizebox{\ifdim\width>\textwidth\textwidth\else\width\fi}{!}{%
\begin{tabular}{lll}
\toprule
Variable & Construction & Timing \\
\midrule
Avg. h-index & OpenAlex author summary, single snapshot & Snapshot (Jan 2025), forward-looking \\
Max h-index & OpenAlex author summary, single snapshot & Snapshot (Jan 2025), forward-looking \\
Journal citedness (2-yr) & OpenAlex source summary, single snapshot & Snapshot (Jan 2025), forward-looking \\
Affiliation PageRank & Co-authorship network over the full 2008--2019 corpus & Forward-looking by construction \\
Num. authors & Focal paper metadata & Contemporaneous \\
Countries & Focal paper metadata & Contemporaneous \\
Institutions & Focal paper metadata & Contemporaneous \\
References & Focal paper metadata & Contemporaneous \\
Open access & Focal paper metadata & Contemporaneous \\
\bottomrule
\end{tabular}}
\begin{minipage}{\textwidth}\vspace{3pt}\scriptsize
\textit{Note:} Author- and venue-level reputation measures come from a single OpenAlex extraction and therefore embed information generated after the focal paper appeared. Their coefficients should be read as conditioning devices rather than as pre-publication characteristics. Table~\ref{tab:sensitivity} reports the estimates when the years closest to the snapshot are dropped.
\end{minipage}
\end{table}

%% file: tables/tabA_sensitivity.tex
\begin{table}[!htbp]
\centering
\caption{Sample Sensitivity: Dropping the Years Closest to the Metadata Snapshot and Excluding Working-Paper Series}
\label{tab:sensitivity}
\footnotesize
\setlength{\tabcolsep}{4pt}
\resizebox{\ifdim\width>\textwidth\textwidth\else\width\fi}{!}{%
\begin{tabular}{lcccc}
\toprule
 & (1) & (2) & (3) & (4) \\
 & Logit, 2009--2016 & Trunc. NB, 2009--2016 & Logit, peer-reviewed & Trunc. NB, peer-reviewed \\
\midrule
RS Thematic & $0.7338^{***}$ & $0.1782^{\dagger}$ & $0.9911^{***}$ & $0.3216^{***}$ \\
 & (0.1069) & (0.0916) & (0.0867) & (0.0731) \\
RS Methodological & $0.1458$ & $-0.0531$ & $0.1692$ & $0.0635$ \\
 & (0.1783) & (0.1504) & (0.1444) & (0.1197) \\
RS Methodological-Domain & $-1.2995^{***}$ & $-0.4579^{**}$ & $-0.8479^{***}$ & $-0.4525^{***}$ \\
 & (0.1976) & (0.1645) & (0.1559) & (0.1278) \\
RS Interaction & $0.2835^{*}$ & $-0.2888^{*}$ & $0.6286^{***}$ & $0.0930$ \\
 & (0.1373) & (0.1158) & (0.1103) & (0.0912) \\
RS Meth.-Domain Block & $-1.1404^{***}$ & $-0.5121^{**}$ & $-0.7591^{***}$ & $-0.3976^{**}$ \\
 & (0.2258) & (0.1898) & (0.1808) & (0.1493) \\
Avg. h-index & $0.0370^{***}$ & $0.0170^{***}$ & $0.0369^{***}$ & $0.0172^{***}$ \\
 & (0.0005) & (0.0003) & (0.0004) & (0.0003) \\
Num. authors (log) & $0.7257^{***}$ & $0.1334^{***}$ & $0.6861^{***}$ & $0.1012^{***}$ \\
 & (0.0234) & (0.0189) & (0.0181) & (0.0144) \\
Open access & $0.1808^{***}$ & $0.1167^{***}$ & $0.1821^{***}$ & $0.1217^{***}$ \\
 & (0.0151) & (0.0128) & (0.0123) & (0.0103) \\
Countries (log) & $0.0324$ & $-0.1112^{***}$ & $0.1216^{***}$ & $-0.0316$ \\
 & (0.0343) & (0.0264) & (0.0274) & (0.0206) \\
Institutions (log) & $-0.1315^{***}$ & $-0.0044$ & $-0.1369^{***}$ & $-0.0112$ \\
 & (0.0287) & (0.0231) & (0.0229) & (0.0182) \\
References (log) & $0.8499^{***}$ & $0.1507^{***}$ & $0.8415^{***}$ & $0.1343^{***}$ \\
 & (0.0108) & (0.0090) & (0.0086) & (0.0071) \\
Journal citedness (log) & $0.7289^{***}$ & $0.4745^{***}$ & $0.8366^{***}$ & $0.4717^{***}$ \\
 & (0.0105) & (0.0091) & (0.0091) & (0.0076) \\
Affiliation PageRank (log) & $0.1688^{***}$ & $0.0343^{***}$ & $0.1359^{***}$ & $0.0336^{***}$ \\
 & (0.0065) & (0.0054) & (0.0052) & (0.0043) \\
\midrule
Year FE & Yes & Yes & Yes & Yes \\
Observations & 158,704 & 30,493 & 241,709 & 49,761 \\
\bottomrule
\end{tabular}}
\begin{minipage}{\textwidth}\vspace{3pt}\scriptsize
\textit{Note:} $^{***}p<0.001$; $^{**}p<0.01$; $^{*}p<0.05$; $^{\dagger}p<0.1$. Columns 1--2 restrict the sample to 2009--2016. Columns 3--4 exclude publications appearing in working-paper, discussion-paper and preprint series.
\end{minipage}
\end{table}

%% file: app_referee.tex
\FloatBarrier
\section{Further Robustness Checks}
\label{app:referee}

This appendix reports six groups of checks. The first four concern the
publication-level estimates: inference on the equal-slope restriction,
fixed effects for topics together with the exclusion of controls measured
after publication, the block shares, and the weights used to build the focal
co-occurrence matrix. The fifth concerns the typing of JEL assignments, and
the sixth the university-level analysis of Section~\ref{sec:universities}.

\subsection{Clustered inference for the equal-slope restriction}

The likelihood-ratio statistics of Section~\ref{sec:results} rely on the
model likelihood, which ignores the dependence among publications that share
a journal or an author. Table~\ref{tab:ref_wald} reports Wald tests of
$H_0:\delta_1=\dots=\delta_5$ with the model-based covariance matrix and with
standard errors clustered by journal, by first author and by both. Clustering
by journal reduces the statistics considerably, from 414.1 to 102.1 in the
threshold logit and from 103.5 to 18.4 in the count model (17.2 with the
estimator of Table~\ref{tab:tnb5}), but the restriction remains rejected at the
1 per cent level or better in both parts of the model, with two-way
clustering, and in all the fixed-effect specifications of
Table~\ref{tab:withinfe}, including a conditional logit that conditions on the
first author (28.8). The only specification in which equality is not rejected
is the count model estimated on the 34,542 publications with at least two
methodological assignments, in which none of the five components is
individually significant either.

Tables~\ref{tab:logit5} and~\ref{tab:tnb5} report standard errors clustered
by journal. Clustering lowers the precision of the individual coefficients
relative to the model-based standard errors. In the threshold logit, thematic,
methodological-domain and interaction diversity remain significant at the
1 per cent level or better, while the cross-block term is significant only at
the 10 per cent level. In the count model above the threshold, only the
thematic coefficient approaches significance (10 per cent). The rejection of
the restriction is thus more robust than the significance of individual
components, in particular at the intensive margin.

The conditional logit also addresses the incidental-parameter problem of the
unconditional fixed-effects logit in column 2 of Table~\ref{tab:withinfe}.
Its thematic coefficient is 0.616, significant at the 1 per cent level and
somewhat smaller than the unconditional estimate of 0.794, while the
methodological-domain coefficient remains small and not significant (0.164).

\subsection{Topic fixed effects and controls measured after publication}

Tables~\ref{tab:ref_logit} and~\ref{tab:ref_count} add fixed effects for
the OpenAlex primary topic interacted with the publication year (column 2),
drop the average h-index, journal citedness and affiliation PageRank, the
three controls measured after publication (column 3), and combine the two
changes (column 4). The equal-slope restriction is rejected in every column of
both tables with standard errors clustered by journal.

Two results of the baseline survive all three changes in the threshold logit.
Thematic diversity remains positive, with coefficients between 0.45 and
0.76, and methodological-domain diversity remains negative, with
coefficients between $-1.03$ and $-1.35$ that are larger in absolute value
than the baseline estimate. The cross-block term is negative in columns 2 and
3 and close to zero in column 4. Methodological diversity, which is not
distinguishable from zero in the baseline, becomes positive with topic fixed
effects, at the 10 per cent level with the full set of controls and at the
0.1 per cent level without the controls measured after publication. This
suggests that part of the null baseline coefficient reflects differences in
citation norms between topics that make greater use of methods. In the count
model, thematic diversity is positive and methodological-domain diversity
negative in columns 2 and 4, while the remaining terms change sign across
columns.

Table~\ref{tab:ref_fwci} uses the OpenAlex field-weighted citation impact,
which normalises citations by field, year and document type, as the outcome.
Thematic and interaction diversity are positive with and without the controls
measured after publication, methodological-domain diversity is negative
without them, and the restriction is rejected in every column.

\subsection{Block shares}

Section~\ref{sec:restriction} notes that a rejection of the restriction can
reflect either heterogeneous associations of the forms of diversity or a
direct association between type composition and the outcome. Column 5 of
Tables~\ref{tab:ref_logit} and~\ref{tab:ref_count} and column 3 of
Table~\ref{tab:ref_fwci} add the thematic and methodological block shares $a$
and $g$ to the controls. In the threshold logit the restriction remains
rejected ($\chi^2(4)=33.7$), and methodological-domain diversity remains
negative ($-0.705$, significant at the 5 per cent level). However, the
thematic coefficient falls to 0.209 and is no longer significant, while
methodological diversity becomes positive (1.218). In the count model the
restriction is no longer rejected ($\chi^2(4)=5.8$, $p=0.21$). These results
indicate that a substantial part of the positive thematic association, and of
the heterogeneity at the intensive margin, is carried by the share of the
profile assigned to themes rather than by the dispersion within themes. The
negative association of methodological-domain diversity at the extensive
margin does not depend on the shares.

\subsection{Paper-level weights and deterministic typing}

The focal matrix of the baseline weights each pair of a publication's codes
by its frequency in the cohort (Section~\ref{sec:construction}). We
recompute the five components with the same distance matrix but with
paper-level weights, after verifying that our reconstruction of the cohort
matrices reproduces the stored components to within $2\times10^{-7}$ for every
publication. Under uniform pair weights every pair of distinct codes of the
publication receives weight one; under uniform shares every cell, diagonal
included, receives weight one, so that category shares are uniform and the
within-block and cross-block marginals coincide. Both variants imply the same
aggregate index, whose correlation with the baseline index is 0.82.

Table~\ref{tab:ref_uniform} reports the results. The restriction is rejected
under both variants, with clustered statistics of 92.6 and 92.4 in the
threshold logit and 20.8 and 22.8 in the count model. Thematic diversity
remains positive in the threshold logit (0.553 and 0.536, significant at the
5 per cent level). Methodological-domain diversity, however, is estimated
with much less precision and changes sign between the two variants in the
threshold logit, and the cross-block coefficient differs in size by a factor
of six. Since the two variants differ only in
how the same uniform shares are split between the fourth and fifth terms and
the pure terms, this instability suggests that, with uniform weights, the
methodological-domain term is poorly separated from the cross-marginal terms.
The negative baseline estimate of methodological-domain diversity should
therefore be read as conditional on the cohort weighting.

The last column of each panel types every C-family code as methodological
and every other code as thematic, keeping the cohort weights. The aggregate
index is unchanged, because the unified distribution does not depend on how
codes are typed, and the estimates are close to the baseline: thematic
diversity is 0.825, methodological-domain diversity $-0.945$ and the
interaction term 0.757 in the threshold logit, all significant at the
0.1 per cent level with clustered standard errors.

\subsection{The typing of JEL assignments}

In the estimation sample the model makes 1,188,954 thematic and 516,990
methodological assignments, 4.84 and 2.10 per publication. Only 7.8 per cent
of the methodological assignments fall outside the C family, and 0.3 per cent
of C-family assignments are typed as thematic, so that the type boundary is
close to the distinction between quantitative methods and substantive fields
of the JEL taxonomy. Fewer than 0.1 per cent of publications carry the same
code in both lists.

The classification was validated both by human evaluators and by a second
model, and the two exercises point to consistent results. In the blinded
evaluation described in Section~\ref{sec:classification}, twenty economists
accepted 78.8 per cent of the model's assignments and 2.8 per cent of randomly
drawn codes. On a random sample of 5,000 publications classified with
DeepSeek-V4-Pro using the same prompt, the two models assign the same type to
97.8 per cent of the codes they share (Cohen's $\kappa=0.94$), and they agree
on the JEL letter of the assigned codes to a large extent (Jaccard index
0.75).

\subsection{Universities}

\paragraph{Ownership, scale and rank position.} Table~\ref{tab:ref_univ_own}
compares public and private universities. Within countries, private
universities have a lower mean aggregate score ($-0.008$), a larger thematic
share and a smaller methodological share, a larger share of publications cited
more than ten times (6.7 percentage points), and a position in the aggregate
ranking 11.7 percentile points lower. Table~\ref{tab:ref_univ_shift} adds these
quantities to the rank-shift regression of Table~\ref{tab:univ_direction}.
Once the standardised aggregate score and the number of articles are held
constant, the residual private gap falls from $-11.8$ to $-2.3$ percentile
points and is no longer significant; it remains small and not significant
when the rank position and squared profile shares are added. The coefficients
of the methodological-domain and block shares remain positive and significant
in all columns. The difference between public and private universities
therefore does not appear to be a separate effect of ownership. It seems to
arise because private universities have, on average, lower aggregate scores
and a profile weighted towards thematic diversity, which the decomposition
score rewards.

\paragraph{Alternative reference weights.} Table~\ref{tab:ref_univ_weights}
recomputes the decomposition score with the component coefficients of seven
other publication-level specifications. The degree of disagreement between the
two rankings depends on the weights: the mean within-country rank
correlation ranges from 0.14 with topic-by-year fixed effects to 0.76 with the
field-year top-decile threshold. The direction of the differences is more
stable. Under every set of weights the aggregate index ranks private
universities lower than the decomposition, by between 14 and 20 percentile
points except with the field-year weights ($-4.6$, significant at the 10 per
cent level), and it favours universities with larger methodological-domain
shares. The advantage of universities with larger block shares holds under all
weights except the field-year ones.

\paragraph{Dependence across universities.} Table~\ref{tab:ref_univ_boot}
re-estimates the university-level test with a bootstrap that resamples
publications, so that a co-authored publication enters all its universities
in each replication. The bootstrap standard errors are about two thirds of the
heteroskedasticity-robust ones, and the Wald statistics rise to 82.0 without
and 51.0 with country fixed effects. The overlap of publication sets across
universities does not, therefore, account for the rejection of the
restriction at the university level.

\input{tables/tabR4_wald_clustered.tex}
\input{tables/tabR1_logit_robust.tex}
\input{tables/tabR2_count_robust.tex}
\input{tables/tabR3_fwci.tex}
\input{tables/tabR9_uniform_weights.tex}
\input{tables/tabR5_univ_ownership.tex}
\input{tables/tabR6_univ_shift_scale.tex}
\input{tables/tabR7_univ_weights.tex}
\input{tables/tabR8_univ_bootstrap.tex}
\FloatBarrier

%% file: tables/tabR4_wald_clustered.tex
\begin{table}[!htbp]
\centering
\caption{Wald Tests of Equal Slopes with Clustered Standard Errors}
\label{tab:ref_wald}
\footnotesize
\resizebox{\ifdim\width>\textwidth\textwidth\else\width\fi}{!}{%
\begin{tabular}{llrllll}
\toprule
Specification & Model & N & Ordinary & Journal & First author & Two-way \\
\midrule
Table~\ref{tab:logit5}, column 6 & Logit & 245,663 & 414.1 ($<$0.001) & 102.1 ($<$0.001) & 364.3 ($<$0.001) & 99.0 ($<$0.001) \\
Table~\ref{tab:tnb5}, column 6 & Neg. bin. & 50,654 & 103.5 ($<$0.001) & 18.4 (0.001) & 36.0 ($<$0.001) & 18.3 (0.001) \\
Table~\ref{tab:methsub} & Logit & 160,767 & 137.9 ($<$0.001) & 56.8 ($<$0.001) & 127.4 ($<$0.001) & 55.3 ($<$0.001) \\
Table~\ref{tab:methsub} & Neg. bin. & 34,542 & 8.4 (0.079) & 1.3 (0.860) & 2.7 (0.604) & 1.3 (0.858) \\
Table~\ref{tab:withinfe}, author FE & OLS & 132,138 & 35.9 ($<$0.001) & 27.3 ($<$0.001) & 34.0 ($<$0.001) & 30.1 ($<$0.001) \\
Table~\ref{tab:withinfe}, author FE & Logit & 60,973 & 30.6 ($<$0.001) & 26.5 ($<$0.001) & 28.5 ($<$0.001) & 26.0 ($<$0.001) \\
Table~\ref{tab:withinfe}, journal-year FE & OLS & 58,411 & 125.6 ($<$0.001) & 63.4 ($<$0.001) & 118.6 ($<$0.001) & 62.7 ($<$0.001) \\
Table~\ref{tab:withinfe}, journal-year FE & Logit & 53,949 & 74.1 ($<$0.001) & 33.7 ($<$0.001) & 71.5 ($<$0.001) & 33.6 ($<$0.001) \\
Table~\ref{tab:withinfe}, author FE & Conditional logit & 60,973 & 28.8 ($<$0.001) &  &  &  \\
\bottomrule
\end{tabular}}
\begin{minipage}{\textwidth}\vspace{3pt}\scriptsize
\textit{Note:} Wald statistics for $H_0:\delta_1=\dots=\delta_5$, $\chi^2(4)$, with $p$-values in parentheses. Ordinary uses the model-based covariance matrix; the other columns cluster by journal, by first author, and by both. Papers without a journal or first-author identifier form their own cluster. The negative binomial models are estimated with \texttt{fixest::fenegbin}. The conditional logit conditions on the first author and keeps authors whose papers vary in the outcome.
\end{minipage}
\end{table}

%% file: tables/tabR1_logit_robust.tex
\begin{table}[!htbp]
\centering
\caption{Threshold Logit, $P(\text{Citations }5y > 10)$: Topic Fixed Effects, Controls Measured After Publication and Block Shares}
\label{tab:ref_logit}
\footnotesize
\setlength{\tabcolsep}{4pt}
\resizebox{\ifdim\width>\textwidth\textwidth\else\width\fi}{!}{%
\begin{tabular}{lccccc}
\toprule
 & (1) & (2) & (3) & (4) & (5) \\
 & Baseline & Topic $\times$ year FE & No forward controls & No forward, topic $\times$ year & Block shares \\
\midrule
RS Thematic & $1.0278^{***}$ & $0.4540^{**}$ & $0.6504^{*}$ & $0.7566^{***}$ & $0.2090$ \\
 & (0.2354) & (0.1554) & (0.2748) & (0.1772) & (0.5228) \\
RS Methodological & $0.2107$ & $0.4955^{\dagger}$ & $-0.2475$ & $1.1662^{***}$ & $1.2176^{*}$ \\
 & (0.4451) & (0.2840) & (0.5165) & (0.3038) & (0.5351) \\
RS Methodological-Domain & $-0.8517^{**}$ & $-1.0252^{***}$ & $-1.3492^{***}$ & $-1.1836^{***}$ & $-0.7047^{*}$ \\
 & (0.2695) & (0.2087) & (0.3207) & (0.2359) & (0.3328) \\
RS Interaction & $0.6414^{**}$ & $0.2308$ & $0.4711^{\dagger}$ & $0.6071^{***}$ & $0.5036^{*}$ \\
 & (0.2122) & (0.1573) & (0.2493) & (0.1798) & (0.2313) \\
RS Meth.-Domain Block & $-0.7405^{\dagger}$ & $-0.6540^{**}$ & $-1.1626^{**}$ & $-0.1474$ & $-0.0686$ \\
 & (0.3947) & (0.2503) & (0.4487) & (0.2745) & (0.4595) \\
Thematic block share $a$ &  &  &  &  & $0.4437$ \\
 &  &  &  &  & (0.2775) \\
Methodological block share $g$ &  &  &  &  & $-0.0230$ \\
 &  &  &  &  & (0.2183) \\
Avg. h-index & $0.0367^{***}$ & $0.0370^{***}$ &  &  & $0.0365^{***}$ \\
 & (0.0012) & (0.0011) &  &  & (0.0012) \\
Num. authors (log) & $0.6984^{***}$ & $0.6586^{***}$ & $0.8128^{***}$ & $0.6027^{***}$ & $0.6822^{***}$ \\
 & (0.0403) & (0.0314) & (0.0448) & (0.0446) & (0.0366) \\
Open access & $0.1781^{***}$ & $0.1737^{***}$ & $0.1596^{***}$ & $0.1610^{***}$ & $0.1756^{***}$ \\
 & (0.0362) & (0.0344) & (0.0436) & (0.0394) & (0.0366) \\
Countries (log) & $0.1158^{*}$ & $0.1155^{*}$ & $0.2856^{***}$ & $0.3467^{***}$ & $0.1252^{*}$ \\
 & (0.0590) & (0.0528) & (0.0471) & (0.0465) & (0.0580) \\
Institutions (log) & $-0.1439^{***}$ & $-0.1310^{***}$ & $0.3865^{***}$ & $0.3152^{***}$ & $-0.1472^{***}$ \\
 & (0.0298) & (0.0294) & (0.0520) & (0.0473) & (0.0296) \\
References (log) & $0.8324^{***}$ & $0.8538^{***}$ & $1.0658^{***}$ & $1.0704^{***}$ & $0.8370^{***}$ \\
 & (0.0384) & (0.0333) & (0.0484) & (0.0443) & (0.0370) \\
Journal citedness (log) & $0.8413^{***}$ & $0.8391^{***}$ &  &  & $0.8394^{***}$ \\
 & (0.1495) & (0.1452) &  &  & (0.1491) \\
Affiliation PageRank (log) & $0.1339^{***}$ & $0.1293^{***}$ &  &  & $0.1332^{***}$ \\
 & (0.0173) & (0.0144) &  &  & (0.0170) \\
\midrule
Observations & 245,663 & 242,140 & 245,663 & 242,140 & 245,663 \\
Equal slopes $\chi^2(4)$, journal & 102.1 & 72.9 & 81.3 & 82.9 & 33.7 \\
Equal slopes $\chi^2(4)$, two-way & 99.0 & 70.9 & 79.1 & 80.2 & 32.6 \\
\bottomrule
\end{tabular}}
\begin{minipage}{\textwidth}\vspace{3pt}\scriptsize
\textit{Note:} $^{***}p<0.001$; $^{**}p<0.01$; $^{*}p<0.05$; $^{\dagger}p<0.1$. Standard errors clustered by journal in parentheses. Topic is the OpenAlex primary topic. No forward controls drops the average h-index, journal citedness and affiliation PageRank, the three controls measured after publication. Block shares adds the thematic and methodological block weights; the cross-block weight is $b=(1-a-g)/2$. The equal-slope rows report Wald statistics for $H_0:\delta_1=\dots=\delta_5$ with standard errors clustered by journal, and by journal and first author.
\end{minipage}
\end{table}

%% file: tables/tabR2_count_robust.tex
\begin{table}[!htbp]
\centering
\caption{Negative Binomial on Citations above the Threshold: Topic Fixed Effects, Controls Measured After Publication and Block Shares}
\label{tab:ref_count}
\footnotesize
\setlength{\tabcolsep}{4pt}
\resizebox{\ifdim\width>\textwidth\textwidth\else\width\fi}{!}{%
\begin{tabular}{lccccc}
\toprule
 & (1) & (2) & (3) & (4) & (5) \\
 & Baseline & Topic $\times$ year FE & No forward controls & No forward, topic $\times$ year & Block shares \\
\midrule
RS Thematic & $0.3400^{\dagger}$ & $0.3960^{**}$ & $0.3061$ & $0.8330^{***}$ & $0.3120$ \\
 & (0.1894) & (0.1483) & (0.3372) & (0.2162) & (0.5180) \\
RS Methodological & $0.0924$ & $0.4924^{\dagger}$ & $-0.3026$ & $1.0147^{**}$ & $0.9335$ \\
 & (0.4240) & (0.2661) & (0.5414) & (0.3338) & (0.6653) \\
RS Methodological-Domain & $-0.4258$ & $-0.4667^{*}$ & $-0.8327^{*}$ & $-0.6037^{*}$ & $-0.0736$ \\
 & (0.2931) & (0.2070) & (0.4177) & (0.2985) & (0.3747) \\
RS Interaction & $0.0922$ & $0.1814$ & $0.2836$ & $0.6606^{***}$ & $0.0045$ \\
 & (0.1851) & (0.1445) & (0.3133) & (0.1915) & (0.2036) \\
RS Meth.-Domain Block & $-0.3627$ & $0.1071$ & $-0.1344$ & $0.9090^{*}$ & $-0.6502$ \\
 & (0.3763) & (0.2192) & (0.5580) & (0.3551) & (0.5066) \\
Thematic block share $a$ &  &  &  &  & $-0.1138$ \\
 &  &  &  &  & (0.3326) \\
Methodological block share $g$ &  &  &  &  & $-0.3297$ \\
 &  &  &  &  & (0.2785) \\
Avg. h-index & $0.0172^{***}$ & $0.0173^{***}$ &  &  & $0.0172^{***}$ \\
 & (0.0007) & (0.0006) &  &  & (0.0007) \\
Num. authors (log) & $0.1012^{*}$ & $0.1474^{***}$ & $0.0353$ & $0.0419$ & $0.0963^{*}$ \\
 & (0.0454) & (0.0286) & (0.0585) & (0.0449) & (0.0411) \\
Open access & $0.1184^{**}$ & $0.1326^{***}$ & $0.1864^{***}$ & $0.1986^{***}$ & $0.1183^{**}$ \\
 & (0.0367) & (0.0285) & (0.0434) & (0.0361) & (0.0369) \\
Countries (log) & $-0.0314$ & $-0.0083$ & $-0.1142^{\dagger}$ & $-0.0475$ & $-0.0268$ \\
 & (0.0400) & (0.0425) & (0.0603) & (0.0526) & (0.0400) \\
Institutions (log) & $-0.0085$ & $-0.0093$ & $0.3217^{***}$ & $0.2709^{***}$ & $-0.0098$ \\
 & (0.0364) & (0.0323) & (0.0562) & (0.0481) & (0.0369) \\
References (log) & $0.1355^{***}$ & $0.1427^{***}$ & $0.2448^{***}$ & $0.2380^{***}$ & $0.1372^{***}$ \\
 & (0.0297) & (0.0213) & (0.0486) & (0.0316) & (0.0276) \\
Journal citedness (log) & $0.4730^{***}$ & $0.4640^{***}$ &  &  & $0.4721^{***}$ \\
 & (0.0548) & (0.0468) &  &  & (0.0545) \\
Affiliation PageRank (log) & $0.0328^{*}$ & $0.0312^{***}$ &  &  & $0.0326^{*}$ \\
 & (0.0130) & (0.0093) &  &  & (0.0129) \\
\midrule
Observations & 50,654 & 50,544 & 50,654 & 50,544 & 50,654 \\
Equal slopes $\chi^2(4)$, journal & 18.4 & 18.9 & 14.6 & 30.0 & 5.8 \\
Equal slopes $\chi^2(4)$, two-way & 18.3 & 18.6 & 14.2 & 29.6 & 6.0 \\
\bottomrule
\end{tabular}}
\begin{minipage}{\textwidth}\vspace{3pt}\scriptsize
\textit{Note:} $^{***}p<0.001$; $^{**}p<0.01$; $^{*}p<0.05$; $^{\dagger}p<0.1$. Standard errors clustered by journal in parentheses. Topic is the OpenAlex primary topic. No forward controls drops the average h-index, journal citedness and affiliation PageRank, the three controls measured after publication. Block shares adds the thematic and methodological block weights; the cross-block weight is $b=(1-a-g)/2$. The equal-slope rows report Wald statistics for $H_0:\delta_1=\dots=\delta_5$ with standard errors clustered by journal, and by journal and first author.
\end{minipage}
\end{table}

%% file: tables/tabR3_fwci.tex
\begin{table}[!htbp]
\centering
\caption{Field-Weighted Citation Impact, OLS on $\log(1+\text{FWCI})$}
\label{tab:ref_fwci}
\footnotesize
\setlength{\tabcolsep}{4pt}
\resizebox{\ifdim\width>\textwidth\textwidth\else\width\fi}{!}{%
\begin{tabular}{lccc}
\toprule
 & (1) & (2) & (3) \\
 & Baseline & No forward controls & Block shares \\
\midrule
RS Thematic & $0.5389^{***}$ & $0.4225^{***}$ & $0.0466$ \\
 & (0.0657) & (0.0962) & (0.1598) \\
RS Methodological & $0.2087$ & $0.1072$ & $0.5408^{***}$ \\
 & (0.1433) & (0.1938) & (0.1548) \\
RS Methodological-Domain & $0.0268$ & $-0.2466^{*}$ & $0.0063$ \\
 & (0.0837) & (0.1180) & (0.0902) \\
RS Interaction & $0.4655^{***}$ & $0.3809^{***}$ & $0.4082^{***}$ \\
 & (0.0636) & (0.0899) & (0.0719) \\
RS Meth.-Domain Block & $0.1415$ & $-0.0889$ & $0.6742^{***}$ \\
 & (0.1266) & (0.1711) & (0.1227) \\
Thematic block share $a$ &  &  & $0.3221^{***}$ \\
 &  &  & (0.0840) \\
Methodological block share $g$ &  &  & $0.1055^{\dagger}$ \\
 &  &  & (0.0605) \\
Avg. h-index & $0.0162^{***}$ &  & $0.0161^{***}$ \\
 & (0.0006) &  & (0.0006) \\
Num. authors (log) & $0.2495^{***}$ & $0.3338^{***}$ & $0.2433^{***}$ \\
 & (0.0144) & (0.0152) & (0.0132) \\
Open access & $0.0649^{***}$ & $0.0298^{\dagger}$ & $0.0637^{***}$ \\
 & (0.0133) & (0.0168) & (0.0133) \\
Countries (log) & $0.0023$ & $0.0840^{***}$ & $0.0052$ \\
 & (0.0183) & (0.0163) & (0.0180) \\
Institutions (log) & $-0.0210^{*}$ & $0.1765^{***}$ & $-0.0230^{*}$ \\
 & (0.0092) & (0.0225) & (0.0091) \\
References (log) & $0.2331^{***}$ & $0.3601^{***}$ & $0.2352^{***}$ \\
 & (0.0110) & (0.0134) & (0.0108) \\
Journal citedness (log) & $0.3194^{***}$ &  & $0.3182^{***}$ \\
 & (0.0525) &  & (0.0523) \\
Affiliation PageRank (log) & $0.0384^{***}$ &  & $0.0384^{***}$ \\
 & (0.0053) &  & (0.0052) \\
\midrule
Year FE & Yes & Yes & Yes \\
Observations & 245,569 & 245,569 & 245,569 \\
Equal slopes $\chi^2(4)$, journal & 79.3 & 77.8 & 32.5 \\
\bottomrule
\end{tabular}}
\begin{minipage}{\textwidth}\vspace{3pt}\scriptsize
\textit{Note:} $^{***}p<0.001$; $^{**}p<0.01$; $^{*}p<0.05$; $^{\dagger}p<0.1$. Standard errors clustered by journal in parentheses. FWCI is the OpenAlex field-weighted citation impact, which normalises citations by field, publication year and document type.
\end{minipage}
\end{table}

%% file: tables/tabR9_uniform_weights.tex
\begin{table}[!htbp]
\centering
\caption{Components Computed with Paper-Level Weights}
\label{tab:ref_uniform}
\footnotesize
\setlength{\tabcolsep}{4pt}
\resizebox{\ifdim\width>\textwidth\textwidth\else\width\fi}{!}{%
\begin{tabular}{lcccccccc}
\toprule
 & (1) & (2) & (3) & (4) & (5) & (6) & (7) & (8) \\
 & Cohort & Pair & Shares & C split & Cohort & Pair & Shares & C split \\
\midrule
RS Thematic & $1.0278^{***}$ & $0.5533^{*}$ & $0.5365^{*}$ & $0.8245^{***}$ & $0.3400^{\dagger}$ & $0.2537$ & $0.2553$ & $0.3576^{\dagger}$ \\
 & (0.2354) & (0.2193) & (0.2199) & (0.2433) & (0.1894) & (0.1823) & (0.1845) & (0.1925) \\
RS Methodological & $0.2107$ & $0.4341$ & $0.4222$ & $0.2574$ & $0.0924$ & $0.4688$ & $0.4454$ & $-0.0142$ \\
 & (0.4451) & (0.5207) & (0.5073) & (0.4846) & (0.4240) & (0.5188) & (0.4987) & (0.4731) \\
RS Methodological-Domain & $-0.8517^{**}$ & $-2.4328$ & $4.4836^{\dagger}$ & $-0.9448^{***}$ & $-0.4258$ & $-2.7841$ & $-3.2937$ & $-0.3535$ \\
 & (0.2695) & (2.2883) & (2.5540) & (0.2786) & (0.2931) & (2.5742) & (2.9747) & (0.3033) \\
RS Interaction & $0.6414^{**}$ & $0.3105$ & $0.3763$ & $0.7569^{***}$ & $0.0922$ & $-0.0238$ & $0.2355$ & $-0.0701$ \\
 & (0.2122) & (0.2697) & (0.2601) & (0.2089) & (0.1851) & (0.2729) & (0.2864) & (0.1816) \\
RS Meth.-Domain Block & $-0.7405^{\dagger}$ & $-0.8921$ & $-5.3647^{**}$ & $-0.7388^{\dagger}$ & $-0.3627$ & $0.3774$ & $0.8616$ & $-0.2579$ \\
 & (0.3947) & (1.0265) & (1.7907) & (0.4290) & (0.3763) & (0.9278) & (1.9984) & (0.4145) \\
Avg. h-index & $0.0367^{***}$ & $0.0368^{***}$ & $0.0367^{***}$ & $0.0366^{***}$ & $0.0172^{***}$ & $0.0173^{***}$ & $0.0173^{***}$ & $0.0172^{***}$ \\
 & (0.0012) & (0.0013) & (0.0013) & (0.0012) & (0.0007) & (0.0007) & (0.0007) & (0.0007) \\
Num. authors (log) & $0.6984^{***}$ & $0.7097^{***}$ & $0.7078^{***}$ & $0.7083^{***}$ & $0.1012^{*}$ & $0.1115^{*}$ & $0.1121^{*}$ & $0.1081^{*}$ \\
 & (0.0403) & (0.0415) & (0.0414) & (0.0405) & (0.0454) & (0.0476) & (0.0472) & (0.0451) \\
Open access & $0.1781^{***}$ & $0.1793^{***}$ & $0.1787^{***}$ & $0.1791^{***}$ & $0.1184^{**}$ & $0.1172^{**}$ & $0.1174^{**}$ & $0.1220^{***}$ \\
 & (0.0362) & (0.0361) & (0.0361) & (0.0362) & (0.0367) & (0.0372) & (0.0373) & (0.0368) \\
Countries (log) & $0.1158^{*}$ & $0.1080^{\dagger}$ & $0.1095^{\dagger}$ & $0.1178^{*}$ & $-0.0314$ & $-0.0359$ & $-0.0365$ & $-0.0302$ \\
 & (0.0590) & (0.0590) & (0.0589) & (0.0590) & (0.0400) & (0.0400) & (0.0400) & (0.0400) \\
Institutions (log) & $-0.1439^{***}$ & $-0.1413^{***}$ & $-0.1423^{***}$ & $-0.1429^{***}$ & $-0.0085$ & $-0.0058$ & $-0.0053$ & $-0.0084$ \\
 & (0.0298) & (0.0299) & (0.0299) & (0.0298) & (0.0364) & (0.0359) & (0.0360) & (0.0362) \\
References (log) & $0.8324^{***}$ & $0.8335^{***}$ & $0.8341^{***}$ & $0.8273^{***}$ & $0.1355^{***}$ & $0.1342^{***}$ & $0.1341^{***}$ & $0.1356^{***}$ \\
 & (0.0384) & (0.0387) & (0.0386) & (0.0386) & (0.0297) & (0.0312) & (0.0311) & (0.0300) \\
Journal citedness (log) & $0.8413^{***}$ & $0.8418^{***}$ & $0.8416^{***}$ & $0.8457^{***}$ & $0.4730^{***}$ & $0.4702^{***}$ & $0.4703^{***}$ & $0.4757^{***}$ \\
 & (0.1495) & (0.1496) & (0.1496) & (0.1503) & (0.0548) & (0.0559) & (0.0559) & (0.0550) \\
Affiliation PageRank (log) & $0.1339^{***}$ & $0.1334^{***}$ & $0.1335^{***}$ & $0.1337^{***}$ & $0.0328^{*}$ & $0.0325^{*}$ & $0.0324^{*}$ & $0.0330^{*}$ \\
 & (0.0173) & (0.0173) & (0.0173) & (0.0173) & (0.0130) & (0.0130) & (0.0130) & (0.0131) \\
\midrule
Model & \multicolumn{4}{c}{Logit, $c_5>10$} & \multicolumn{4}{c}{Neg. bin., $c_5-10$} \\
Combined index (restricted model) & $0.443^{*}$ & $0.244$ & $0.244$ & $0.443^{*}$ & $0.067$ & $0.089$ & $0.089$ & $0.067$ \\
Equal slopes $\chi^2(4)$, ordinary & 414.1 ($<$0.001) & 385.4 ($<$0.001) & 387.8 ($<$0.001) & 316.0 ($<$0.001) & 103.5 ($<$0.001) & 113.1 ($<$0.001) & 114.1 ($<$0.001) & 142.6 ($<$0.001) \\
Equal slopes $\chi^2(4)$, journal & 102.1 ($<$0.001) & 92.6 ($<$0.001) & 92.4 ($<$0.001) & 78.6 ($<$0.001) & 18.4 (0.001) & 20.8 ($<$0.001) & 22.8 ($<$0.001) & 33.2 ($<$0.001) \\
Year FE & Yes & Yes & Yes & Yes & Yes & Yes & Yes & Yes \\
Observations & 245,663 & 245,663 & 245,663 & 245,663 & 50,654 & 50,654 & 50,654 & 50,654 \\
\bottomrule
\end{tabular}}
\begin{minipage}{\textwidth}\vspace{3pt}\scriptsize
\textit{Note:} $^{***}p<0.001$; $^{**}p<0.01$; $^{*}p<0.05$; $^{\dagger}p<0.1$. Standard errors clustered by journal in parentheses. The distance matrix $D$ is the baseline one. Cohort uses the focal matrix of the paper, the cohort co-occurrence matrix restricted to the publication's codes. Pair gives weight one to every pair of distinct codes of the publication, with a zero diagonal. Shares gives weight one to every cell, diagonal included, so that category shares are uniform and the within-block and cross-block marginals coincide. Pair and Shares imply the same aggregate index. C split keeps the cohort weights and types every C-family code as methodological and every other code as thematic, which leaves the aggregate index unchanged. Combined index reports the coefficient of the aggregate index in the restricted model.
\end{minipage}
\end{table}

%% file: tables/tabR5_univ_ownership.tex
\begin{table}[!htbp]
\centering
\caption{Public and Private Universities: Size, Aggregate Score and Profile}
\label{tab:ref_univ_own}
\footnotesize
\resizebox{\ifdim\width>\textwidth\textwidth\else\width\fi}{!}{%
\begin{tabular}{lrrrrr}
\toprule
Variable & Public & Private & Diff. within country & US public & US private \\
\midrule
Universities & 580 & 96 &  & 120 & 48 \\
Fractional articles & 135 & 149 & $21$ & 132 & 203 \\
Aggregate score (mean RS) & 0.358 & 0.349 & $-0.008^{**}$ & 0.357 & 0.349 \\
Share Thematic & 23.4 & 23.8 & $1.5^{*}$ & 22.8 & 25.9 \\
Share Methodological & 7.8 & 6.7 & $-1.0^{**}$ & 7.3 & 6.3 \\
Share Methodological-Domain & 8.3 & 8.4 & $-0.1$ & 8.2 & 7.6 \\
Share Interaction & 43.9 & 44.4 & $0.0$ & 44.4 & 43.7 \\
Share Meth.-Domain Block & 16.6 & 16.8 & $-0.5^{\dagger}$ & 17.3 & 16.5 \\
Share cited $>$10 (\%) & 21.2 & 27.4 & $6.7^{***}$ & 25.1 & 37.3 \\
Percentile rank, aggregate (0 = top) & 48.6 & 58.3 & $11.7^{**}$ & 46.3 & 59.2 \\
\bottomrule
\end{tabular}}
\begin{minipage}{\textwidth}\vspace{3pt}\scriptsize
\textit{Note:} $^{***}p<0.001$; $^{**}p<0.01$; $^{*}p<0.05$; $^{\dagger}p<0.1$. Universities ranked within their country (at least 50 fractional articles, countries with at least 10 universities). Columns 2--3 and 5--6 are means. Diff. within country is the private-public difference with country fixed effects and heteroskedasticity-robust standard errors. Shares in per cent of the mean aggregate score.
\end{minipage}
\end{table}

%% file: tables/tabR6_univ_shift_scale.tex
\begin{table}[!htbp]
\centering
\caption{Rank Shift of Private Universities: Level of the Aggregate Score, Size and Rank Position}
\label{tab:ref_univ_shift}
\footnotesize
\setlength{\tabcolsep}{4pt}
\resizebox{\ifdim\width>\textwidth\textwidth\else\width\fi}{!}{%
\begin{tabular}{lcccc}
\toprule
 & (1) & (2) & (3) & (4) \\
 & Table~\ref{tab:univ_direction}, col. 3 & + score and size & + rank position & + squared shares \\
\midrule
Private & $-11.754^{***}$ & $-2.347$ & $-1.081$ & $-1.502$ \\
 & (3.147) & (2.176) & (1.354) & (1.411) \\
Aggregate score (std.) &  & $22.192^{***}$ & $-7.115^{***}$ & $-5.945^{**}$ \\
 &  & (1.488) & (1.717) & (1.800) \\
Fractional articles (log) &  & $-2.950^{**}$ & $-1.986^{**}$ & $-0.969$ \\
 &  & (0.977) & (0.674) & (0.715) \\
Percentile rank, aggregate &  &  & $-0.928^{***}$ & $-0.869^{***}$ \\
 &  &  & (0.070) & (0.071) \\
Share Thematic & $-0.953$ & $-2.464^{***}$ & $-1.431^{***}$ & $-4.887^{***}$ \\
 & (0.755) & (0.509) & (0.387) & (0.653) \\
Share Methodological & $0.413$ & $0.452$ & $2.041^{***}$ & $1.571^{**}$ \\
 & (0.832) & (0.649) & (0.413) & (0.504) \\
Share Methodological-Domain & $7.655^{***}$ & $5.353^{***}$ & $6.683^{***}$ & $4.550^{**}$ \\
 & (1.132) & (0.800) & (0.605) & (1.577) \\
Share Meth.-Domain Block & $6.247^{***}$ & $4.426^{***}$ & $6.168^{***}$ & $11.039^{***}$ \\
 & (1.341) & (0.961) & (0.668) & (3.120) \\
\midrule
Country FE & Yes & Yes & Yes & Yes \\
Squared shares & No & No & No & Yes \\
Universities & 676 & 676 & 676 & 676 \\
$R^2$ (within) & 0.502 & 0.805 & 0.907 & 0.917 \\
\bottomrule
\end{tabular}}
\begin{minipage}{\textwidth}\vspace{3pt}\scriptsize
\textit{Note:} $^{***}p<0.001$; $^{**}p<0.01$; $^{*}p<0.05$; $^{\dagger}p<0.1$. Heteroskedasticity-robust standard errors in parentheses. The dependent variable is the rank shift of Table~\ref{tab:univ_direction}. Column 1 reproduces column 3 of that table. The aggregate score is the university's mean Rao--Stirling index, standardised. Percentile rank is the position of the university in its country by the aggregate score, from 0 (first) to 100 (last). Column 4 adds the squares of the four profile shares.
\end{minipage}
\end{table}

%% file: tables/tabR7_univ_weights.tex
\begin{table}[!htbp]
\centering
\caption{University Rankings under Alternative Reference Weights}
\label{tab:ref_univ_weights}
\footnotesize
\resizebox{\ifdim\width>\textwidth\textwidth\else\width\fi}{!}{%
\begin{tabular}{llrrrrrr}
\toprule
Reference weights & $\delta_1,\dots,\delta_5$ & Spearman & Change quartile (\%) & Leave top 10\% (\%) & Private shift & Meth.-dom. share & Block share \\
\midrule
Baseline logit (Table~\ref{tab:logit5}) & 1.03, 0.21, -0.85, 0.64, -0.74 & 0.45 & 59.9 & 59.1 & $-17.0^{***}$ & $7.9^{***}$ & $6.8^{***}$ \\
Topic $\times$ year FE logit & 0.45, 0.50, -1.03, 0.23, -0.65 & 0.14 & 70.3 & 75.8 & $-14.4^{**}$ & $10.9^{***}$ & $7.2^{***}$ \\
No forward controls logit & 0.65, -0.25, -1.35, 0.47, -1.16 & 0.27 & 68.3 & 68.8 & $-18.8^{***}$ & $10.7^{***}$ & $9.0^{***}$ \\
Author FE logit & 0.79, -0.08, 0.16, 0.22, -0.68 & 0.45 & 59.4 & 61.0 & $-19.8^{***}$ & $2.6^{*}$ & $6.9^{***}$ \\
Author conditional logit & 0.62, -0.03, 0.16, 0.17, -0.43 & 0.47 & 58.2 & 61.0 & $-19.3^{***}$ & $2.3^{*}$ & $6.5^{***}$ \\
Journal-year FE logit & 0.79, -0.53, -0.95, 0.42, -0.99 & 0.35 & 62.3 & 66.2 & $-20.4^{***}$ & $7.9^{***}$ & $7.6^{***}$ \\
Field-year top 10\% logit & 2.03, 2.24, -0.12, 1.40, 1.19 & 0.76 & 43.7 & 37.6 & $-4.6^{\dagger}$ & $4.7^{***}$ & $0.1$ \\
Negative binomial above threshold & 0.34, 0.09, -0.43, 0.09, -0.36 & 0.26 & 68.4 & 68.5 & $-17.2^{***}$ & $8.4^{***}$ & $6.5^{***}$ \\
\bottomrule
\end{tabular}}
\begin{minipage}{\textwidth}\vspace{3pt}\scriptsize
\textit{Note:} $^{***}p<0.001$; $^{**}p<0.01$; $^{*}p<0.05$; $^{\dagger}p<0.1$. Each row recomputes the decomposition score with the five component coefficients of the stated publication-level specification and repeats the comparison of Tables~\ref{tab:univ_ranks} and~\ref{tab:univ_direction}. The first row is the baseline. Spearman, Change quartile and Leave top 10\% are means across countries. Private shift is the coefficient of column 1 of Table~\ref{tab:univ_direction}; the last two columns are the coefficients of the methodological-domain and block shares in column 2 of that table, in percentile points per percentage point of share. Heteroskedasticity-robust standard errors, country fixed effects.
\end{minipage}
\end{table}

%% file: tables/tabR8_univ_bootstrap.tex
\begin{table}[!htbp]
\centering
\caption{University-Level Equal-Slope Test: Publication-Level Bootstrap}
\label{tab:ref_univ_boot}
\footnotesize
\begin{tabular}{lrrrrrr}
\toprule
 & \multicolumn{3}{c}{No country FE} & \multicolumn{3}{c}{Country FE} \\
\cmidrule(lr){2-4}\cmidrule(lr){5-7}
 & Coef. & SE robust & SE bootstrap & Coef. & SE robust & SE bootstrap \\
\midrule
RS Thematic & 2.933 & 0.866 & 0.575 & 2.877 & 0.908 & 0.615 \\
RS Methodological & 5.037 & 1.451 & 0.878 & 2.546 & 1.401 & 0.945 \\
RS Methodological-Domain & -5.128 & 2.360 & 1.615 & -3.738 & 2.229 & 1.588 \\
RS Interaction & 3.811 & 1.779 & 1.217 & 2.153 & 1.769 & 1.211 \\
RS Meth.-Domain Block & -2.088 & 2.592 & 1.674 & -1.117 & 2.534 & 1.679 \\
\midrule
Equal slopes $\chi^2(4)$, robust & \multicolumn{3}{c}{29.7 ($<$0.001)} & \multicolumn{3}{c}{24.5 ($<$0.001)} \\
Equal slopes $\chi^2(4)$, bootstrap & \multicolumn{3}{c}{82.0 ($<$0.001)} & \multicolumn{3}{c}{51.0 ($<$0.001)} \\
\bottomrule
\end{tabular}
\begin{minipage}{\textwidth}\vspace{3pt}\scriptsize
\textit{Note:} Fractional logit of Table~\ref{tab:univ_equal}, columns 2 and 3. The bootstrap resamples publications with replacement (500 replications), recomputes the university means on the baseline universities and re-estimates the model, so that a co-authored publication enters all its universities in each replication. The Wald statistics use the heteroskedasticity-robust and the bootstrap covariance matrices; $p$-values in parentheses.
\end{minipage}
\end{table}

%% file: app_universities.tex
\section{University-Level Analysis: Coverage and Robustness}
\label{app:universities}

Table~\ref{tab:univ_country} reports the number of public and private universities
by country with at least 50, 100 and 200 fractional publications in the estimation
sample, and Table~\ref{tab:univ_robust} the results of
Section~\ref{sec:universities} under alternative constructions. In the variants with
full and author-based counting the universities are those of the baseline and only
the weights of the indicators change; in the two subperiods the threshold of 50
fractional publications applies within each period.

\input{tables/tabU1_univ_by_country.tex}
\input{tables/tabU7_robustness.tex}

%% file: tables/tabU1_univ_by_country.tex
\begin{table}[!htbp]
\centering
\caption{Universities by country and minimum number of fractional articles}
\label{tab:univ_country}
\small
\resizebox{\ifdim\width>\textwidth\textwidth\else\width\fi}{!}{%
\begin{tabular}{lrrrr}
\toprule
Country & $\geq$ 50 articles & of which private & $\geq$ 100 & $\geq$ 200 \\
\midrule
United States & 168 & 48 & 90 & 36 \\
United Kingdom & 74 & 1 & 43 & 20 \\
China & 58 & 0 & 29 & 7 \\
Germany & 37 & 1 & 14 & 0 \\
Italy & 35 & 3 & 13 & 3 \\
Spain & 31 & 2 & 10 & 1 \\
Australia & 28 & 1 & 20 & 11 \\
Canada & 27 & 0 & 17 & 6 \\
Poland & 23 & 1 & 15 & 8 \\
Japan & 20 & 7 & 6 & 1 \\
Indonesia & 19 & 3 & 9 & 2 \\
Taiwan & 15 & 4 & 4 & 0 \\
India & 14 & 2 & 2 & 1 \\
Netherlands & 13 & 3 & 10 & 8 \\
Nigeria & 13 & 1 & 5 & 0 \\
South Korea & 13 & 10 & 5 & 1 \\
Malaysia & 12 & 2 & 8 & 4 \\
South Africa & 12 & 0 & 8 & 6 \\
Greece & 12 & 0 & 6 & 1 \\
Turkey & 12 & 2 & 1 & 0 \\
Sweden & 10 & 2 & 6 & 2 \\
Russia & 10 & 0 & 5 & 2 \\
Brazil & 10 & 2 & 5 & 1 \\
France & 10 & 1 & 4 & 0 \\
Europe (EU, UK, CH, NO, IS) & 335 & 19 & 160 & 52 \\
All countries & 853 & 113 & 406 & 138 \\
\bottomrule
\end{tabular}}
\begin{minipage}{\textwidth}\vspace{3pt}\scriptsize
\textit{Note:} public and private universities with at least the stated number of fractional articles in the estimation sample, 2009--2019. Countries with at least ten universities at the baseline threshold of 50 articles. The last two rows include all countries.
\end{minipage}
\end{table}

%% file: tables/tabU7_robustness.tex
\begin{table}[!htbp]
\centering
\caption{University-level results under alternative constructions}
\label{tab:univ_robust}
\footnotesize
\resizebox{\ifdim\width>\textwidth\textwidth\else\width\fi}{!}{%
\begin{tabular}{lrrrrrrr}
\toprule
Variant & Universities & Countries & Spearman & Change quartile (\%) & Leave top 10\% (\%) & Private shift & Equal slopes $\chi^2(4)$ \\
\midrule
Baseline & 853 & 24 & 0.45 & 59.9 & 59.1 & $-17.0^{***}$ & 29.7 ($<$0.001) \\
At least 100 articles & 406 & 10 & 0.45 & 50.8 & 74.9 & $-24.1^{**}$ & 24.0 ($<$0.001) \\
At least 200 articles & 138 & 3 & 0.47 & 51.9 & 41.7 & $-31.8^{*}$ & 11.5 (0.022) \\
Full counting & 853 & 24 & 0.45 & 61.4 & 56.8 & $-19.8^{***}$ & 40.7 ($<$0.001) \\
Author-based fractional counting & 853 & 24 & 0.46 & 57.0 & 60.0 & $-18.5^{***}$ & 31.4 ($<$0.001) \\
Global ranking & 853 & World & 0.48 & 63.0 & 67.4 & $-9.0^{**}$ & 29.7 ($<$0.001) \\
Public universities only & 740 & 20 & 0.45 & 61.9 & 62.9 &  & 18.9 ($<$0.001) \\
Hybrid universities included & 854 & 24 & 0.45 & 59.8 & 58.0 & $-17.0^{***}$ & 29.6 ($<$0.001) \\
2009--2014 & 368 & 8 & 0.46 & 55.4 & 76.2 & $-21.6^{**}$ & 27.0 ($<$0.001) \\
2015--2019 & 469 & 11 & 0.39 & 59.8 & 70.8 & $-18.3^{*}$ & 14.8 (0.005) \\
\bottomrule
\end{tabular}}
\begin{minipage}{\textwidth}\vspace{3pt}\scriptsize
\textit{Note:} $^{***}p<0.001$; $^{**}p<0.01$; $^{*}p<0.05$; $^{\dagger}p<0.1$. Each row repeats the analysis with one change to the baseline (public and private universities with at least 50 fractional articles, fractional counting on all the institutions of each paper, rankings within countries with at least 10 universities, 2009--2019). Full and author-based counting keep the universities of the baseline and change the weights of the indicators. In the two subperiods the threshold of 50 articles applies within the subperiod. Countries is the number of countries with a within-country ranking. Spearman, Change quartile and Leave top 10\% are means across countries, as in Table~\ref{tab:univ_ranks}. Private shift is the mean rank shift of private universities relative to public universities of the same country, in percentile points, as in column 1 of Table~\ref{tab:univ_direction}; in the global-ranking row it is the unconditional difference between private and public universities, without country fixed effects; positive values mean that the aggregate index ranks private universities higher than the decomposition. The last column reports the Wald test of equal slopes of column 2 of Table~\ref{tab:univ_equal}, with the $p$-value in parentheses.
\end{minipage}
\end{table}